\documentclass[twocolumn]{aastex701}

\submitjournal{ApJ}

\usepackage{natbib,aas_macros,amsmath}
\usepackage{multirow,color}
\usepackage{natbib}

\newcommand{\m}[1]{\mathrm{#1}}

\newcommand{\bfsc}[1]{{\fontencoding{T1}\fontfamily{cmr}\fontseries{bx}\fontshape{sc}\selectfont #1}}%
\newcommand{\Oiii}{{\sc[Oiii]}}
\newcommand{\Oi}{{\sc[Oi]}}
\newcommand{\Cii}{{\sc[Cii]}}
\newcommand{\Nii}{{\sc[Nii]}}
\newcommand{\Hii}{{\sc Hii}}
\usepackage{xspace}
\newcommand{\mum}{$\mu$m\xspace}

\usepackage{booktabs}

\begin{document}
\shortauthors{Harikane et al.}

\title{
SERENADE. I. ALMA Census of Far-Infrared Emission Lines at $\boldsymbol{z=4-14}$: \\Origins of the High \bfsc{[Oiii]}88$\boldsymbol{\mu}$m/\bfsc{[Cii]}158$\boldsymbol{\mu}$m Ratios and the Line Deficits
}

\shorttitle{ALMA FIR Lines at $z=4-14$}

\author[0000-0002-6047-430X]{Yuichi Harikane}
\affiliation{Department of Astronomy, Graduate School of Science, Kyoto University, Kitashirakawa-Oiwake-cho, Sakyo-ku, Kyoto 606-8502, Japan}
\affiliation{Institute for Cosmic Ray Research, The University of Tokyo, 5-1-5 Kashiwanoha, Kashiwa, Chiba 277-8582, Japan}
\email[show]{hari@kusastro.kyoto-u.ac.jp}

\author[0000-0001-7300-9450]{Ikki Mitsuhashi}
\affiliation{Department for Astrophysical \& Planetary Science, University of Colorado, Boulder, CO 80309, USA}
\email{ikki0913astr@gmail.com}

\author[0000-0002-7779-8677]{Akio K.\ Inoue}
\affiliation{Department of Pure and Applied Physics, Graduate School of Advanced Science and Engineering, Faculty of Science and Engineering, Waseda University, Shinjuku, Tokyo 169-8555, Japan}
\affiliation{Waseda Research Institute for Science and Engineering, Faculty of Science and Engineering, Waseda University, Shinjuku, Tokyo 169-8555, Japan}
\email{akinoue@aoni.waseda.jp}

\author[0000-0002-8686-8737]{Franz E. Bauer}
\affiliation{Instituto de Alta Investigaci\'{o}n, Universidad de Tarapac\'{a}, Casilla 7D, Arica, 1010069, Chile}
\email{franz.e.bauer@gmail.com}

\author[0000-0002-9400-7312]{Andrea Ferrara}
\affiliation{Scuola Normale Superiore, Piazza dei Cavalieri 7, Pisa I-56126, Italy}
\email{andrea.ferrara@sns.it}

\author[0000-0002-7129-5761]{Andrea Pallottini}
\affiliation{Dipartimento di Fisica ``Enrico Fermi'', Universit\'{a} di Pisa, Largo Bruno Pontecorvo 3, Pisa I-56127, Italy}
\email{andrea.pallottini@unipi.it}

\author[0000-0002-0898-4038]{Takuya Hashimoto}
\affiliation{Division of Physics, Faculty of Pure and Applied Sciences, University of Tsukuba, Tsukuba, Ibaraki 305-8571, Japan}
\affiliation{Tsukuba Institute for Advanced Research (TIAR), University of Tsukuba, 1-1-1 Tennodai, Tsukuba, Ibaraki 305-8577, Japan}
\affiliation{Tomonaga Center for the History of the Universe (TCHoU), Faculty of Pure and Applied Sciences, University of Tsukuba, Tsukuba, Ibaraki 305-8571, Japan}
\email{hashimoto.takuya.ga@u.tsukuba.ac.jp}

\author[0000-0002-4052-2394]{Kotaro Kohno}
\affiliation{Institute of Astronomy, Graduate School of Science, The University of Tokyo, 2-21-1 Osawa, Mitaka, Tokyo 181-0015, Japan}
\affiliation{Research Center for the Early Universe, Graduate School of Science, The University of Tokyo, 7-3-1 Hongo, Bunkyo-ku, Tokyo 113-0033, Japan}
\email{kkohno@ioa.s.u-tokyo.ac.jp}

\author[0000-0002-5268-2221]{Tom J. L. C. Bakx}
\affiliation{Department of Physics and Astronomy, Chalmers University of Technology, SE-412 96 Gothenburg, Sweden}
\email{tjlcbakx@gmail.com}

\author[0000-0001-7201-5066]{Seiji Fujimoto}
\affiliation{David A. Dunlap Department of Astronomy and Astrophysics, University of Toronto, 50 St. George Street, Toronto, Ontario, M5S 3H4, Canada}
\affiliation{Dunlap Institute for Astronomy and Astrophysics, 50 St. George Street, Toronto, Ontario, M5S 3H4, Canada}
\email{seiji.fujimoto@utoronto.ca}

\author[0000-0001-6186-8792]{Masatoshi Imanishi}
\affiliation{National Astronomical Observatory of Japan, 2-21-1 Osawa, Mitaka, Tokyo 181-8588, Japan}
\affiliation{Department of Astronomical Science, SOKENDAI (The Graduate University for Advanced Studies), 2-21-1 Osawa, Mitaka, Tokyo 181-8588, Japan}
\email{masa.imanishi@nao.ac.jp}

\author[0000-0002-4923-3281]{Kazushi Iwasawa}
\affiliation{Institut de Ci\`encies del Cosmos (ICCUB), Universitat de Barcelona (IEEC-UB), Mart\'i i Franqu\`es, 1, 08028 Barcelona, Spain}
\affiliation{ICREA, Pg Llu\'is Companys 23, 08010 Barcelona, Spain}
\email{kazushi.iwasawa@icc.ub.edu}

\author[0000-0003-1700-5740]{Chien-Hsiu Lee}
\affiliation{Hobby-Eberly Telescope, McDonald Observatory, University of Texas at Austin, 28 Mt Fowlkes Rd, Fort Davis, TX 79734, USA}
\email{lchjoel1031@googlemail.com}

\author[0000-0003-1747-2891]{Yuichi Matsuda}
\affiliation{National Astronomical Observatory of Japan, 2-21-1 Osawa, Mitaka, Tokyo 181-8588, Japan}
\email{yuichi-matsuda@mext.go.jp}

\author[0000-0003-3278-2484]{Hiroshi Matsuo}
\affiliation{National Astronomical Observatory of Japan, 2-21-1 Osawa, Mitaka, Tokyo 181-8588, Japan}
\affiliation{Department of Astronomical Science, SOKENDAI (The Graduate University for Advanced Studies), 2-21-1 Osawa, Mitaka, Tokyo 181-8588, Japan}
\email{h.matsuo@nao.ac.jp}

\author[0000-0001-5063-0340]{Yoshiki Matsuoka}
\affiliation{Research Center for Space and Cosmic Evolution, Ehime University, Matsuyama, Ehime 790-8577, Japan}
\email{yk.matsuoka@cosmos.ehime-u.ac.jp}

\author[0000-0002-7402-5441]{Tohru Nagao}
\affiliation{Research Center for Space and Cosmic Evolution, Ehime University, Matsuyama, Ehime 790-8577, Japan}
\affiliation{Amanogawa Galaxy Astronomy Research Center, Kagoshima University, 1-21-35 Korimoto, Kagoshima 890-0065, Japan}
\email{tohru@cosmos.phys.sci.ehime-u.ac.jp}

\author[0000-0001-9011-7605]{Yoshiaki Ono}
\affiliation{Institute for Cosmic Ray Research, The University of Tokyo, 5-1-5 Kashiwanoha, Kashiwa, Chiba 277-8582, Japan}
\email{ono@icrr.u-tokyo.ac.jp}

\author[0000-0002-1049-6658]{Masami Ouchi}
\affiliation{National Astronomical Observatory of Japan, 2-21-1 Osawa, Mitaka, Tokyo 181-8588, Japan}
\affiliation{Institute for Cosmic Ray Research, The University of Tokyo, 5-1-5 Kashiwanoha, Kashiwa, Chiba 277-8582, Japan}
\affiliation{Department of Astronomical Science, SOKENDAI (The Graduate University for Advanced Studies), 2-21-1 Osawa, Mitaka, Tokyo 181-8588, Japan}
\affiliation{Kavli Institute for the Physics and Mathematics of the Universe (WPI), The University of Tokyo, 5-1-5 Kashiwanoha, Kashiwa, Chiba 277-8583, Japan}
\email{ouchims@icrr.u-tokyo.ac.jp}

\author[0009-0003-7444-1378]{Tomoki Saito}
\affiliation{National Institute of Information and Communications Technology, 893-1 Hirai, Kashima, Ibaraki 314-8501, Japan}
\email{tom.saito@gmail.com}

\author[0000-0002-2597-2231]{Kazuhiro Shimasaku}
\affiliation{Department of Astronomy, Graduate School of Science, The University of Tokyo, 7-3-1 Hongo, Bunkyo-ku, Tokyo 113-0033, Japan}
\affiliation{Research Center for the Early Universe, Graduate School of Science, The University of Tokyo, 7-3-1 Hongo, Bunkyo-ku, Tokyo 113-0033, Japan}
\email{shimasaku@astron.s.u-tokyo.ac.jp}

\author[0000-0001-6958-7856]{Yuma Sugahara}
\affiliation{Department of Natural Sciences, Faculty of Science and Engineering, Tokyo City University, 1-28-1 Tamazutsumi, Setagaya, Tokyo 158-8557, Japan}
\affiliation{Waseda Research Institute for Science and Engineering, Faculty of Science and Engineering, Waseda University, Shinjuku, Tokyo 169-8555, Japan}
\affiliation{Department of Physics, School of Advanced Science and Engineering, Faculty of Science and Engineering, Waseda University, 3-4-1 Okubo, Shinjuku, Tokyo 169-8555, Japan}
\email{sugayu@tcu.ac.jp}

\author[0000-0002-1199-6523]{Dongsheng Sun}
\affiliation{Institute of Pure and Applied Sciences, University of Tsukuba, 1-1-1 Tennodai, Tsukuba, Ibaraki 305-8571, Japan}
\email{sunds@icrr.u-tokyo.ac.jp}

\author[0000-0003-1937-0573]{Hideki Umehata}
\affiliation{Institute for Advanced Research, Nagoya University, Furocho, Chikusa, Nagoya 464-8602, Japan}
\affiliation{Department of Physics, Graduate School of Science, Nagoya University, Furocho, Chikusa, Nagoya 464-8602, Japan}
\email{hideki.umehata@gmail.com}

\author[0000-0002-3258-3672]{Livia Vallini}
\affiliation{INAF, Osservatorio di Astrofisica e Scienza dello Spazio, Via P. Gobetti 93/3, 40129 Bologna, Italy}
\email{livia.vallini@inaf.it}

\author[0000-0002-2504-2421]{Tao Wang}
\affiliation{School of Astronomy and Space Science, Nanjing University, Nanjing 210023, China}
\affiliation{Key Laboratory of Modern Astronomy and Astrophysics (Nanjing University), Ministry of Education, Nanjing 210023, China}
\email{taowang@nju.edu.cn}

\begin{abstract}
We present an ALMA census of the \Oiii88\mum and/or \Cii158\mum emission lines from 74 galaxies at $z=4-14$, including 18 UV-luminous galaxies at $z=5.8-6.3$ newly observed in the SERENADE program.
Both $L_\m{[CII]}$ and $L_\m{[OIII]}$ increase with the total (UV+infrared) star formation rate (SFR), but fall below the extrapolations of the local relations at $\m{SFR}\gtrsim100\ M_\odot\ \m{yr^{-1}}$, which corresponds to the FIR line deficits seen in luminous galaxies.
No such flattening is seen against SFRs derived from UV luminosities alone, supporting the scenario that the dust absorbs the UV photons in obscured star-forming regions, resulting in line deficits.
The $L_\m{[OIII]}/L_\m{[CII]}$ ratios of the high-redshift galaxies are systematically higher than those of the local galaxies at a given SFR, and clearly anti-correlate with SFR.
For the three brightest targets, we further observe \Oi145\mum, \Nii122\mum, \Nii205\mum, and CO, detecting \Oi145\mum in two of them and two CO transitions in one.
Using scaling relations between the SFR, stellar mass, metallicity, and ionization parameter from recent JWST observations, we find that the redshift evolution of the $L_\m{[OIII]}/L_\m{[CII]}$ ratio at a given SFR can be explained mainly by the increase of the ionization parameter, with minor contributions from metallicity and C/O.
The anti-correlation with SFR is also reproduced by the SFR dependence of the ionization parameter, consistent with the anti-correlation between $L_\m{[OIII]}/L_\m{[OI]145}$ and SFR.
\end{abstract}


\section{Introduction}\label{ss_intro}

Understanding the interstellar medium (ISM) of galaxies in the early Universe is one of the key goals in galaxy formation.
The gas-phase metallicity traces the past star formation history including gas inflows and outflows, because heavy elements produced in stars are returned into the ISM \citep[e.g.,][]{2019AARv..27....3M}.
The ionization parameter is another important quantity that characterizes the ionization state in the ISM, defined as the ratio of the number density of the hydrogen ionizing photons, $n_\gamma$, to the hydrogen density, $n_\m{H}$,
\begin{equation}
U_\m{ion}=\frac{n_\gamma}{n_\m{H}}=\frac{\Phi_0}{n_\m{H}c},
\end{equation}
where $\Phi_0$ and $c$ are the flux of the hydrogen ionizing photons and the light speed, respectively.
The ionization parameter is also expressed in unit of $\m{cm\ s^{-1}}$ as $q_\m{ion}=U_\m{ion}c$.
For an \Hii\ region ionized by a central source, the ionization parameter is evaluated at the Str\"{o}mgren radius, $R_\m{s}$, as
\begin{equation}
q_\m{ion}=\frac{Q_0}{4\pi R^2_\m{s} n_\m{H}},
\end{equation}
where $Q_0$ is the hydrogen ionizing photon production rate, and $R_\m{s}$ is defined by
\begin{equation}
Q_\m{0}=\frac{4\pi}{3}R^3_\m{s}n^2_\m{H}\alpha_\m{B}\epsilon,
\end{equation}
where $\alpha_\m{B}$ and $\epsilon$ are the case B recombination rate and the volume filling factor, respectively.
The ionization parameter can be also related to the escape fraction of ionizing photons that is key for cosmic reionization physics \citep[e.g.,][]{2014MNRAS.442..900N}.
These quantities and their redshift evolution have been studied up to $z\sim4$ using rest-frame optical emission lines observed with ground-based telescopes, beyond which the major diagnostic lines (e.g., H$\beta$ and \Oiii$\lambda$5007) are redshifted out of the near-infrared atmospheric windows.

The James Webb Space Telescope (JWST) has enabled the detection of rest-frame optical emission lines in galaxies at $z>4$, providing measurements of their metallicities, ionization states, and electron densities \citep[e.g.,][]{2022AA...665L...4S,2023MNRAS.518..425C,2023MNRAS.518..592K,2023ApJS..269...33N}.
However, recent JWST and ALMA joint analyses report electron densities from the optical lines an order of magnitude higher than those from the far-infrared (FIR) lines in the same galaxies \citep{2025ApJ...993..204H,2025ApJ...991L..38U}.
This is likely because the ISM consists of multiple zones with different densities and ionization states, as found in local galaxies \citep[e.g.,][]{2019AA...626A..23C} and predicted by theoretical models and simulations \citep[e.g.,][]{2017MNRAS.467.1300V,2019MNRAS.487.5902K,2020MNRAS.498.5541A}, which can be enhanced by clumpy structures \citep[e.g.,][]{2025ApJ...980..138H,2025NatAs...9.1553F} and AGN activity \citep[e.g.,][]{2023ApJ...959...39H,2023ApJ...954L...4K} in high-redshift galaxies.
In such a multi-zone ISM, the rest-frame optical lines are preferentially emitted from dense ionized gas, indicating that the optical lines alone provide a biased view of the ISM.
The FIR fine-structure lines from the ionized gas observed with ALMA, such as \Oiii88\mum, probe the low-density ionized gas owing to their low critical densities (Table \ref{tab_ncrit}), and are thus complementary and indispensable for a complete picture of the ISM in the early Universe.

Among the FIR lines, \Cii158\mum and \Oiii88\mum are the two brightest and the most widely used \citep[e.g.,][]{2026ARAA..64..493S}.
The \Cii158\mum line, mainly emitted from photodissociation regions (PDRs), is a good tracer of the neutral gas and correlates with the star formation rate (SFR) in local galaxies \citep{2014AA...568A..62D}, and has been detected in a large number of galaxies at $z=4-8$ by, e.g., the ALPINE \citep{2020AA...643A...1L,2020AA...643A...2B} and REBELS \citep{2022ApJ...931..160B} surveys \citep[see also][for the detection at $z=8.3$]{2020MNRAS.493.4294B}.
The \Oiii88\mum line arises from ionized gas, and has been detected in galaxies up to $z\sim14$ \citep[e.g.,][]{2018Natur.557..392H,2019PASJ...71...71H,2019ApJ...874...27T,2022MNRAS.515.1751W,2024MNRAS.527.6867A,2025ApJ...988...19S} since its first detection in a high-redshift galaxy at $z=7.2$ \citep{2016Sci...352.1559I}.

\begin{deluxetable}{lccc}
\tablecaption{Critical Densities of the FIR Fine-Structure Lines\label{tab_ncrit}}
\tablehead{\colhead{Line} & \colhead{$\lambda_\m{rest}$} & \colhead{$n_\m{crit}$} & \colhead{Collision Partner}\\
\colhead{} & \colhead{($\mu$m)} & \colhead{($\m{cm^{-3}}$)} & \colhead{}}
\startdata
\Oiii & 88.36 & $510$ & $e^-$\\
\Nii & 121.90 & $310$ & $e^-$\\
\Oi & 145.53 & $9.4\times10^{4}$ & H, H$_2$\\
\Cii & 157.74 & $2.8\times10^{3}$ & H, H$_2$\\
 &  & $50$ & $e^-$\\
\Nii & 205.18 & $48$ & $e^-$\\
\enddata
\tablecomments{The critical densities are taken from \citet{2013ARAA..51..105C}.
A gas temperature of 100 K is assumed for the collisions with H and H$_2$.}
\end{deluxetable}

\citet{2020ApJ...896...93H} observed both lines in galaxies at $z\sim6$ and found that the $L_\m{[OIII]}/L_\m{[CII]}$ ratios at $z>6$ are systematically higher than those of local galaxies, and suggested that a high ionization parameter and/or a low PDR covering fraction is responsible for the high ratios.
Subsequent studies have proposed additional or alternative explanations, including bursty star formation histories \citep{2020MNRAS.498.5541A,2024MNRAS.527.6867A,2026ApJ...998...26N}, starburst phases above the Kennicutt-Schmidt relation \citep{2021MNRAS.505.5543V}, high ionization parameters boosted by the merger-driven starbursts \citep{2022MNRAS.513.5621P,2025AA...704A..39K}, high gas densities \citep{2026arXiv260826708M}, and low C/O abundance ratios \citep{2022MNRAS.510.5603K,2025AA...702A.260N}.
In local galaxies, the $L_\m{[OIII]}/L_\m{[CII]}$ ratio is known to increase with the ionization state and specific SFR, and to decrease with metallicity \citep[e.g.,][]{2023ApJ...948....3U}.
Because all of these effects raise the $L_\m{[OIII]}/L_\m{[CII]}$ ratio in a similar manner, they cannot be disentangled with the two lines alone, and additional lines that probe the neutral gas independently of carbon, such as \Oi145\mum, are required.
In addition, a possible anti-correlation between the $L_\m{[OIII]}/L_\m{[CII]}$ ratio and the SFR or the bolometric luminosity has been suggested with the samples of six to nine galaxies \citep{2019PASJ...71...71H,2020ApJ...896...93H}, whose confirmation requires a larger sample than those available so far.

In this paper, we address these issues with our ALMA program, Systematic Exploration in the Reionization Epoch using Nebular And Dust Emission (SERENADE), which has observed \Oiii88\mum, \Cii158\mum, and the dust continuum in 18 UV-luminous galaxies at $z\sim6$, together with a compilation of the galaxies in the literature.
We further use our follow-up observations of \Oi145\mum, \Nii122\mum, \Nii205\mum, and CO lines for the three brightest targets to constrain the physical conditions of their ISM.
The dust properties and the ISM structures of the SERENADE galaxies are presented in the companion papers: \citet[][Paper II]{2024ApJ...971..161M} and \citet[][Paper III]{2026arXiv260826708M}.

This paper is organized as follows.
We describe our sample, observations, and the literature compilation in Section \ref{ss_obs}.
We present the line detections and the resulting scaling relations in Section \ref{ss_res}, and discuss the origins of the redshift evolution of the $L_\m{[OIII]}/L_\m{[CII]}$ ratio, its anti-correlation with the SFR, and the flattening of the $L_\m{line}-\m{SFR}$ relations in Section \ref{ss_dis}.
A summary is given in Section \ref{ss_summary}.
Throughout this paper, we assume a flat $\Lambda$CDM cosmology with $\Omega_\m{m}=0.3111$, $\Omega_\Lambda=0.6889$, and $H_0=67.66$ km s$^{-1}$ Mpc$^{-1}$ \citep{2020AA...641A...6P}, and a \citet{2003PASP..115..763C} initial mass function.
All magnitudes are in the AB system.

\section{Observational Datasets}\label{ss_obs}

\subsection{Sample Selection}\label{ss_sample}

\begin{figure}
\centering
\begin{minipage}{0.99\hsize}
\includegraphics[width=0.99\hsize, bb=9 5 393 322]{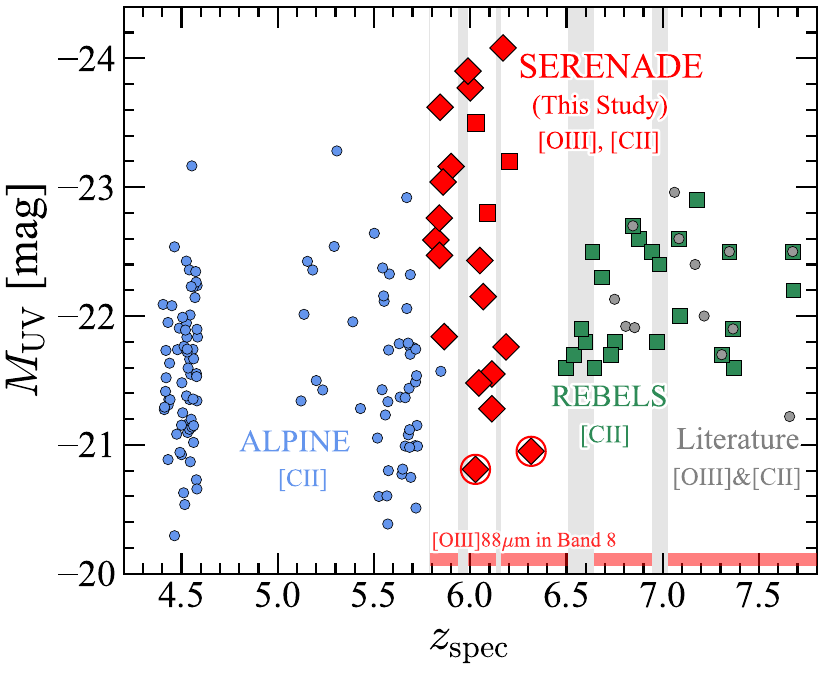}
\end{minipage}
\caption{
Absolute UV magnitudes and spectroscopic redshifts of the galaxies observed with ALMA.
The red diamonds are our 18 SERENADE targets, where the gravitationally lensed ones are additionally marked with the open circles, and the red squares are the three galaxies observed in the SERENADE pilot program \citep{2020ApJ...896...93H}.
The blue circles and green squares are the \Cii158$\mu$m-detected galaxies of the ALPINE \citep{2020AA...643A...1L,2020AA...643A...2B,2020ApJS..247...61F} and the REBELS \citep{2022ApJ...931..160B,2022MNRAS.515.3126I} surveys, respectively, and the gray circles are the galaxies observed in both \Oiii88\mum and \Cii158\mum in the literature (Table \ref{tab_literature}). The REBELS galaxies that are also observed in \Oiii88\mum are shown with the green squares with the gray circles.
The red bar at the bottom indicates the redshift ranges where \Oiii88\mum is observable in ALMA Band 8, excluding the frequencies of the low atmospheric transmission, which are shown with the gray shades.
Our targets are selected so that both \Oiii88\mum and \Cii158\mum are accessible with ALMA and that these lines are expected to be detected within a reasonable observing time, and they also fill the redshift gap between the ALPINE and REBELS samples.
}
\label{fig_SFR_z}
\end{figure}

\begin{deluxetable*}{lccccccccccccc}
\tablecaption{SERENADE Targets}
\label{tab_sample1}
\setlength{\tabcolsep}{3pt}
\tablehead{\colhead{Name} & \colhead{R.A.} & \colhead{Decl.} & \colhead{$z_\m{UV}$}& \colhead{$M_\m{UV}$}& \colhead{$EW^\m{0}_\m{Ly\alpha}$}& \colhead{Reference}& \colhead{ID in the Reference}\\
\colhead{}& \colhead{}& \colhead{}& \colhead{}& \colhead{(ABmag)}& \colhead{(\AA)}&} 
\startdata
J020038$-$021052 & 02:00:38.83 & $-$02:10:52.0 & 6.119$\,$(Ly$\alpha$) & $>-21.55$ & $542.2\pm271.1$ & 1 & \nodata\\
J021033$-$052304 & 02:10:33.83 & $-$05:23:04.4 & 5.89$\,$(Abs) & $-23.16\pm0.07$ & \nodata & 2,3 & J0210-0523\\
J021041$-$055917 & 02:10:41.29 & $-$05:59:18.0 & 5.82$\,$(Abs) & $-22.59\pm0.13$ & \nodata & 2 & J0210-0559\\
J021244$-$015824 & 02:12:44.75 & $-$01:58:24.6 & 6.0$\,$(Abs) & $-23.77\pm0.04$ & \nodata & 4,3 & J0212-0158\\
J021735$-$051032 & 02:17:35.33 & $-$05:10:32.4 & 6.12$\,$(Ly$\alpha$) & $-21.28\pm0.08$ & $46.8\pm8.4$ & 5 & J021735.33-051032.6\\
J021807$-$045841 & 02:18:07.15 & $-$04:58:41.7 & 6.05$\,$(Ly$\alpha$) & $-21.48\pm0.05$ & $27.6\pm4.1$ & 5 & J021807.14-045841.5\\
J021838$-$050943 & 02:18:38.91 & $-$05:09:44.0 & 6.19$\,$(Ly$\alpha$) & $-21.76\pm0.10$ & $39.4\pm6.0$ & 5 & J021838.90-050944.0\\
J022023$-$050431 & 02:20:22.92 & $-$05:04:32.0 & 5.85$\,$(Ly$\alpha$) & $-22.47\pm0.03$ & \nodata & 6 & \nodata\\
J022627$-$045238 & 02:26:27.02 & $-$04:52:38.4 & 6.076$\,$(Ly$\alpha$) & $-22.15\pm0.01$ & $50$ & 7 & WMH 5\\
J024801$-$033258$^\dagger$ & 02:48:01.42 & $-$03:32:58.4 & 6.031$\,$(Ly$\alpha$) & $-20.81\pm0.05$ & $21.1\pm2.8$ & 8,9 & A383-2211\\
J045408$-$030014$^\dagger$ & 04:54:08.56 & $-$03:00:14.8 & 6.322$\,$(Ly$\alpha$) & $-20.95\pm0.10$ & $8.2\pm1.4$ & 10 & MACS 0454-1251\\
J085723$+$014254 & 08:57:23.94 & $+$01:42:54.4 & 5.846$\,$(Ly$\alpha$) & $-22.76\pm0.07$ & $5.1\pm0.1$ & 2,3 & J0857+0142\\
J091436$+$044231 & 09:14:36.47 & $+$04:42:31.8 & 5.84$\,$(Abs) & $-23.62\pm0.04$ & \nodata & 11,3 & J0914+0442\\
J100008$+$021136 & 10:00:08.80 & $+$02:11:36.3 & 5.866$\,$(Ly$\alpha$) & $-21.84\pm0.01$ & $31.5\pm27.0$ & 12 & B20\\
J100634$+$030005 & 10:06:33.52 & $+$03:00:05.3 & 5.85$\,$(Abs) & $-23.04\pm0.03$ & \nodata & 11,3 & J1006+0300\\
J114412$-$000613 & 11:44:11.80 & $-$00:06:12.7 & 6.05$\,$(Ly$\alpha$) & $-22.43\pm0.12$ & \nodata & 6 & \nodata\\
J135348$-$001026 & 13:53:48.55 & $-$00:10:26.3 & 6.2$\,$(Break) & $-24.08\pm0.03$ & \nodata & 13,3 & J135348.55-001026.5\\
J142824$+$015934 & 14:28:24.71 & $+$01:59:34.4 & 6.02$\,$(Break) & $-23.90\pm0.05$ & \nodata & 11,3 & J1428+0159\\
\enddata
\tablecomments{Errors are $1\sigma$. The absolute UV magnitudes at rest-frame 1500\,\AA\ and the rest-frame Ly$\alpha$ equivalent widths are taken from \citet{2024ApJ...971..161M}, and the redshifts are taken from the references listed in the seventh column. \\
$^\dagger$ Lensed galaxies.
Lens magnification factors are 2.5 and 4.4 for J024801-033258 and J045408-030014, respectively. Their absolute magnitudes are corrected for the magnification factors.\\}
\vspace{-9pt}
\tablerefs{(1) Ono et al. in prep.; (2) \citet{2016ApJ...828...26M}; (3) \citet{2020ApJ...902..117H}; (4) \citet{2018PASJ...70S..35M}; (5) \citet{2012MNRAS.422.1425C}; (6) Sawicki et al. in prep.; (7) \citet{2003AA...405L..19C}; (8) \citet{2014ApJ...792...76B}; (9) \citet{2018MNRAS.479.1180M}; (10) \citet{2016ApJ...817...11H}; (11) \citet{2018ApJS..237....5M}; (12) \citet{2012ApJ...760..128M}; (13) \citet{2019ApJ...883..183M}.}
\end{deluxetable*}

We construct our target sample from galaxies at $z\sim6$ whose spectroscopic redshifts were available at the time of the proposal submission.
We require that (i) the redshift is determined with a sufficient accuracy that both \Oiii88\mum and \Cii158\mum fall in the ALMA bands, (ii) the source is observable from ALMA, and (iii) the lines are expected to be detected within a reasonable observing time given the UV luminosity.
For the galaxies whose redshifts are determined from the Ly$\alpha$ line, we exclude those with broad Ly$\alpha$ emission with a velocity width larger than $1000$ km s$^{-1}$, which indicates the presence of an AGN.
We select a total of 18 galaxies at $z=5.822-6.316$, whose properties are summarized in Table \ref{tab_sample1}.
The sample includes two gravitationally lensed galaxies, J024801$-$033258 and J045408$-$030014, and covers a wide dynamic range in the UV magnitude, $M_\m{UV}=-20.8$ to $-24.1$.
Four of our targets are very luminous ($M_\m{UV}<-23.5$), close to the magnitude range where AGNs dominate the UV luminosity function \citep[$M_\m{UV}\lesssim-24$;][]{2022ApJS..259...20H}, but their rest-frame UV spectra show no AGN features, and our conclusions do not change if these galaxies are excluded.
Figure \ref{fig_SFR_z} presents the UV magnitudes and the spectroscopic redshifts of our targets, together with those of the galaxies observed with ALMA in the literature.
Our targets fill the redshift gap between the ALPINE ($z=4-6$) and REBELS ($z=6.5-7.7$) samples.

\subsection{ALMA Observations}\label{ss_alma}

\begin{deluxetable*}{llccccc}
\tablecaption{Summary of the ALMA Observations}
\label{tab_alma}

\setlength{\tabcolsep}{4pt}
\tablehead{\colhead{Program ID} & \colhead{Name} & \colhead{Line} & \colhead{Band} & \colhead{Beam Size} & \colhead{$t_\m{int}$} & \colhead{$\sigma_\m{cont}$}\\
\colhead{}& \colhead{}& \colhead{}& \colhead{}& \colhead{(\arcsec)}& \colhead{(min)}& \colhead{($\mu$Jy beam$^{-1}$)}}
\startdata
2022.1.00055.S & J020038$-$021052 & \Cii158\mum & 6 & $0.82\times0.73$ & 14.6 & 35\\
 & J020038$-$021052 & \Oiii88\mum & 8 & $0.67\times0.58$ & 85.7 & 78\\
 & J021033$-$052304 & \Oiii88\mum & 8 & $0.71\times0.54$ & 17.6 & 215\\
 & J021041$-$055917 & \Cii158\mum & 7 & $1.34\times0.60$ & 13.6 & 39\\
 & J021244$-$015824 & \Cii158\mum & 6 & $0.83\times0.68$ & 5.0 & 61\\
 & J021244$-$015824 & \Oiii88\mum & 8 & $0.69\times0.59$ & 12.6 & 192\\
 & J021735$-$051032 & \Cii158\mum & 6 & $0.81\times0.68$ & 25.2 & 26\\
 & J021807$-$045841 & \Cii158\mum & 6 & $1.01\times0.67$ & 36.3 & 18\\
 & J021838$-$050943 & \Cii158\mum & 6 & $1.11\times0.67$ & 31.8 & 19\\
 & J022023$-$050431 & \Cii158\mum & 7 & $0.90\times0.67$ & 7.6 & 44\\
 & J022023$-$050431 & \Oiii88\mum & 8 & $1.03\times0.45$ & 27.7 & 168\\
 & J022627$-$045238 & \Oiii88\mum & 8 & $0.74\times0.56$ & 31.8 & 140\\
 & J024801$-$033258 & \Cii158\mum & 6 & $0.96\times0.64$ & 104.3 & 22\\
 & J045408$-$030014 & \Cii158\mum & 6 & $0.85\times0.71$ & 13.6 & 34\\
 & J045408$-$030014 & \Oiii88\mum & 8 & $0.69\times0.55$ & 28.2 & 69\\
 & J085723$+$014254 & \Cii158\mum & 7 & $0.95\times0.66$ & 7.6 & 47\\
 & J085723$+$014254 & \Oiii88\mum & 8 & $0.65\times0.53$ & 26.2 & 184\\
 & J091436$+$044231 & \Cii158\mum & 7 & $0.85\times0.70$ & 7.6 & 46\\
 & J091436$+$044231 & \Oiii88\mum & 8 & $0.64\times0.54$ & 12.1 & 151\\
 & J100008$+$021136 & \Cii158\mum & 7 & $0.91\times0.65$ & 53.4 & 24\\
 & J100634$+$030005 & \Cii158\mum & 7 & $0.88\times0.69$ & 7.6 & 41\\
 & J100634$+$030005 & \Oiii88\mum & 8 & $0.72\times0.52$ & 18.1 & 143\\
 & J114412$-$000613 & \Cii158\mum & 6 & $0.86\times0.72$ & 5.0 & 44\\
 & J114412$-$000613 & \Oiii88\mum & 8 & $0.69\times0.60$ & 21.2 & 142\\
 & J135348$-$001026 & \Cii158\mum & 6 & $0.87\times0.68$ & 5.0 & 47\\
 & J135348$-$001026 & \Oiii88\mum & 8 & $0.71\times0.61$ & 15.1 & 126\\
 & J142824$+$015934 & \Cii158\mum & 6 & $0.88\times0.68$ & 5.0 & 51\\
 & J142824$+$015934 & \Oiii88\mum & 8 & $0.69\times0.60$ & 11.6 & 295\\
\hline
2023.1.00413.S & J091436$+$044231 & CO(6--5) & 3 & $0.66\times0.46$ & 6.0 & 27\\
 & J091436$+$044231 & \Nii205\mum & 6 & $0.67\times0.61$ & 21.2 & 22\\
 & J091436$+$044231 & \Cii158\mum & 7 & $0.21\times0.17$ & 84.7 & 16\\
 & J091436$+$044231 & \Oi145\mum & 7 & $0.81\times0.66$ & 60.5 & 27\\
 & J091436$+$044231 & \Nii122\mum & 7 & $0.68\times0.62$ & 26.7 & 36\\
 & J100634$+$030005 & CO(6--5) & 3 & $0.65\times0.48$ & 15.1 & 15\\
 & J100634$+$030005 & \Nii205\mum & 6 & $0.77\times0.66$ & 53.4 & 20\\
 & J100634$+$030005 & \Oi145\mum & 7 & $0.75\times0.66$ & 37.3 & 23\\
 & J100634$+$030005 & \Cii158\mum & 7 & $0.23\times0.19$ & 214.2 & 27\\
 & J135348$-$001026 & CO(3--2) & 1 & $1.23\times0.92$ & 193.5 & 13\\
 & J135348$-$001026 & CO(6--5) & 3 & $0.68\times0.48$ & 11.1 & 18\\
 & J135348$-$001026 & \Nii205\mum & 5 & $0.82\times0.69$ & 44.9 & 26\\
 & J135348$-$001026 & \Cii158\mum & 6 & $0.20\times0.17$ & 56.4 & 23\\
 & J135348$-$001026 & \Oi145\mum & 7 & $1.25\times1.00$ & 90.7 & 22\\
 & J135348$-$001026 & \Nii122\mum & 7 & $1.05\times0.89$ & 41.8 & 31\\
\enddata
\end{deluxetable*}

We conducted ALMA observations targeting \Oiii88\mum, \Cii158\mum, and the dust continuum emission of our sample in Cycle 9 (Program ID: 2022.1.00055.S, PI: Y. Harikane) with a total observing time of 47.2 hours.
The observations were designed as detection experiments.
We requested compact array configurations that provide synthesized beams of $\sim0\farcs5-1\farcs0$, which are large enough not to resolve out the extended line emission while keeping the sensitivity required for the detections.
The required sensitivities were estimated from the UV luminosities of the targets by assuming the $L_\m{[CII]}-\m{SFR}$ relation of \citet{2014AA...568A..62D} and the $L_\m{[OIII]}/L_\m{[CII]}$ ratios of \citet{2020ApJ...896...93H}.
The \Oiii88\mum and \Cii158\mum lines were observed for 12 and 16 targets, respectively, and both lines were observed for 10 targets.
For J022627$-$045238, we observed only \Oiii88\mum because its \Cii158\mum emission had already been detected \citep{2015ApJ...807..180W}.
The observations are summarized in Table \ref{tab_alma}.

In addition, we carried out follow-up observations of the three bright targets, J091436$+$044231, J100634$+$030005, and J135348$-$001026, in Cycle 10 (Program ID: 2023.1.00413.S, PI: Y. Harikane), targeting \Oi145\mum, \Nii122\mum, \Nii205\mum, CO(6--5), and the high-resolution \Cii158\mum emission.
The \Nii122\mum observation of J100634$+$030005 was not scheduled.
For J135348$-$001026, we additionally observed CO(3--2) in Band 1.
The \Oi145\mum line is a good probe of the neutral gas in PDRs.
Although the \Oi63\mum line is intrinsically brighter \citep[e.g.,][]{2024AA...682A.166F,2025PASJ...77..139I}, it is often optically thick and suffers from self-absorption because its lower level is the ground state of neutral oxygen, whereas \Oi145\mum remains optically thin \citep{1985ApJ...291..722T}.
The \Nii122\mum/\Nii205\mum ratio provides a measurement of the electron density of the ionized gas, and the CO lines provide an estimate of the molecular gas mass.
These observations are also summarized in Table \ref{tab_alma}.
The data were reduced and calibrated with the standard ALMA pipelines (version 2022.2.0.64 for the Cycle 9 data, and versions 2023.1.0.124 and 2024.1.0.8 for the Cycle 10 data) in the Common Astronomy Software Applications \citep[{\sc casa};][]{2007ASPC..376..127M} versions 6.4.1, 6.5.4, and 6.6.1, respectively.
We subtracted the continuum from the visibilities of all the targets, regardless of continuum detection, with the {\sc uvcontsub} task, by fitting a first-order polynomial to the three spectral windows free from the target line.
The line cubes and the continuum images were then produced with the {\sc tclean} task in {\sc casa} version 6.4.1 with natural weighting.
We did not apply any deconvolution, and all the measurements in this paper are made in the dirty images.
Because the continuum is determined over the line-free bandwidth of $5.6$ GHz, which is much wider than the velocity ranges of the lines, the uncertainty of the continuum level increases the uncertainties of the line fluxes by only $\lesssim8\%$.
For the galaxies without continuum detections, we confirm that the line fluxes measured in the cubes without the continuum subtraction agree with those with the subtraction within the uncertainties, with a root-mean-square difference of $0.6\sigma$.

The dust continuum properties of our targets, including the infrared luminosities integrated over $8-1000\ \mu$m, $L_\m{IR}$, and the dust temperatures, are derived in \citet{2024ApJ...971..161M}, from which we take the SFRs used in this paper.
They fit an optically thin modified blackbody including the effect of the cosmic microwave background (CMB) to the continuum fluxes in two bands at rest-frame $\sim90$ and $\sim160\ \mu$m, assuming a dust temperature of 45 K for the galaxies whose dust temperatures are not constrained.
The SFRs are calculated from the UV luminosities, obtained from $M_\m{UV}$ (Table \ref{tab_sample1}), and the infrared luminosities following the conversion factors of \citet{2014ARAA..52..415M} with a \citet{2003PASP..115..763C} initial mass function,
\begin{equation}\label{eq_sfruv}
\m{SFR}_\m{UV}/[M_\odot\ \m{yr^{-1}}]=0.76\times10^{-28}L_\m{UV}/[\m{erg\ s^{-1}\ Hz^{-1}}],
\end{equation}

\begin{equation}\label{eq_sfrir}
\m{SFR}_\m{IR}/[M_\odot\ \m{yr^{-1}}]=2.64\times10^{-44}L_\m{IR}/[\m{erg\ s^{-1}}],
\end{equation}

\begin{deluxetable*}{lccccccccccccc}
\tablecaption{SERENADE ALMA {\sc[Oiii]}88$\mu$m and {\sc[Cii]}158$\mu$m Observations}
\label{tab_sample2}
\tabletypesize{\fontsize{6.3}{7.9}\selectfont}
\setlength{\tabcolsep}{1pt}
\tablehead{\colhead{Name} & \colhead{$z_\m{ALMA}$} & \colhead{$\m{FWHM_{[OIII]}}$} & \colhead{$\m{FWHM_{[CII]}}$} & \colhead{$\m{log}L_\m{IR}$}& \colhead{$\m{SFR_\m{UV+IR}}$}& \colhead{$F_\m{[OIII]88\mu m}$}& \colhead{$F_\m{[CII]158\mu m}$} & \colhead{$L_\m{[OIII]88\mu m}$}& \colhead{$L_\m{[CII]158\mu m}$}\\
\colhead{}& \colhead{}& \colhead{($\m{km\ s^{-1}}$)}& \colhead{($\m{km\ s^{-1}}$)}& \colhead{($L_\odot$)}& \colhead{($M_\odot\ \m{yr^{-1}}$)}& \colhead{($\m{Jy\ km\ s^{-1}}$)}& \colhead{($\m{Jy\ km\ s^{-1}}$)}& \colhead{($L_\odot$)}& \colhead{($L_\odot$)}} 
\startdata
J020038$-$021052 & $6.1120\pm0.0008$ & \nodata & $547\pm39$ & $11.9^{+0.7}_{-0.2}$ & $84.1^{+337.3}_{-31.9}$ & $<1.98\,(2\sigma)$ & $0.65\pm0.11\,(5.9\sigma)$ & $<3.5\times10^{9}$ & $(6.6\pm1.1)\times10^{8}$\\
J021033$-$052304 & $5.9007\pm0.0003$ & $448\pm16$ & \nodata & $12.3^{+0.1}_{-0.1}$ & $274^{+55}_{-44}$ & $4.24\pm0.49\,(8.7\sigma)$ & \nodata & $(7.2\pm0.8)\times10^{9}$ & \nodata\\
J021041$-$055917 & $5.8216\pm0.0005$ & \nodata & $235\pm26$ & $<11.6$ & $37.0^{+14.9}_{-5.3}$ & \nodata & $0.49\pm0.11\,(4.3\sigma)$ & \nodata & $(4.6\pm1.1)\times10^{8}$\\
J021244$-$015824 & \nodata & \nodata & \nodata & $<11.7$ & $110^{+18}_{-5}$ & $<3.75\,(2\sigma)$ & $<1.19\,(2\sigma)$ & $<6.6\times10^{9}$ & $<1.2\times10^{9}$\\
J021735$-$051032 & \nodata & \nodata & \nodata & $<11.3$ & $11.1^{+7.1}_{-1.0}$ & \nodata & $<0.63\,(2\sigma)$ & \nodata & $<6.3\times10^{8}$\\
J021807$-$045841 & $6.0450\pm0.0006$ & \nodata & $141\pm31$ & $<11.2$ & $13.3^{+5.6}_{-0.7}$ & \nodata & $0.06\pm0.02\,(2.8\sigma)$ & \nodata & $(6.3\pm2.3)\times10^{7}$\\
J021838$-$050943 & $6.1860\pm0.0003$ & \nodata & $196\pm13$ & $<11.2$ & $17.2^{+5.9}_{-1.9}$ & \nodata & $0.55\pm0.10\,(5.8\sigma)$ & \nodata & $(5.8\pm1.0)\times10^{8}$\\
J022023$-$050431 & $5.8397\pm0.0015$ & $497\pm158$ & $400\pm92$ & $<11.7$ & $33.1^{+17.7}_{-1.1}$ & $3.92\pm1.45\,(2.7\sigma)$ & $0.09\pm0.02\,(4.1\sigma)$ & $(6.6\pm2.4)\times10^{9}$ & $(8.1\pm2.0)\times10^{7}$\\
J022627$-$045238 & $6.0672\pm0.0010$ & $592\pm56$ & $251\pm15$$^\ddagger$ & $11.2^{+0.5}_{-0.2}$ & $41.4^{+36.3}_{-6.2}$ & $6.09\pm1.11\,(5.5\sigma)$ & $0.66\pm0.07\,(9.3\sigma)$$^\ddagger$ & $(1.1\pm0.2)\times10^{10}$ & $(6.6\pm0.7)\times10^{8}$$^\ddagger$\\
J024801$-$033258$^\dagger$ & $6.0271\pm0.0004$ & \nodata & $288\pm23$ & $<11.0$ & $7.2^{+3.5}_{-0.4}$ & \nodata & $0.59\pm0.08\,(7.4\sigma)$ & \nodata & $(2.3\pm0.3)\times10^{8}$\\
J045408$-$030014$^\dagger$ & $6.3164\pm0.0003$ & $327\pm20$ & $196\pm12$ & $<11.5$ & $8.2^{+11.1}_{-0.9}$ & $2.29\pm0.18\,(12.9\sigma)$ & $2.10\pm0.26\,(8.1\sigma)$ & $(9.8\pm0.8)\times10^{8}$ & $(5.0\pm0.6)\times10^{8}$\\
J085723$+$014254 & $5.8397\pm0.0002$ & $160\pm14$ & $200\pm8$ & $<11.5$ & $43.2^{+11.6}_{-3.3}$ & $2.93\pm0.19\,(15.6\sigma)$ & $1.69\pm0.13\,(13.3\sigma)$ & $(4.9\pm0.3)\times10^{9}$ & $(1.6\pm0.1)\times10^{9}$\\
J091436$+$044231 & $5.8439\pm0.0003$ & $581\pm33$ & $490\pm20$ & $13.4^{+0.2}_{-0.6}$ & $2800^{+1600}_{-2000}$ & $2.03\pm0.26\,(7.7\sigma)$ & $3.63\pm0.30\,(12.0\sigma)$ & $(3.4\pm0.4)\times10^{9}$ & $(3.5\pm0.3)\times10^{9}$\\
J100008$+$021136 & $5.8650\pm0.0006$ & \nodata & $254\pm32$ & $<11.1$ & $18.5^{+4.5}_{-0.2}$ & \nodata & $0.33\pm0.09\,(3.8\sigma)$ & \nodata & $(3.2\pm0.8)\times10^{8}$\\
J100634$+$030005 & $5.8584\pm0.0001$ & $318\pm15$ & $253\pm9$ & $11.6^{+0.3}_{-0.2}$ & $98.1^{+41.9}_{-15.7}$ & $2.33\pm0.21\,(10.9\sigma)$ & $2.39\pm0.16\,(15.3\sigma)$ & $(4.0\pm0.4)\times10^{9}$ & $(2.3\pm0.1)\times10^{9}$\\
J114412$-$000613 & \nodata & \nodata & \nodata & $<11.6$ & $31.9^{+14.6}_{-4.2}$ & $<3.42\,(2\sigma)$ & $<0.78\,(2\sigma)$ & $<6.0\times10^{9}$ & $<7.8\times10^{8}$\\
J135348$-$001026 & $6.1695\pm0.0001$ & $316\pm22$ & $482\pm6$ & $12.9^{+0.2}_{-0.1}$ & $986^{+492}_{-173}$ & $1.86\pm0.52\,(3.6\sigma)$ & $9.49\pm0.38\,(25.3\sigma)$ & $(3.4\pm0.9)\times10^{9}$ & $(9.8\pm0.4)\times10^{9}$\\
J142824$+$015934 & $5.9881\pm0.0002$ & \nodata & $321\pm11$ & $12.9^{+0.6}_{-0.4}$ & $964^{+2506}_{-506}$ & $<6.88\,(2\sigma)$ & $5.53\pm0.33\,(16.9\sigma)$ & $<1.2\times10^{10}$ & $(5.4\pm0.3)\times10^{9}$\\
\enddata
\tablecomments{Errors are $1\sigma$ and upper limits are $2\sigma$.
The infrared luminosities and the SFRs are taken from \citet{2024ApJ...971..161M} (Section \ref{ss_alma}).
The FWHMs are measured by fitting the Gaussian functions to the spectra (Section \ref{ss_det}). 
\\
$^\dagger$ Lensed galaxies.
Lens magnification factors are 2.5 and 4.4 for J024801-033258 and J045408-030014, respectively. Their IR luminosity, star formation rate, line luminosities are corrected for the magnification factors, while the observed line fluxes are not.\\
$^\ddagger$ The \Cii158\mum FWHM, flux, and luminosity are taken from \citet{2015ApJ...807..180W}.
}
\end{deluxetable*}

\noindent and the total SFR is defined as $\m{SFR_{UV+IR}}=\m{SFR_{UV}}+\m{SFR_{IR}}$, which ranges from $7.2$ to $2800\ M_\odot\ \m{yr^{-1}}$ in our sample.
For the galaxies not detected in the dust continuum, we adopt $\m{SFR_{IR}}=0$ and include the SFR corresponding to the upper limit of $L_\m{IR}$ in the upper error of $\m{SFR_{UV+IR}}$.
The line and continuum measurements are summarized in Table \ref{tab_sample2}.
The kinematics of the SERENADE galaxies will be presented in D. Sun et al. (in preparation).

\subsection{Literature Sample}\label{ss_lit}

\begin{deluxetable*}{lcccccccccl}
\tablecaption{Summary of High-Redshift Galaxies with \Cii158\mum and/or \Oiii88\mum Observations in the Literature}
\label{tab_literature}
\tabletypesize{\scriptsize}
\renewcommand{\arraystretch}{0.85}
\setlength{\tabcolsep}{1.0pt}
\tablehead{\colhead{Name} & \colhead{R.A.} & \colhead{Decl.} & \colhead{$z$} & \colhead{$M_\m{UV}$}& \colhead{$EW^0_\m{Ly\alpha}$}& \colhead{$\m{log}L_\m{IR}$}& \colhead{$\m{SFR_\m{UV+IR}}$}& \colhead{$L_\m{[OIII]88\mu m}$}& \colhead{$L_\m{[CII]158\mu m}$}& \colhead{Reference}\\[-6pt]
\colhead{}& \colhead{}& \colhead{}& \colhead{}& \colhead{(ABmag)}& \colhead{(\AA)}& \colhead{($L_\odot$)}& \colhead{($M_\odot\ \m{yr^{-1}}$)}& \colhead{($L_\odot$)}& \colhead{($L_\odot$)}& \colhead{}} 
\startdata
JADES-GS-z14-0 & 03:32:19.90 & $-$27:51:20.3 & \,14.18 & $-20.8$ & $<3.3$ & $<10.9$ & $7.1_{-0.0}^{+4.3}$ & $(2.1\pm0.5)\times10^{8}$ & $<4.0\times10^{7}$ &1,2,3,4\\
GHZ2 & 00:13:59.74 & $-$30:19:29.1 & \,12.34 & $-20.5$ & $<6.7$ & $<10.6$ & $5.4_{-0.0}^{+2.2}$ & $(1.7\pm0.4)\times10^{8}$ & \nodata &5,6,7,8\\
UNCOVER-37126 & 00:14:21.63 & $-$30:21:35.1 & \,10.2 & $-20.0$ & \nodata & $<10.5$ & $3.4_{-0.0}^{+1.6}$ & $<1.3\times10^{8}$ & \nodata &9,10\\
UHZ1 & 00:14:16.10 & $-$30:22:40.3 & \,10.073 & $-18.9$ & \nodata & $<10.2$ & $1.3_{-0.0}^{+0.8}$ & $<4.0\times10^{7}$ & \nodata &9,11\\
DHZ1 & 00:14:28.13 & $-$30:25:31.9 & \,9.311 & $-21.7$ & $0.46\pm0.14$ & $<10.7$ & $15.7_{-0.0}^{+2.7}$ & $(1.1\pm0.3)\times10^{9}$ & \nodata &9,12\\
MACS1149-JD1 & 11:49:33.59 & $+$22:24:45.8 & \,9.110 & $-19.4$ & $<5.1$ & $<9.7$ & $1.9_{-0.0}^{+0.3}$ & $(7.4\pm1.6)\times10^{7}$ & $(1.2\pm0.3)\times10^{7}$ &13,14,15\\
UNCOVER-10646 & 00:14:32.87 & $-$30:24:22.9 & \,8.508 & $-21.3$ & \nodata & $<10.7$ & $11.7_{-0.0}^{+2.4}$ & $(1.6\pm0.3)\times10^{9}$ & \nodata &9,10\\
ID4590 & 07:23:26.25 & $-$73:26:57.0 & \,8.496 & $-17.9$ & \nodata & $<10.3$ & $0.5_{-0.0}^{+0.9}$ & $(3.6\pm1.0)\times10^{7}$ & $<4.6\times10^{6}$ &16\\
MACS0416-Y1 & 04:16:09.40 & $-$24:05:35.5 & \,8.312 & $-21.0$ & $<11.1$ & $11.2_{-0.1}^{+0.1}$ & $23.8_{-3.0}^{+2.0}$ & $(1.3\pm0.3)\times10^{9}$ & $(1.4\pm0.2)\times10^{8}$ &17,18,19\\
REBELS-18 & 09:57:47.90 & $+$02:20:43.7 & \,7.675 & $-22.5$ & \nodata & $11.5_{-0.2}^{+0.2}$ & $69.6_{-13.2}^{+20.3}$ & $(3.3\pm0.6)\times10^{9}$ & $(1.1\pm0.1)\times10^{9}$ &20,21,22\\
z7-GSD-3811 & 03:32:32.03 & $-$27:45:37.1 & \,7.659 & $-21.2$ & $15.6\pm4.7$ & $<10.8$ & $10.5_{-0.0}^{+3.1}$ & $(1.6\pm0.6)\times10^{8}$ & $<2.7\times10^{7}$ &23,24,25\\
REBELS-40 & 23:50:34.66 & $-$43:32:32.5 & \,7.365 & $-21.9$ & \nodata & $11.5_{-0.2}^{+0.2}$ & $49.0_{-12.2}^{+17.2}$ & $(2.2\pm0.6)\times10^{9}$ & $(4.8\pm1.5)\times10^{8}$ &20,21,22\\
REBELS-12 & 02:25:07.94 & $-$05:06:40.7 & \,7.352 & $-22.5$ & \nodata & $11.7_{-0.2}^{+0.2}$ & $86.8_{-22.3}^{+31.4}$ & $(1.7\pm0.3)\times10^{9}$ & $(5.5\pm2.1)\times10^{8}$ &20,22,21\\
REBELS-12-2 & 02:25:07.88 & $-$05:06:51.2 & \,7.351 & \nodata & \nodata & $11.6_{-0.3}^{+0.3}$ & $43.2_{-22.7}^{+37.0}$ & $(2.1\pm0.9)\times10^{9}$ & $(6.7\pm1.7)\times10^{8}$ &20,26\\
REBELS-25 & 10:00:32.34 & $+$01:44:31.1 & \,7.308 & $-21.7$ & \nodata & $12.2_{-0.2}^{+0.2}$ & $172_{-53}^{+85}$ & $(3.3\pm0.5)\times10^{9}$ & $(1.8\pm0.2)\times10^{9}$ &20,27,22,21\\
SXDF-NB1006-2 & 02:18:56.54 & $-$05:19:58.9 & \,7.215 & $-22.0$ & $22.3\pm6.8$ & $<10.5$ & $21.5_{-0.0}^{+1.5}$ & $(1.3\pm0.3)\times10^{9}$ & $(1.2\pm0.5)\times10^{8}$ &28,29,30\\
B14-65666 & 10:01:40.69 & $+$01:54:52.5 & \,7.168 & $-22.4$ & $3.7\pm1.4$ & $11.6_{-0.3}^{+0.6}$ & $73.4_{-20.1}^{+114.7}$ & $(3.4\pm0.4)\times10^{9}$ & $(1.1\pm0.1)\times10^{9}$ &31,32,33,34\\
COSMOS13679 & 10:00:23.77 & $+$02:20:37.1 & \,7.145 & $-21.5$ & $15.1$ & $<10.9$ & $13.1_{-0.0}^{+4.2}$ & \nodata & $(7.0\pm1.5)\times10^{7}$ &35,36\\
A1689-zD1 & 13:11:29.90 & $-$01:19:18.7 & \,7.133 & $-19.8$ & $<18$ & $11.4_{-0.1}^{+0.1}$ & $28.3_{-5.2}^{+6.6}$ & $(1.30\pm0.02)\times10^{9}$ & $(5.8\pm0.1)\times10^{8}$ &37,38,39,40\\
REBELS-14 & 02:26:46.19 & $-$04:59:53.5 & \,7.083 & $-22.6$ & $14.6\pm3.0$ & $11.5_{-0.2}^{+0.2}$ & $70.8_{-14.2}^{+20.3}$ & $(3.2\pm0.5)\times10^{9}$ & $(3.4\pm1.4)\times10^{8}$ &20,21,22,41\\
UVISTA-Z-001 & 10:00:43.36 & $+$02:37:51.3 & \,7.061 & $-23.0$ & \nodata & $11.3_{-0.3}^{+0.7}$ & $72.3_{-10.1}^{+81.1}$ & $(2.0\pm0.5)\times10^{9}$ & $(6.7\pm1.1)\times10^{8}$ &42,43\\
BDF-521 & 22:27:46.66 & $-$35:07:07.7 & \,7.008 & $-20.3$ & $64$ & $<11.0$ & $4.5_{-0.0}^{+5.0}$ & \nodata & $<4.4\times10^{7}$ &44,45\\
IOK-1 & 13:23:59.80 & $+$27:24:55.8 & \,6.96 & $-21.4$ & $43$ & $<11.1$ & $12.4_{-0.0}^{+6.0}$ & \nodata & $<5.0\times10^{7}$ &46,47,48\\
SPT0311-58-E & 03:11:33.14 & $-$58:23:33.4 & \,6.900 & \nodata & \nodata & $12.7_{-0.1}^{+0.1}$ & $466_{-122}^{+122}$ & $(6.9\pm0.7)\times10^{9}$ & $(5.4\pm0.5)\times10^{9}$ &49\\
SPT0311-58-W & 03:11:33.14 & $-$58:23:33.4 & \,6.900 & \nodata & \nodata & $13.5_{-0.1}^{+0.1}$ & $3300_{-700}^{+700}$ & $(5.7\pm1.1)\times10^{9}$ & $(1.0\pm0.2)\times10^{10}$ &49\\
COS-3018555981 & 10:00:30.18 & $+$02:15:59.8 & \,6.854 & $-21.9$ & $<1.9$ & $10.9_{-0.2}^{+0.5}$ & $27.9_{-3.0}^{+17.4}$ & $(3.2\pm0.6)\times10^{9}$ & $(4.0\pm0.3)\times10^{8}$ &43,50,51\\
REBELS-39 & 10:03:05.25 & $+$02:18:42.7 & \,6.848 & $-22.7$ & $10.0\pm1.7$ & $11.6_{-0.2}^{+0.2}$ & $83.6_{-16.2}^{+24.3}$ & $(3.7\pm0.6)\times10^{9}$ & $(7.8\pm2.0)\times10^{8}$ &20,21,22,41\\
SDF-46975 & 13:23:43.88 & $+$27:20:30.0 & \,6.844 & $-21.5$ & $43$ & $<11.0$ & $13.6_{-0.0}^{+5.3}$ & \nodata & $<5.4\times10^{7}$ &44,47\\
REBELS-39-2 & 10:03:05.31 & $+$02:18:44.6 & \,6.838 & $-20.5$ & \nodata & $<11.5$ & $15.5_{-10.1}^{+22.3}$ & $(1.7\pm0.5)\times10^{9}$ & $(4.2\pm1.4)\times10^{8}$ &20,52\\
COS-2987030247 & 10:00:29.87 & $+$02:13:02.5 & \,6.808 & $-21.9$ & $16.2\pm5.4$ & $<10.7$ & $20.0_{-0.0}^{+2.7}$ & $(1.6\pm0.4)\times10^{9}$ & $(2.8\pm0.7)\times10^{8}$ &43,50,51\\
RXJ1347:1216 & 13:47:36.20 & $-$11:45:15.1 & \,6.765 & $-19.1$ & $26\pm4$ & $<10.9$ & $1.5_{-0.0}^{+4.1}$ & \nodata & $(1.5\pm0.3)\times10^{7}$ &53,54\\
UVISTA-Z-019 & 10:00:29.89 & $+$01:46:46.4 & \,6.754 & $-21.8$ & \nodata & $12.2_{-1.4}^{+0.2}$ & $179_{-154}^{+94}$ & $(1.7\pm0.7)\times10^{9}$ & $(7.7\pm0.6)\times10^{8}$ &42,43\\
UVISTA-Z-007 & 09:58:46.21 & $+$02:28:45.8 & \,6.750 & $-22.1$ & $<0.9$ & $<11.1$ & $24.3_{-0.0}^{+6.7}$ & $(1.3\pm0.6)\times10^{9}$ & $(4.6\pm0.7)\times10^{8}$ &42,43,55\\
NTTDF6345 & 12:05:36.94 & $-$07:45:22.3 & \,6.701 & $-21.6$ & $15$ & $<10.9$ & $14.5_{-0.0}^{+4.3}$ & \nodata & $(1.8\pm0.3)\times10^{8}$ &36,56\\
UDS16291 & 02:17:25.47 & $-$05:11:08.2 & \,6.638 & $-21.0$ & $6$ & $<11.0$ & $8.3_{-0.0}^{+5.3}$ & \nodata & $(7.0\pm1.5)\times10^{7}$ &35,36\\
COSMOS24108 & 10:00:47.33 & $+$02:28:43.1 & \,6.629 & $-21.7$ & $27$ & $<11.0$ & $15.9_{-0.0}^{+4.7}$ & \nodata & $(1.1\pm0.1)\times10^{8}$ &35,36\\
CR7 & 10:00:58.01 & $+$01:48:15.3 & \,6.604 & $-22.2$ & $211\pm20$ & $<10.6$ & $25.9_{-0.0}^{+1.8}$ & \nodata & $(3.9\pm0.7)\times10^{8}$ &57,58\\
Himiko & 02:17:57.56 & $-$05:08:44.5 & \,6.595 & $-21.8$ & $78\pm7$ & $<11.1$ & $17.9_{-0.0}^{+7.0}$ & \nodata & $(1.2\pm0.2)\times10^{8}$ &59,60\\
REBELS-38 & 10:02:54.05 & $+$02:42:12.0 & \,6.577 & $-21.9$ & \nodata & $11.9_{-0.2}^{+0.2}$ & $101_{-29}^{+45}$ & \nodata & $(1.7\pm0.2)\times10^{9}$ &61,21\\
UDS4812 & 02:17:54.18 & $-$05:14:54.6 & \,6.56 & $-21.0$ & $44$ & $<11.1$ & $8.5_{-0.0}^{+6.2}$ & \nodata & $<6.4\times10^{7}$ &62,35\\
HCM6A & 02:39:54.73 & $+$01:33:32.3 & \,6.56 & $-21.3$ & $25.1$ & $<12.1$ & $11.3_{-0.0}^{+67.4}$ & \nodata & $<4.3\times10^{7}$ &63,64\\
MASOSA & 10:01:24.80 & $+$02:31:45.3 & \,6.543 & $-20.9$ & $145\pm47$ & $<10.7$ & $7.8_{-0.0}^{+2.3}$ & \nodata & $<4.4\times10^{7}$ &65,58\\
VR7 & 22:18:56.36 & $-$00:08:07.3 & \,6.534 & $-22.4$ & $34\pm4$ & $<10.7$ & $31.1_{-0.0}^{+2.6}$ & \nodata & $(4.8\pm0.1)\times10^{8}$ &65,66\\
COSMOS20521 & 10:00:33.50 & $+$02:25:36.8 & \,6.36 & $-21.1$ & $10$ & $<11.0$ & $9.7_{-0.0}^{+4.9}$ & \nodata & $<4.6\times10^{7}$ &62,35\\
GOODS3203 & 03:32:22.27 & $-$27:52:57.4 & \,6.27 & $-21.6$ & $5$ & $<11.3$ & $14.9_{-0.0}^{+9.7}$ & \nodata & $<1.2\times10^{8}$ &62\\
J0217-0208 & 02:17:21.60 & $-$02:08:52.8 & \,6.204 & $-23.2$ & $15\pm1$ & $12.4_{-0.7}^{+0.4}$ & $320_{-204}^{+385}$ & $(8.5\pm2.0)\times10^{9}$ & $(1.4\pm0.2)\times10^{9}$ &67,68\\
CLM1 & 02:28:02.97 & $-$04:16:18.3 & \,6.176 & $-22.7$ & $50$ & $11.0_{-0.4}^{+0.2}$ & $51.1_{-5.7}^{+5.7}$ & \nodata & $(2.4\pm0.3)\times10^{8}$ &69,70\\
M0416-D1 & 04:16:11.48 & $-$24:03:43.4 & \,6.149 & $-17.1$ & $120\pm8$ & $<9.5$ & $0.2_{-0.0}^{+0.1}$ & \nodata & $(2.9\pm1.4)\times10^{6}$ &71,72\\
BDF2203 & 22:27:49.92 & $-$35:08:49.9 & \,6.12 & $-21.5$ & $3$ & $<11.0$ & $13.6_{-0.0}^{+5.2}$ & \nodata & $(1.3\pm0.3)\times10^{8}$ &62\\
J0235-0532 & 02:35:42.41 & $-$05:32:41.6 & \,6.090 & $-22.8$ & $41\pm2$ & $11.9_{-0.3}^{+1.1}$ & $125_{-40}^{+933}$ & $(3.8\pm0.3)\times10^{9}$ & $(4.3\pm0.7)\times10^{8}$ &67,68\\
J2100-SB & 21:00:55.45 & $-$17:15:21.7 & \,6.081 & \nodata & \nodata & $12.3_{-0.1}^{+0.1}$ & $194_{-3}^{+3}$ & $(2.9\pm0.1)\times10^{9}$ & $(1.8\pm0.9)\times10^{9}$ &73\\
NTTDF2313 & 12:05:31.30 & $-$07:41:36.6 & \,6.07 & $-21.2$ & $0$ & $<10.9$ & $10.3_{-0.0}^{+4.1}$ & \nodata & $<4.2\times10^{7}$ &62\\
J1211-0118 & 12:11:37.11 & $-$01:18:16.5 & \,6.031 & $-23.5$ & $6.9\pm0.8$ & $11.3_{-0.2}^{+0.9}$ & $106_{-7}^{+140}$ & $(4.8\pm0.7)\times10^{9}$ & $(1.4\pm0.1)\times10^{9}$ &67,68\\
A383-5.1 & 02:48:04.60 & $-$03:31:58.5 & \,6.027 & $-19.0$ & $138$ & $<10.7$ & $1.4_{-0.0}^{+2.4}$ & $(1.3\pm0.2)\times10^{8}$ & $(8.9\pm3.1)\times10^{6}$ &74,75,76\\
AzTEC-1 & 09:59:42.86 & $+$02:29:38.2 & \,4.342 & \nodata & \nodata & $12.9_{-0.1}^{+0.1}$ & $801_{-172}^{+172}$ & $(2.2\pm0.7)\times10^{9}$ & $(6.3\pm0.6)\times10^{9}$ &77\\
SPT0418-47 & 04:18:39.27 & $-$47:51:50.1 & \,4.225 & \nodata & \nodata & $12.4_{-0.1}^{+0.1}$ & $284_{-30}^{+30}$ & $(3.4\pm0.4)\times10^{9}$ & $(2.3\pm0.2)\times10^{9}$ &78\\
\enddata
\vspace{-0.2cm}
\tablecomments{Errors are $1\sigma$ and upper limits are $2\sigma$.}
\vspace{-9pt}
\tablerefs{\fontsize{5.5}{5.8}\selectfont (1) \citet{2025arXiv250201610S}; (2) \citet{2025ApJ...988...19S}; (3) \citet{2025AA...696A..87C}; (4) \citet{2024Natur.633..318C}; (5) \citet{2025NatAs...9..155Z}; (6) \citet{2024ApJ...972..143C}; (7) \citet{2024ApJ...977L...9Z}; (8) \citet{2023MNRAS.519.5076B}; (9) \citet{2026OJAp....965333A}; (10) \citet{2024ApJ...977..250F}; (11) \citet{2023ApJ...955L..24G}; (12) \citet{2026arXiv260421516C}; (13) \citet{2023ApJ...957L..18S}; (14) \citet{2019MNRAS.487L..81L}; (15) \citet{2018Natur.557..392H}; (16) \citet{2024ApJ...964..146F}; (17) \citet{2023ApJ...952....9T}; (18) \citet{2020MNRAS.493.4294B}; (19) \citet{2019ApJ...874...27T}; (20) \citet{2025arXiv250916071A}; (21) \citet{2022ApJ...931..160B}; (22) \citet{2022MNRAS.515.3126I}; (23) \citet{2025MNRAS.536.2355J}; (24) \citet{2021AA...646A..26B}; (25) \citet{2016ApJ...826..113S}; (26) \citet{2021Natur.597..489F}; (27) \citet{2024MNRAS.527.6867A}; (28) \citet{2023ApJ...945...69R}; (29) \citet{2016Sci...352.1559I}; (30) \citet{2012ApJ...752..114S}; (31) \citet{2021ApJ...923....5S}; (32) \citet{2019PASJ...71...71H}; (33) \citet{2018MNRAS.481.1631B}; (34) \citet{2016ApJ...822...46F}; (35) \citet{2018AA...619A.147P}; (36) \citet{2016ApJ...829L..11P}; (37) \citet{2025AA...701A..85K}; (38) \citet{2022ApJ...934...64A}; (39) \citet{2022ApJ...929..161W}; (40) \citet{2015Natur.519..327W}; (41) \citet{2022MNRAS.517.5642E}; (42) \citet{2023ApJ...954..103S}; (43) \citet{2022MNRAS.515.1751W}; (44) \citet{2015MNRAS.452...54M}; (45) \citet{2011ApJ...730L..35V}; (46) \citet{2014ApJ...792...34O}; (47) \citet{2012ApJ...744...83O}; (48) \citet{2006Natur.443..186I}; (49) \citet{2018Natur.553...51M}; (50) \citet{2018Natur.553..178S}; (51) \citet{2017ApJ...851...40L}; (52) \citet{2024MNRAS.534.2062V}; (53) \citet{2017ApJ...836L...2B}; (54) \citet{2016ApJ...817...11H}; (55) \citet{2021MNRAS.502.6044E}; (56) \citet{2011ApJ...743..132P}; (57) \citet{2017ApJ...851..145M}; (58) \citet{2015ApJ...808..139S}; (59) \citet{2018ApJ...854L...7C}; (60) \citet{2013ApJ...778..102O}; (61) \citet{2026ApJ..1004..194F}; (62) \citet{2018MNRAS.478.1170C}; (63) \citet{2013ApJ...771L..20K}; (64) \citet{2002ApJ...568L..75H}; (65) \citet{2019ApJ...881..124M}; (66) \citet{2017MNRAS.472..772M}; (67) \citet{2020ApJ...896...93H}; (68) \citet{2018PASJ...70S..35M}; (69) \citet{2015ApJ...807..180W}; (70) \citet{2003AA...405L..19C}; (71) \citet{2021MNRAS.500.3083C}; (72) \citet{2019MNRAS.483.3618V}; (73) \citet{2018ApJ...869L..22W}; (74) \citet{2025arXiv251205097K}; (75) \citet{2016MNRAS.462L...6K}; (76) \citet{2015MNRAS.450.1846S}; (77) \citet{2019ApJ...876....1T}; (78) \citet{2019AA...631A.167D}.\endgraf}
\end{deluxetable*}

We compile 56 additional galaxies at $z=4-14$ whose \Oiii88\mum and/or \Cii158\mum emission has been observed with ALMA in the literature, excluding the sources hosting luminous AGNs.
Their coordinates, redshifts, UV magnitudes, Ly$\alpha$ equivalent widths, infrared luminosities, total SFRs, and line luminosities are summarized in Table \ref{tab_literature}, where the SFRs are recalculated in the same manner as for our targets.
We use this compilation together with our sample throughout the following analyses.

\renewcommand{\arraystretch}{0.88}
\vspace{-20pt}
\renewcommand{\arraystretch}{1}
\vspace{1cm}

\section{Results}\label{ss_res}

\subsection{\Cii158$\mu$m and \Oiii88$\mu$m Lines}

\subsubsection{Line Detections and Upper Limits}\label{ss_det}

\begin{figure*}
\centering
\begin{minipage}{0.99\hsize}
\begin{center}
\includegraphics[height=0.15\textheight, bb=-32 6 230 251,clip]{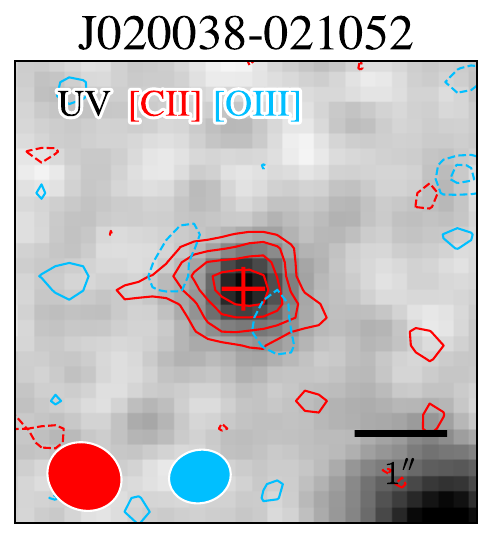}
\includegraphics[height=0.15\textheight, bb=6 6 230 251,clip]{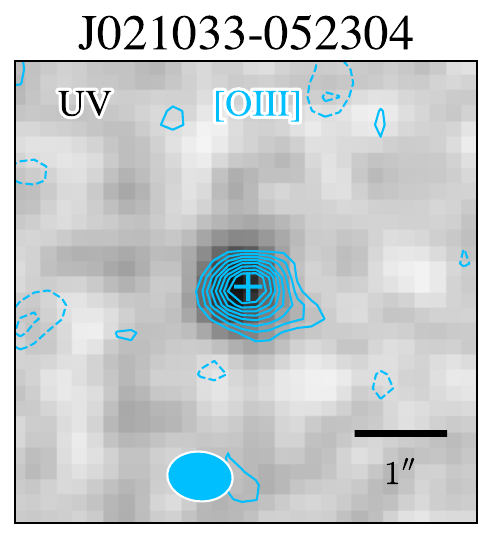}
\includegraphics[height=0.15\textheight, bb=6 6 230 251,clip]{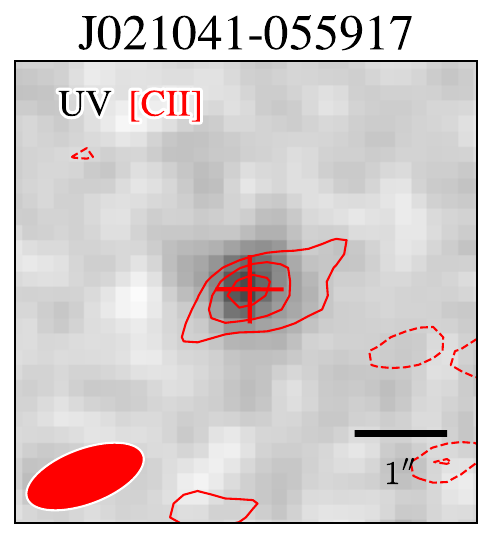}
\includegraphics[height=0.15\textheight, bb=6 6 230 251,clip]{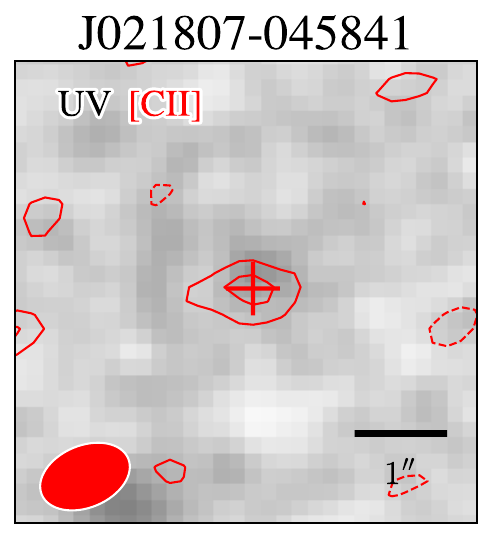}
\includegraphics[height=0.15\textheight, bb=6 6 230 251,clip]{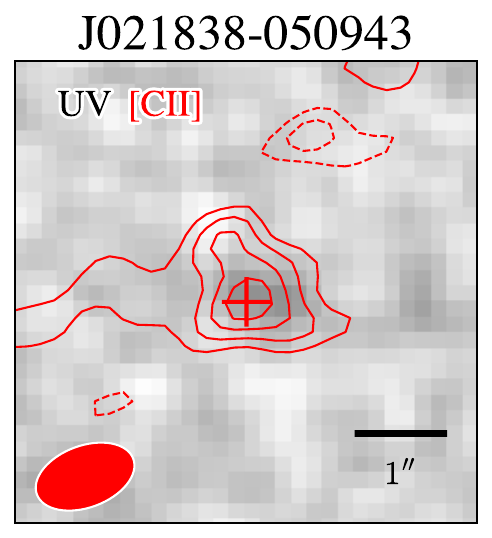}
\end{center}
\vspace{-0.7cm}
\begin{center}
\includegraphics[height=0.132\textheight, bb=3 0 343 281,clip]{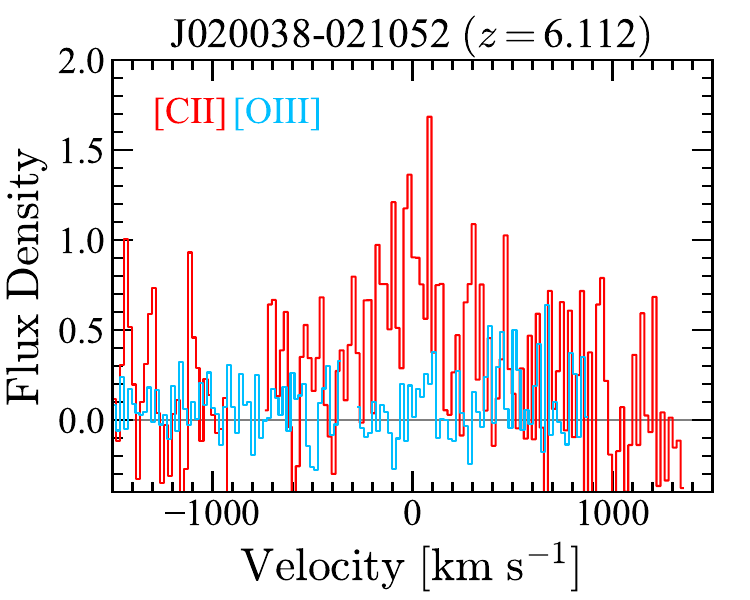}
\includegraphics[height=0.132\textheight, bb=52 0 343 281,clip]{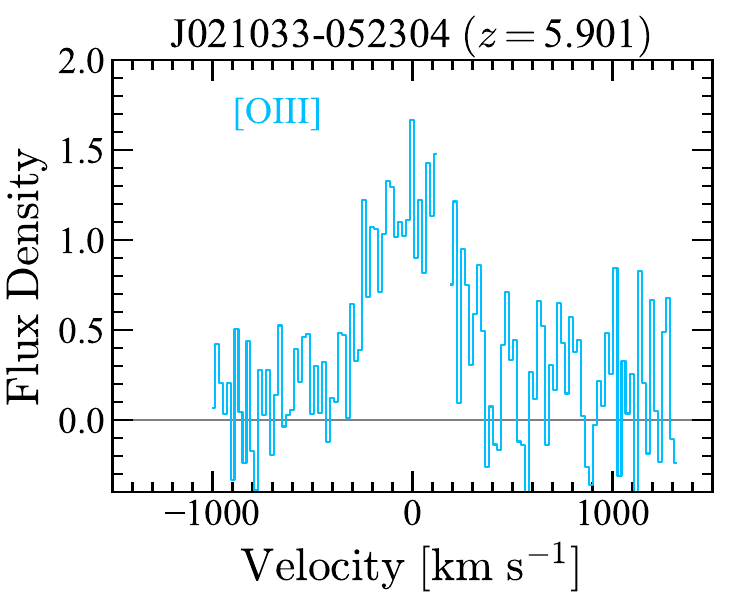}
\includegraphics[height=0.132\textheight, bb=52 0 343 281,clip]{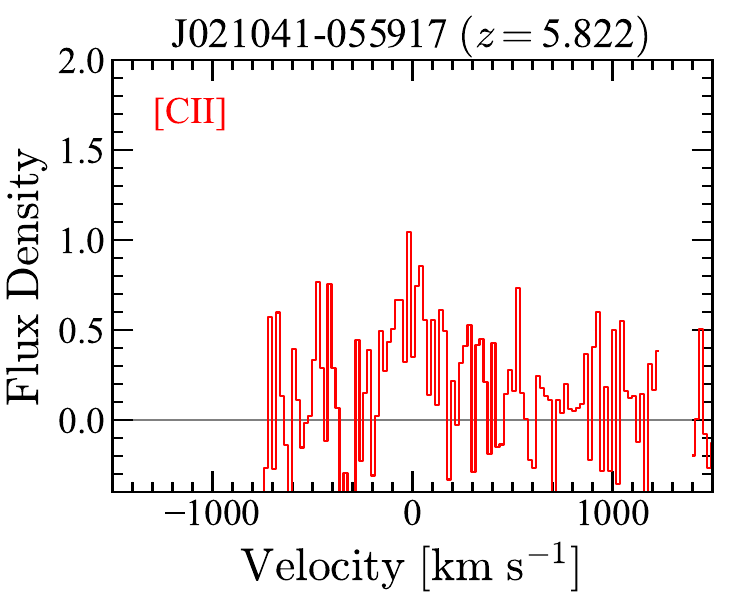}
\includegraphics[height=0.132\textheight, bb=52 0 343 281,clip]{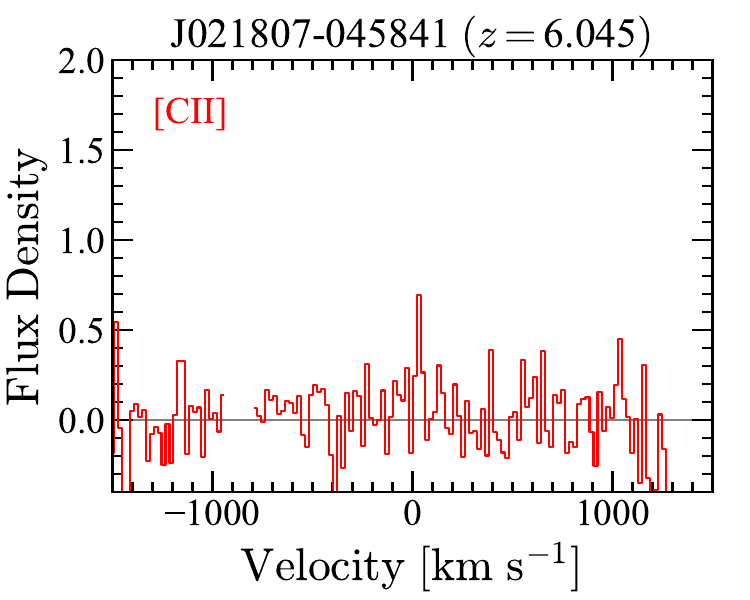}
\includegraphics[height=0.132\textheight, bb=52 0 343 281,clip]{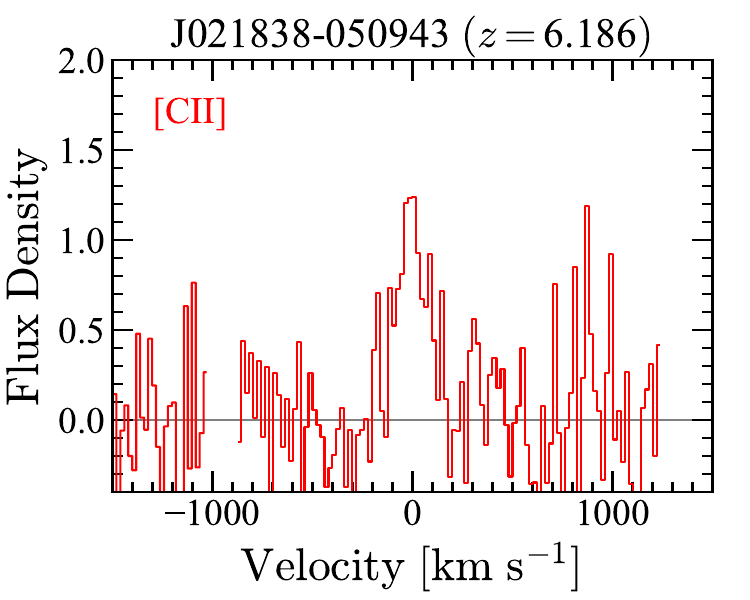}
\end{center}
\end{minipage}
\begin{minipage}{0.99\hsize}
\vspace{0.1cm}
\begin{center}
\includegraphics[height=0.15\textheight, bb=-32 6 230 251,clip]{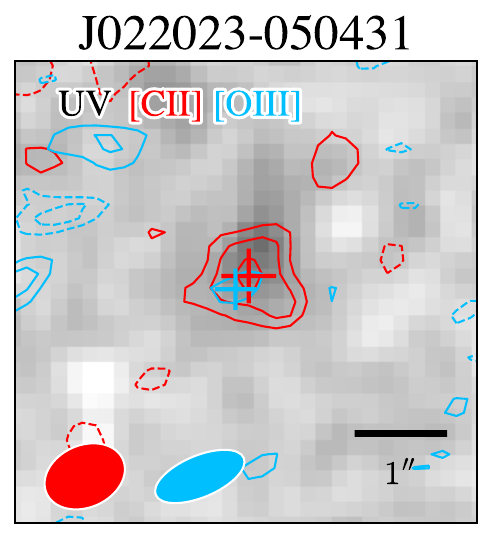}
\includegraphics[height=0.15\textheight, bb=6 6 230 251,clip]{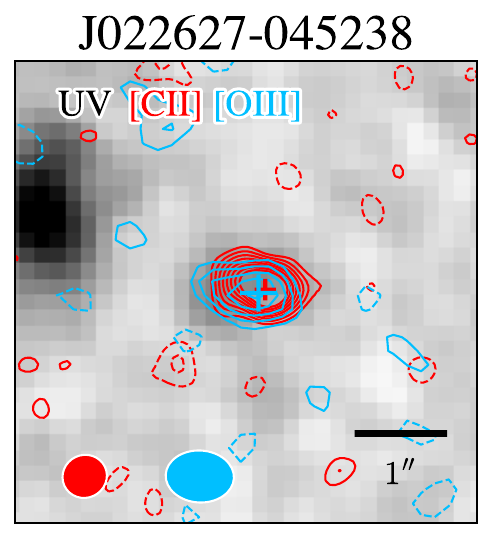}
\includegraphics[height=0.15\textheight, bb=6 6 230 251,clip]{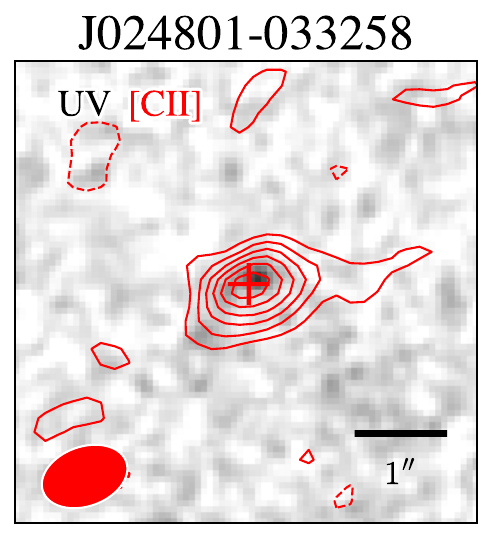}
\includegraphics[height=0.15\textheight, bb=6 6 230 251,clip]{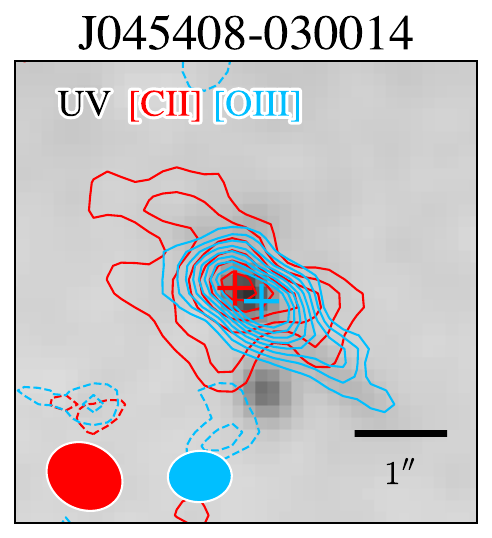}
\includegraphics[height=0.15\textheight, bb=6 6 230 251,clip]{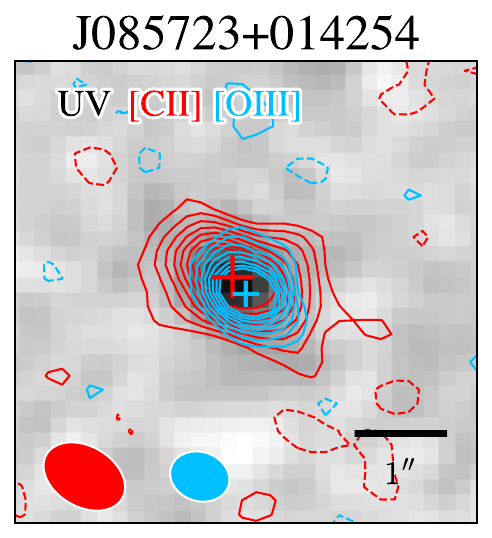}
\end{center}
\vspace{-0.7cm}
\begin{center}
\includegraphics[height=0.132\textheight, bb=3 0 343 281,clip]{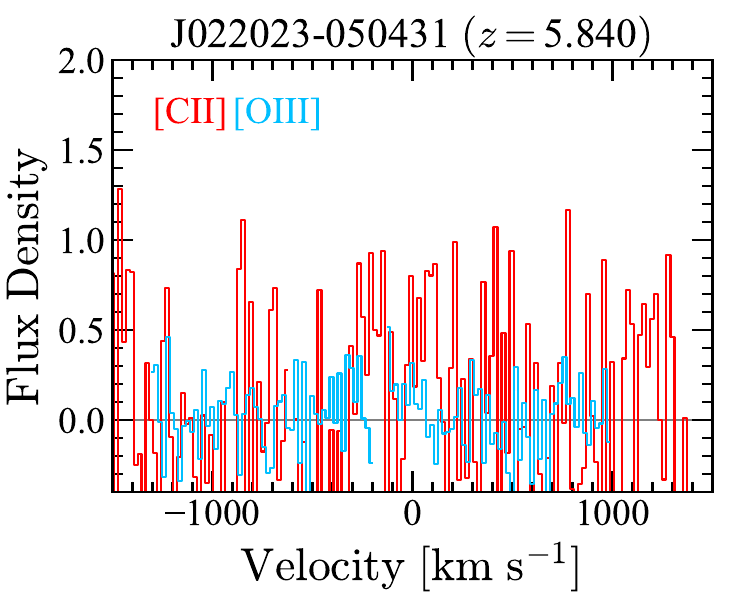}
\includegraphics[height=0.132\textheight, bb=52 0 343 281,clip]{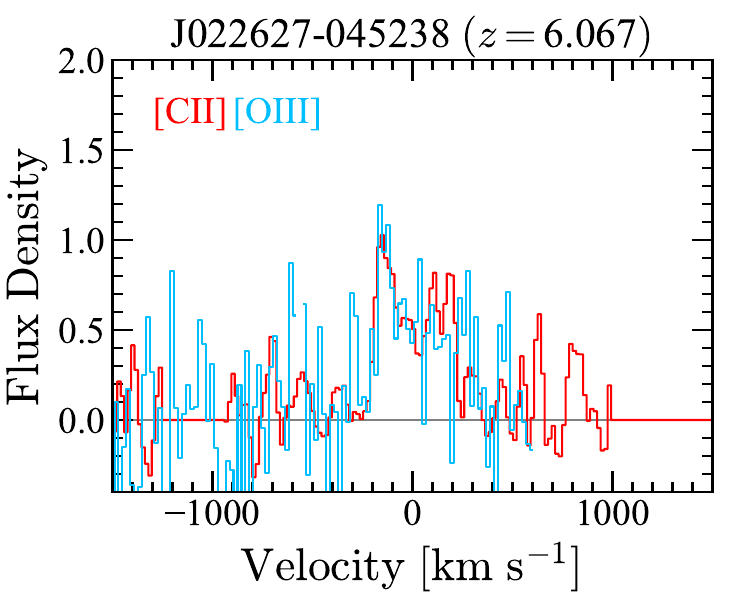}
\includegraphics[height=0.132\textheight, bb=52 0 343 281,clip]{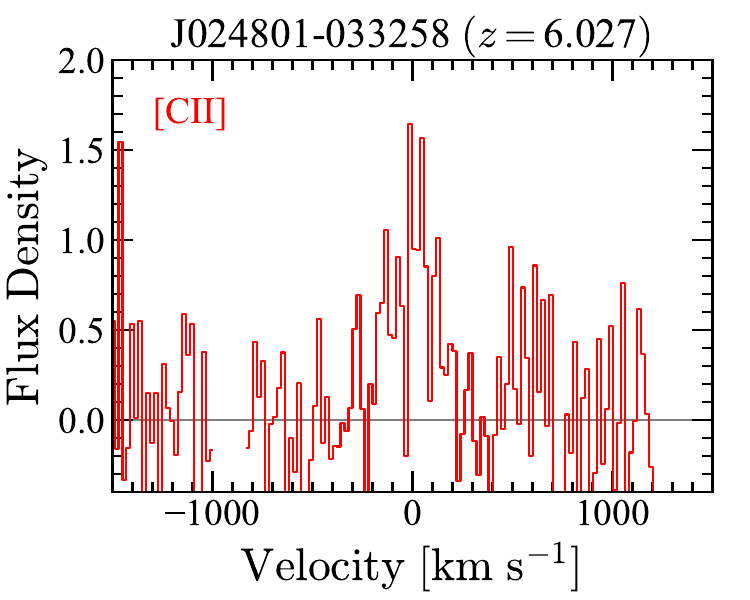}
\includegraphics[height=0.132\textheight, bb=52 0 343 281,clip]{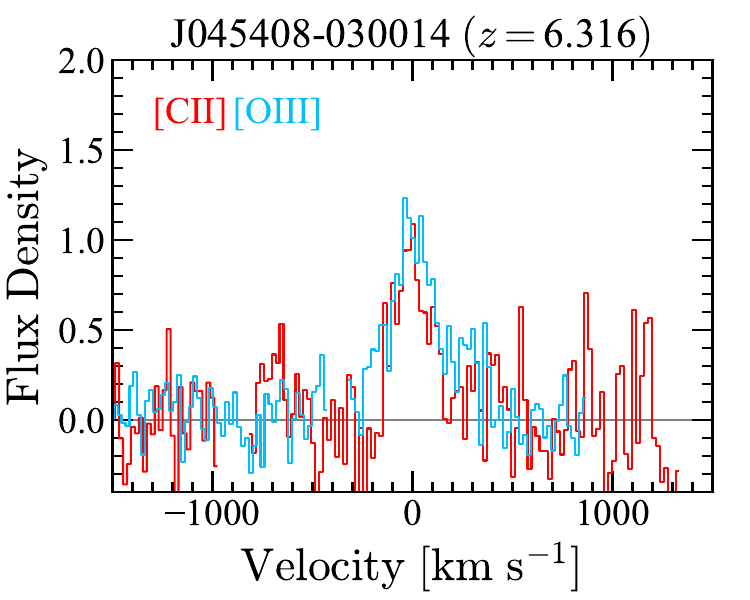}
\includegraphics[height=0.132\textheight, bb=52 0 343 281,clip]{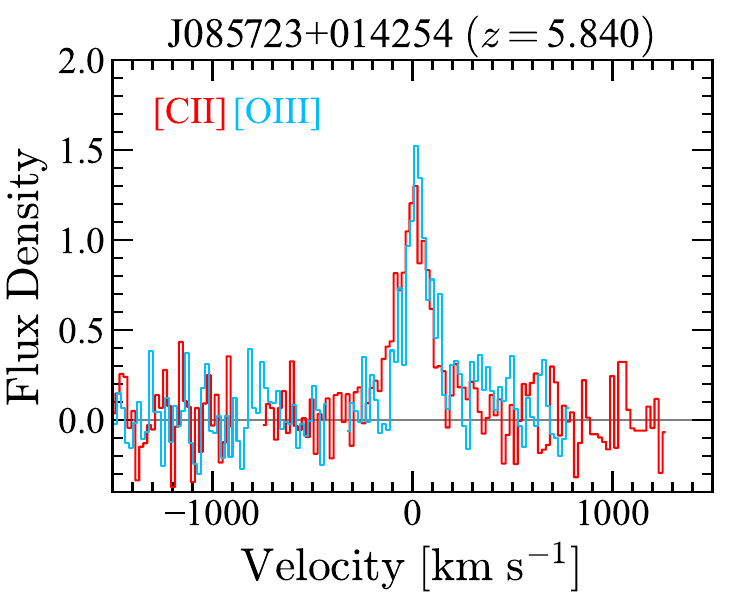}
\end{center}
\end{minipage}

\begin{minipage}{0.99\hsize}
\vspace{0.1cm}
\begin{center}
\includegraphics[height=0.15\textheight, bb=-32 6 230 251,clip]{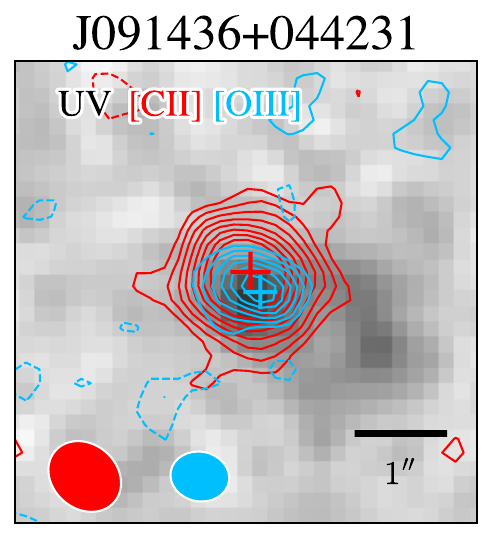}
\includegraphics[height=0.15\textheight, bb=6 6 230 251,clip]{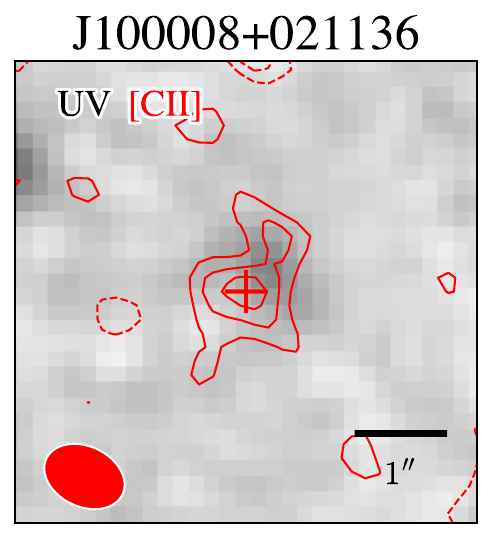}
\includegraphics[height=0.15\textheight, bb=6 6 230 251,clip]{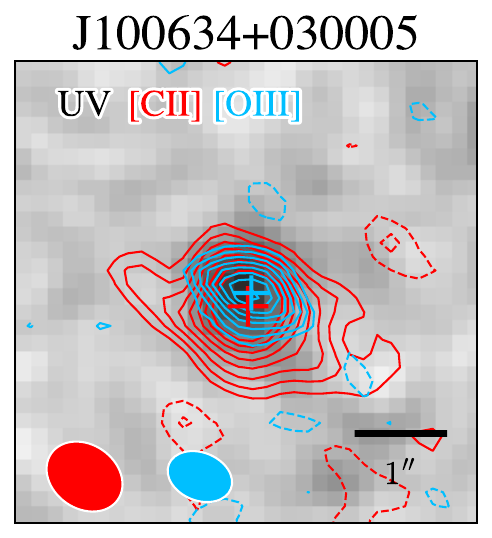}
\includegraphics[height=0.15\textheight, bb=6 6 230 251,clip]{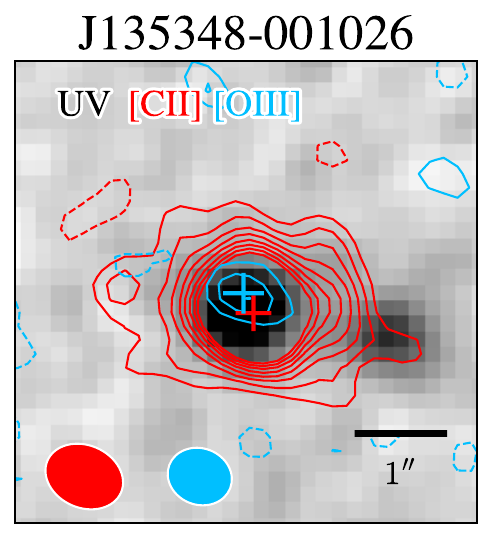}
\includegraphics[height=0.15\textheight, bb=6 6 230 251,clip]{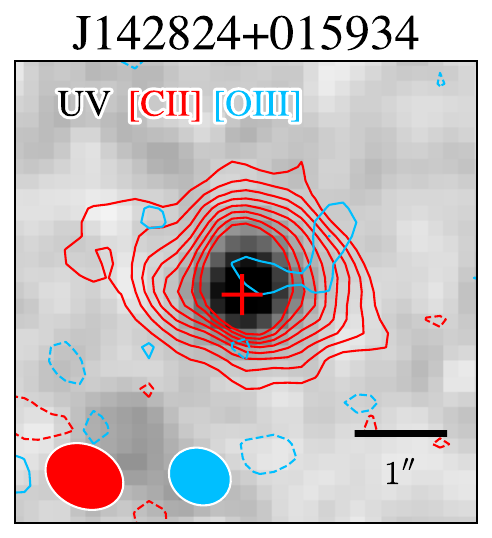}
\end{center}
\vspace{-0.7cm}
\begin{center}
\includegraphics[height=0.132\textheight, bb=3 0 343 281,clip]{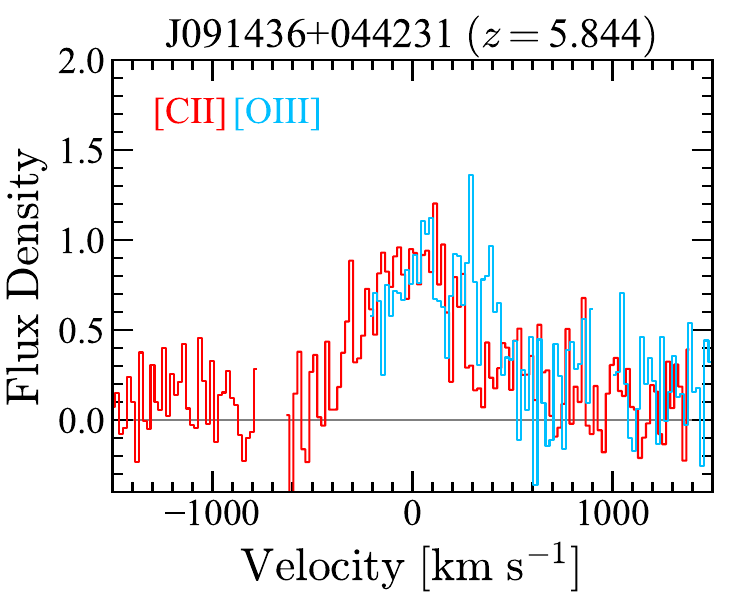}
\includegraphics[height=0.132\textheight, bb=52 0 343 281,clip]{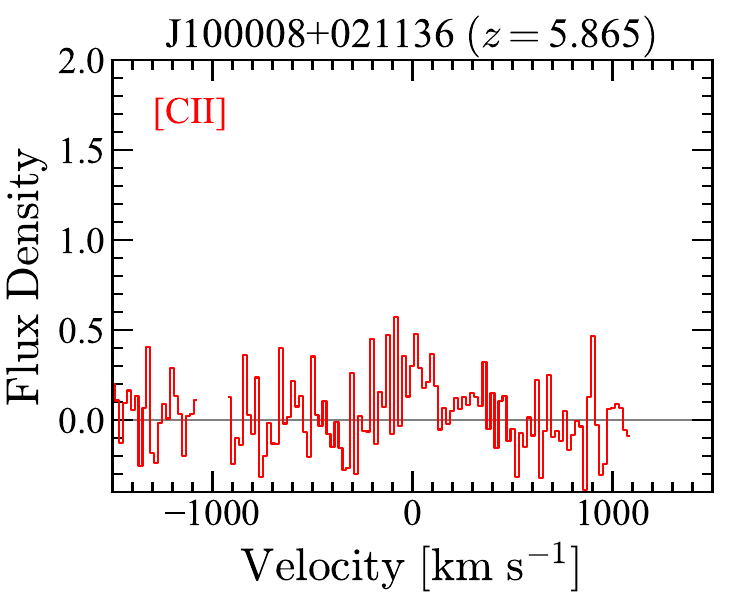}
\includegraphics[height=0.132\textheight, bb=52 0 343 281,clip]{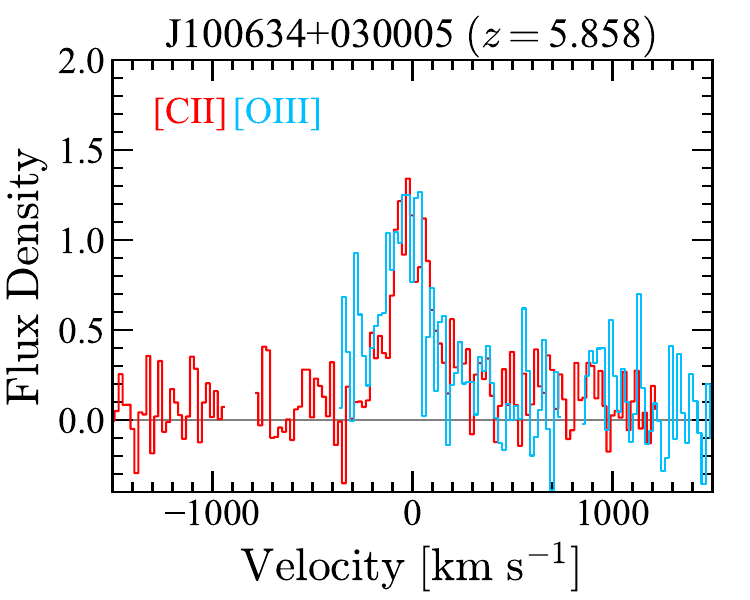}
\includegraphics[height=0.132\textheight, bb=52 0 343 281,clip]{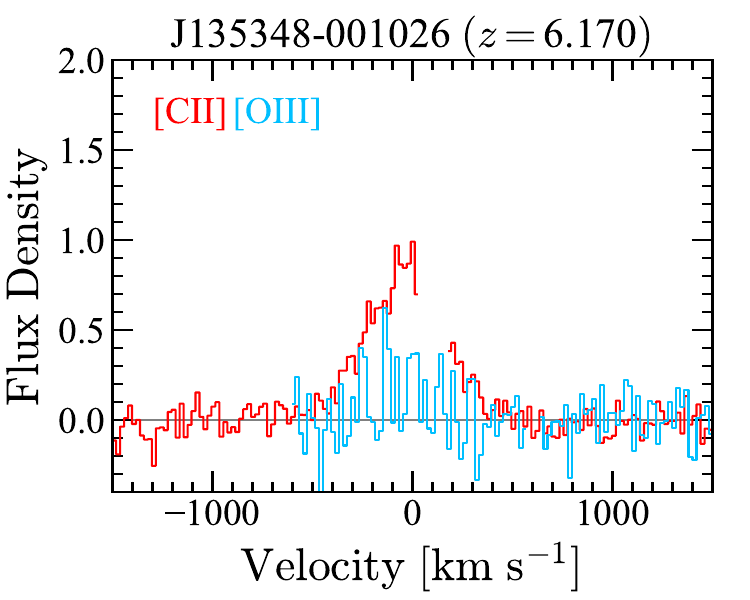}
\includegraphics[height=0.132\textheight, bb=52 0 343 281,clip]{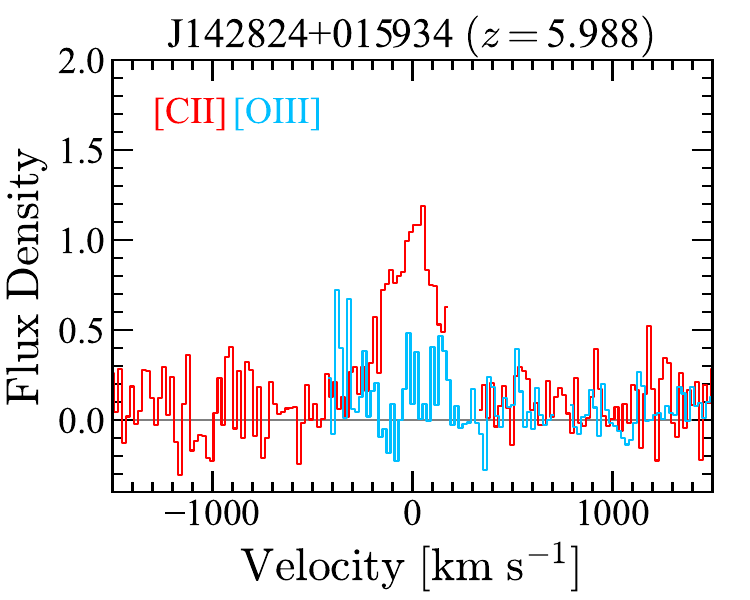}
\end{center}
\end{minipage}
\caption{
ALMA observations of our targets whose \Cii158\mum and/or \Oiii88\mum emission is identified.
For each galaxy, the upper panel shows the emission maps of \Cii158\mum (red) and/or \Oiii88\mum (cyan) after the continuum subtraction, with the contours drawn from $\pm2\sigma$ to $\pm9\sigma$ with an interval of $1\sigma$.
Positive and negative contours are shown as the solid and dashed lines, respectively.
The \Cii158\mum map of J022627$-$045238 is made from the archival data of \citet{2015ApJ...807..180W}.
The crosses denote the positions of the emission peaks, whose sizes indicate the expected positional accuracies\footnote{\url{https://help.almascience.org/kb/articles/what-is-the-absolute-astrometric-accuracy-of-alma}}.
The background is the rest-frame UV image (HST $z_{850}$-band for J024801$-$033258 and J045408$-$030014, and Subaru/HSC $z$-band for the others).
The images are 5\arcsec$\times$5\arcsec, and the red and cyan filled ellipses at the lower left corner indicate the synthesized beams of the \Cii158\mum and \Oiii88\mum data, respectively.
The lower panel presents the continuum-subtracted spectra of \Cii158\mum (red) and \Oiii88\mum (cyan) in arbitrary units extracted with the circular apertures with a radius of $0\farcs35$, where the velocity zero point corresponds to the systemic redshift, $z_\m{ALMA}$, labeled at the top of the panel.
}
\label{fig_snap_OIIICII1}
\end{figure*}

\begin{figure}
\centering
\begin{minipage}{0.99\hsize}
\begin{center}
\includegraphics[height=0.122\textheight, bb=-32 6 230 251,clip]{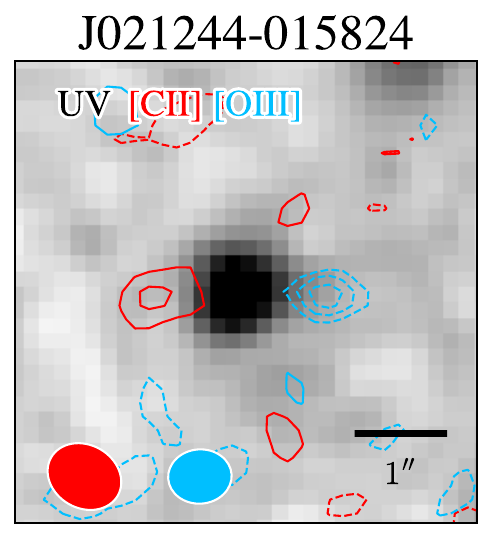}
\includegraphics[height=0.122\textheight, bb=6 6 230 251,clip]{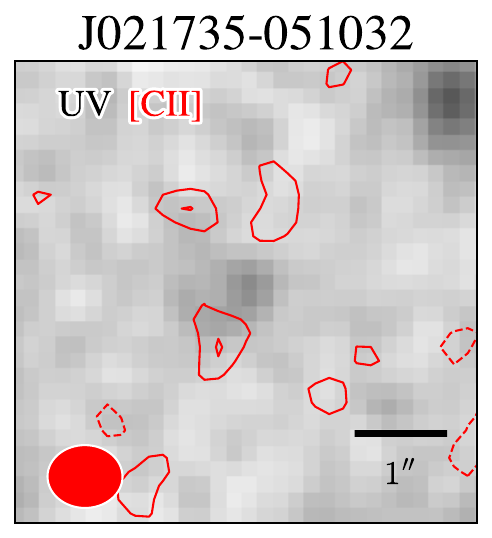}
\includegraphics[height=0.122\textheight, bb=6 6 230 251,clip]{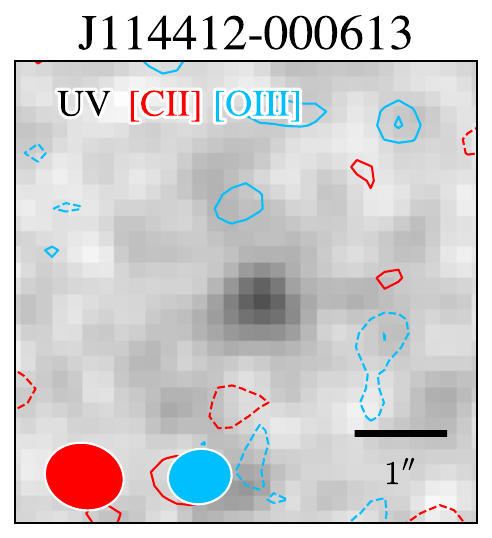}
\end{center}
\vspace{-0.7cm}
\begin{center}
\includegraphics[height=0.108\textheight, bb=2 0 343 281,clip]{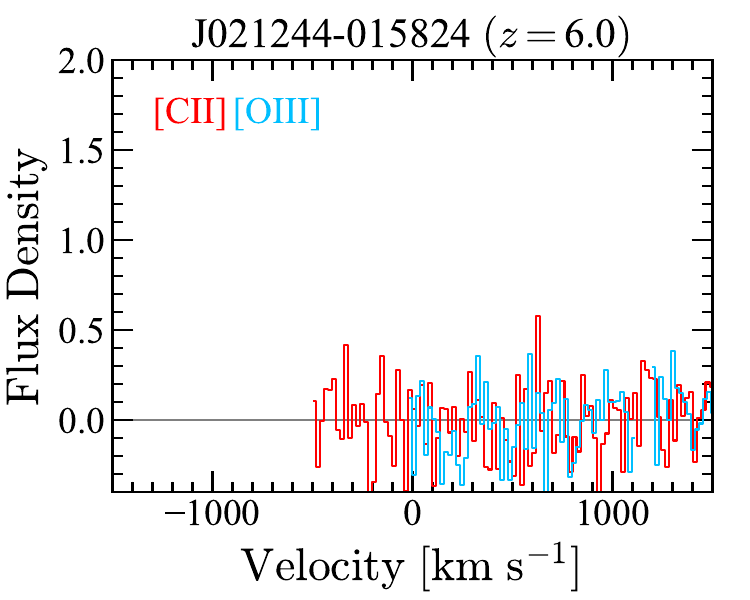}
\includegraphics[height=0.108\textheight, bb=52 0 343 281,clip]{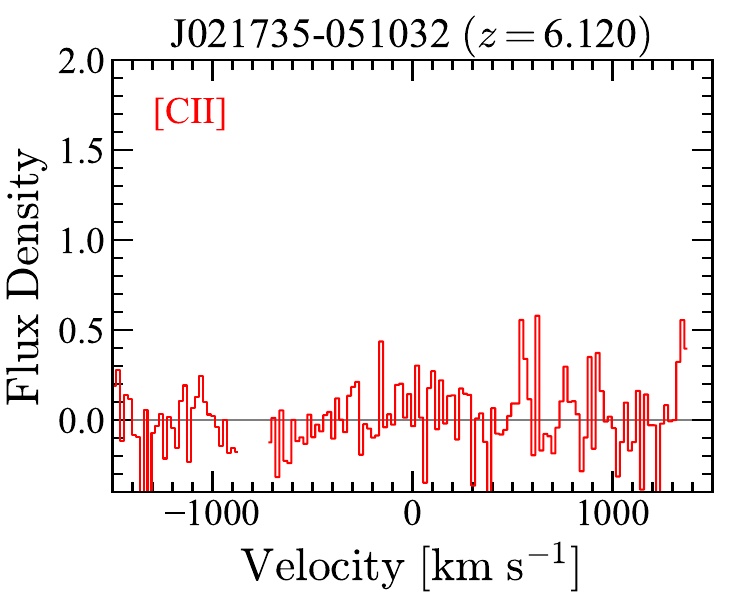}
\includegraphics[height=0.108\textheight, bb=52 0 343 281,clip]{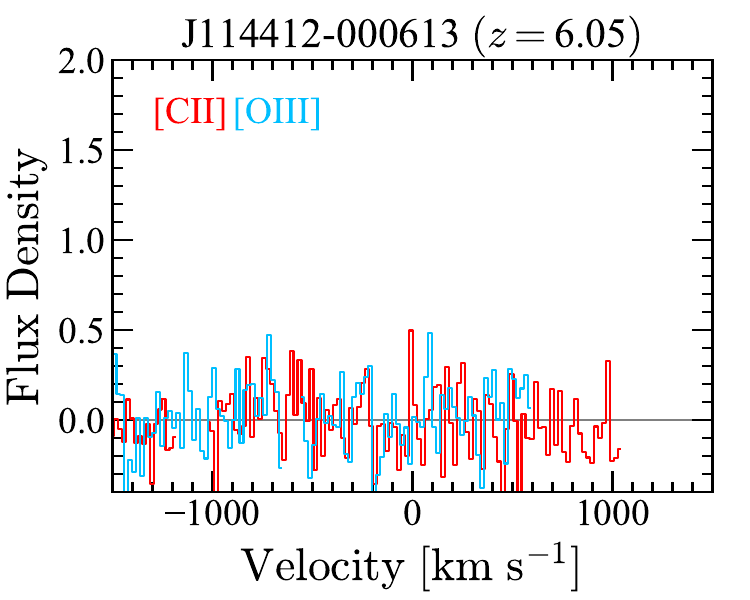}
\end{center}
\end{minipage}
\caption{
Same as Figure \ref{fig_snap_OIIICII1} but for the galaxies in which neither \Cii158\mum nor \Oiii88\mum emission is identified.
}
\label{fig_snap_OIIICII2}
\end{figure}

Figures \ref{fig_snap_OIIICII1} and \ref{fig_snap_OIIICII2} present the emission maps and the spectra of our targets, and Table \ref{tab_sample2} summarizes the measurements.
To create the emission maps, we adopt the FWHM of the \Cii158\mum line as the velocity width if \Cii158\mum is detected, that of the \Oiii88\mum line if only \Oiii88\mum is detected, and $300$ km s$^{-1}$ if neither line is detected.
The FWHM is measured by fitting a Gaussian function to the spectrum extracted with a circular aperture with a radius of $0\farcs35$ (Table \ref{tab_sample2}).
The assumed width of $300$ km s$^{-1}$ is comparable to the median FWHM of the identified lines, $317$ km s$^{-1}$.
We measure the signal-to-noise ratios of the lines in the maps integrated over the FWHM, by dividing the flux within a circular aperture with a radius of $0\farcs35$ by the noise, which is the standard deviation of the fluxes within 100 apertures of the same size randomly placed in the same map.
The total line fluxes are measured in the maps integrated over twice the FWHM within an aperture with a radius of $2\farcs0$, which is large enough to cover the extended emission.
We then correct for the flux outside the integrated velocity range by dividing the measured flux by the fraction of a Gaussian line profile that falls in the integrated velocity range, where the velocity channels missing in the spectral windows, if any, are excluded from the fraction.
The correction is typically $\sim2\%$ and becomes larger when some velocity channels are missing.
We adopt aperture photometry because the detections and upper limits are obtained in a consistent manner without relying on profile fitting for the faint sources.
For lines detected at $>10\sigma$, the fluxes obtained from two-dimensional Gaussian fits to the maps and Gaussian fits to the spectra agree with those from the aperture photometry within $\sim10\%$.

We identify \Oiii88\mum and/or \Cii158\mum emission spatially coincident with the rest-frame UV emission at $>3.5\sigma$ in 14 of the 18 targets, 11 of which are detected at $>5\sigma$, and tentatively identify the \Cii158\mum emission of J021807$-$045841 at $2.8\sigma$.
We use the redshifts determined from the identified lines, $z_\m{ALMA}$, as the systemic redshifts, where the redshifts of \Oiii88\mum and \Cii158\mum are averaged with the weights of the squares of their signal-to-noise ratios if both lines are identified.
The velocity offsets of the UV redshifts from $z_\m{ALMA}$ depend on how the UV redshifts are determined.
For the nine galaxies whose UV redshifts are determined from the Ly$\alpha$ line, the offsets are $+40$ to $+450$ km s$^{-1}$ with a median of $+230$ km s$^{-1}$, as expected from the resonant scattering of the Ly$\alpha$ photons \citep[e.g.,][]{2003ApJ...588...65S,2006AA...460..397V,2010ApJ...717..289S}.
For the four galaxies whose UV redshifts are determined from rest-frame UV absorption lines, the offsets are $-470$ to $-70$ km s$^{-1}$ with a median of $-270$ km s$^{-1}$, in line with the blueshifts of the interstellar absorption lines due to the outflows \citep[e.g.,][]{2019ApJ...886...29S}.
For the two galaxies whose UV redshifts are determined from the Lyman break, the offsets are $+1280$ and $+1370$ km s$^{-1}$, reflecting the lower accuracy of the redshifts based on the break.
In the three galaxies without line identifications, J021244$-$015824, J021735$-$051032, and J114412$-$000613, the redshifts are determined from the Ly$\alpha$ line or the rest-frame UV absorption lines, and we cannot exclude the possibility that the lines fall outside the observed spectral windows with unusually large velocity offsets. For example, J021735$-$051032 shows a clear Ly$\alpha$ emission line \citep{2012MNRAS.422.1425C}, and its \Cii158\mum line would fall outside the spectral windows only if its systemic velocity were offset by more than $\sim3000$ km s$^{-1}$ blueward or $\sim1000$ km s$^{-1}$ redward from the Ly$\alpha$ redshift.
Such large offsets are rare, because the Ly$\alpha$ velocity offsets of galaxies at $z\gtrsim6$ are typically a few hundred km s$^{-1}$ \citep[e.g.,][]{2024ApJ...975..208T}, and the largest offset securely measured so far is $\sim770$ km s$^{-1}$ \citep{2019PASJ...71...71H}, although a tentative offset of $\sim1900$ km s$^{-1}$ is reported in a galaxy at $z=8.6$ \citep{2023MNRAS.526.1657T}.
The lines of these galaxies may thus be intrinsically weak, although the upper limits are not deep enough to place them significantly below the $L_\m{line}-\m{SFR}$ relations (Section \ref{ss_lsfr}), and deeper observations are needed.

\subsubsection{$L_\m{[CII]}-\m{SFR}$ and $L_\m{[OIII]}-\m{SFR}$ Relations}\label{ss_lsfr}

\begin{figure*}
\centering
\begin{minipage}{0.45\hsize}
\begin{center}
\includegraphics[width=0.99\hsize, bb=10 5 358 358,clip]{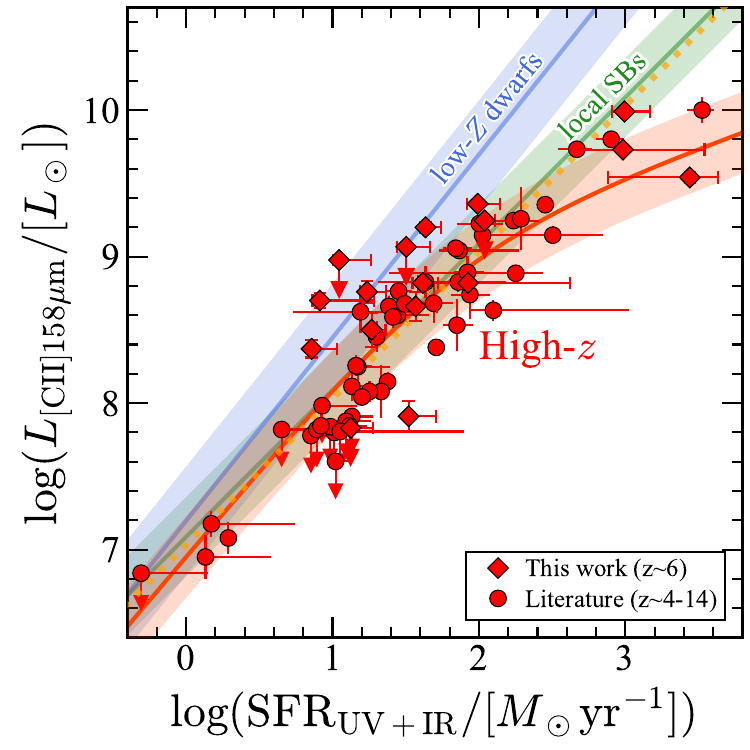}
\end{center}
\end{minipage}
\begin{minipage}{0.45\hsize}
\begin{center}
\includegraphics[width=0.99\hsize, bb=10 5 358 358,clip]{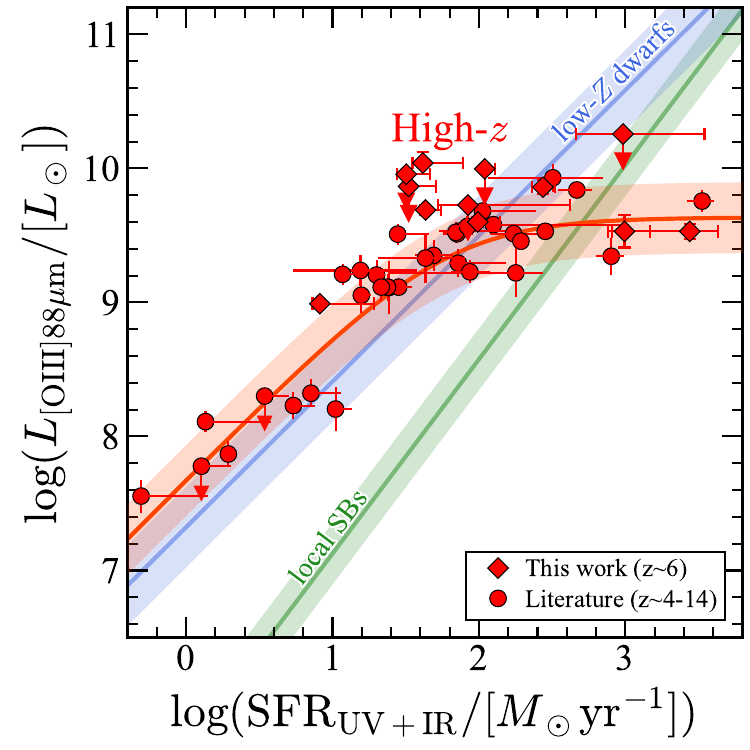}
\end{center}
\end{minipage}
\caption{
\Cii158\mum (left) and \Oiii88\mum (right) luminosities as a function of the total SFR, $\m{SFR_{UV+IR}}$.
The red diamonds and circles are our SERENADE galaxies and the $z\sim4-14$ galaxies in the literature (Table \ref{tab_literature}), respectively, where the downward arrows denote the $3\sigma$ upper limits.
The green and blue solid lines are the relations of the local starburst and low-metallicity dwarf galaxies obtained by \citet{2014AA...568A..62D}, respectively, which are extrapolated beyond the SFR ranges of their samples (up to $\sim100$ and $\sim40\ M_\odot\ \m{yr^{-1}}$, respectively), and whose shaded regions show the $1\sigma$ scatters, and the orange dotted line in the left panel is the relation of the $z\sim4-6$ galaxies obtained in the ALPINE survey \citep{2020AA...643A...3S}.
The red solid curves are our best-fit functions (Equations \ref{eq_Cii_sfr} and \ref{eq_Oiii_sfr}) with the $1\sigma$ scatters (red shaded regions).
Both luminosities deviate from the linear relations in the galaxies with $\m{SFR}\gtrsim100\ M_\odot\ \m{yr^{-1}}$.
}
\label{fig_L_SFR}
\end{figure*}

Figure \ref{fig_L_SFR} presents the \Cii158\mum and \Oiii88\mum luminosities as a function of the total SFR.
Both luminosities increase with the SFR over three orders of magnitude, with the \Cii158\mum luminosities and SFRs of the galaxies with $\m{SFR}\lesssim100\ M_\odot\ \m{yr^{-1}}$ appearing consistent with the relations for both local starburst galaxies \citep{2014AA...568A..62D} and galaxies at $z\sim4-6$ in the ALPINE survey \citep{2020AA...643A...3S}, as well as predictions from the SERRA cosmological zoom-in simulations at $z\simeq8$ \citep{2022MNRAS.513.5621P}.
At $\m{SFR}\gtrsim100\ M_\odot\ \m{yr^{-1}}$, however, the luminosities fall below the extrapolations of the local relations, and the $L_\m{[CII]}-\m{SFR}$ relation becomes shallower.
We fit a double power-law function to the data, and obtain
\begin{align}\label{eq_Cii_sfr}
&\m{log}(L_\m{[CII]}/L_\odot)\notag\\
&=-\m{log}\left[\left(\frac{\m{SFR_{UV+IR}}/[M_\odot\ \m{yr^{-1}}]}{10^{1.82}}\right)^{-1.20}\right.\notag\\
&\qquad\left.+\left(\frac{\m{SFR_{UV+IR}}/[M_\odot\ \m{yr^{-1}}]}{10^{1.82}}\right)^{-0.36}\right]+9.15
\end{align}
with a scatter of $0.28$ dex, comparable to those of local starburst \citep[$0.27$ dex;][]{2014AA...568A..62D} and ALPINE galaxies \citep[$0.28$ dex;][]{2020AA...643A...3S}.
The \Oiii88\mum luminosities are consistent with the relation for the local low-metallicity dwarf galaxies at $\m{SFR}\lesssim100\ M_\odot\ \m{yr^{-1}}$, about an order of magnitude higher than the local starburst relation, and show a similar deviation at $\m{SFR}\gtrsim100\ M_\odot\ \m{yr^{-1}}$, with the best-fit function
\begin{align}\label{eq_Oiii_sfr}
&\m{log}(L_\m{[OIII]}/L_\odot)\notag\\
&=-\m{log}\left[\left(\frac{\m{SFR_{UV+IR}}/[M_\odot\ \m{yr^{-1}}]}{10^{1.78}}\right)^{-1.10}+1\right]+9.63
\end{align}
and a scatter of $0.26$ dex.
Compared with the single power-law functions, the double power-law functions are preferred with differences in Bayesian information criterion of $\Delta\m{BIC}=27$ for \Oiii88\mum and $3$ for \Cii158\mum, indicating that the flattening is significant for \Oiii88\mum and modest for \Cii158\mum.
The residuals from these relations show no significant redshift dependence over $z=4-14$.
The galaxies at $z>8$ follow the same relations with residuals of $-0.3$ to $+0.4$ dex, which are comparable to the scatters.
The flattening corresponds to the FIR line deficit known for the galaxies with the high infrared luminosities, whose origin is discussed in Section \ref{ss_flat}.

\subsubsection{\Oiii/\Cii Ratio}\label{ss_oiiicii}

\begin{figure*}
\centering
\begin{minipage}{0.99\hsize}
\begin{center}
\includegraphics[width=0.59\hsize, bb= 9 5 429 358,clip]{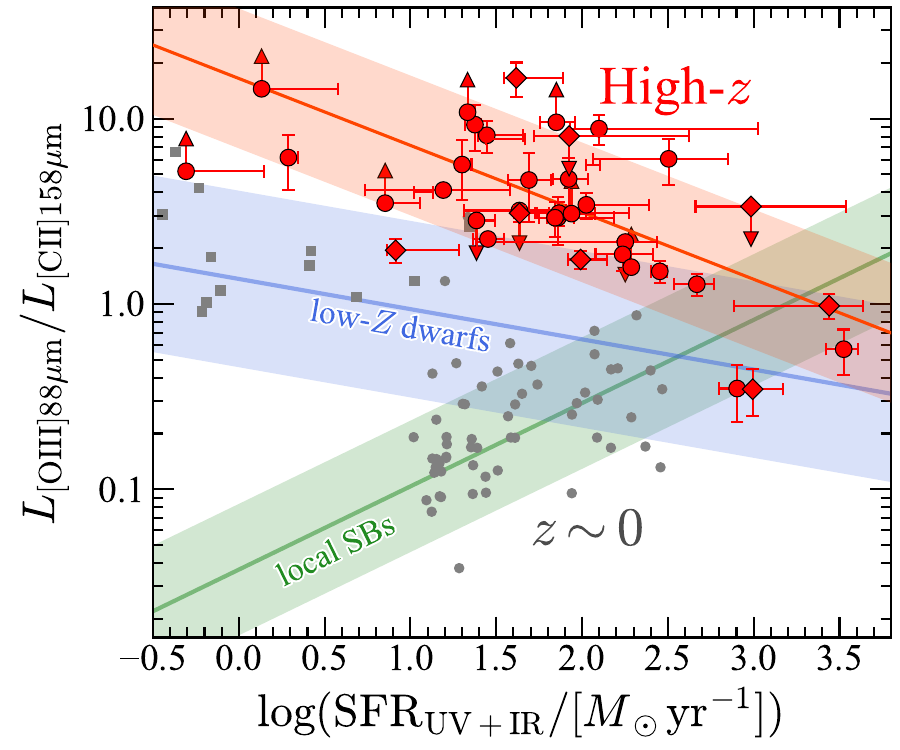}
\end{center}
\end{minipage}
\caption{
$L_\m{[OIII]}/L_\m{[CII]}$ ratios as a function of $\m{SFR_{UV+IR}}$.
The red diamonds and circles are the same as in Figure \ref{fig_L_SFR}, where the upward and downward arrows denote the $3\sigma$ lower and upper limits, respectively.
The gray squares and circles are the local low-metallicity dwarf galaxies of the Dwarf Galaxy Survey \citep{2013PASP..125..600M,2015AA...578A..53C} and the local starburst galaxies of the Great Observatories All-sky LIRG Survey \citep[GOALS;][]{2009PASP..121..559A,2017ApJ...846...32D}, respectively.
The green and blue lines are the ratios expected from the local relations of \citet{2014AA...568A..62D} for the starburst and low-metallicity dwarf galaxies, respectively, with $1\sigma$ scatters (shaded regions), while the red line is our best-fit linear function for the high-redshift galaxies (Equation \ref{eq_oiiicii_sfr}) with $1\sigma$ scatter.
The high-redshift galaxies exhibit $L_\m{[OIII]}/L_\m{[CII]}$ ratios systematically higher than those of the local galaxies at a given SFR, and their ratios clearly anti-correlate with SFR.
}
\label{fig_OIIICII_SFR}
\end{figure*}

Figure \ref{fig_OIIICII_SFR} presents the $L_\m{[OIII]}/L_\m{[CII]}$ ratios as a function of SFR.
The high-redshift galaxies show ratios systematically higher than those of the local galaxies at a given SFR, confirming the trend reported by \citet{2020ApJ...896...93H} \citep[see also, e.g.,][]{2020MNRAS.493.4294B,2025arXiv250916071A}.
Thanks to the increased sample size, we also identify a clear anti-correlation between the ratio and SFR, whose best-fit relation is
\begin{align}\label{eq_oiiicii_sfr}
&\m{log}(L_\m{[OIII]}/L_\m{[CII]})\notag\\
&=-0.36\times\m{log}(\m{SFR}/[M_\odot\ \m{yr^{-1}}])+1.22
\end{align}
with a scatter of $0.38$ dex.
The significance of the anti-correlation is $4.6\sigma$, evaluated with a generalized Kendall rank correlation test that takes the upper and lower limits into account.
The origin of both the elevated ratios and the anti-correlation is discussed in Section \ref{ss_ratio}.

\begin{figure*}
\centering
\begin{minipage}{0.49\hsize}
\begin{center}
\includegraphics[width=0.9\hsize, bb=9 7 428 358,clip]{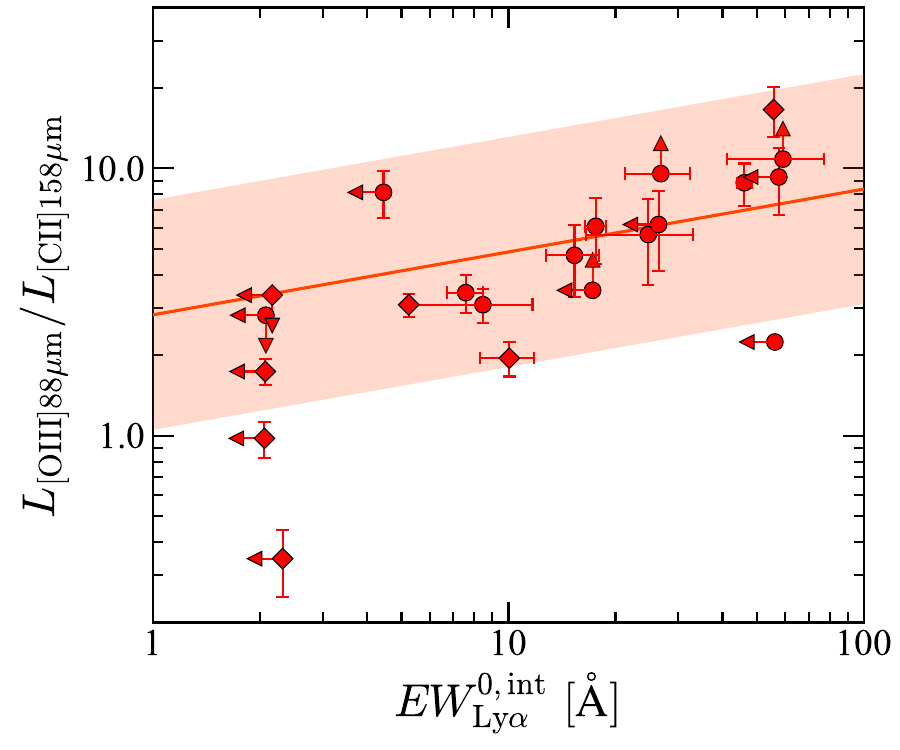}
\end{center}
\end{minipage}
\begin{minipage}{0.49\hsize}
\begin{center}
\includegraphics[width=0.9\hsize, bb=9 7 428 358,clip]{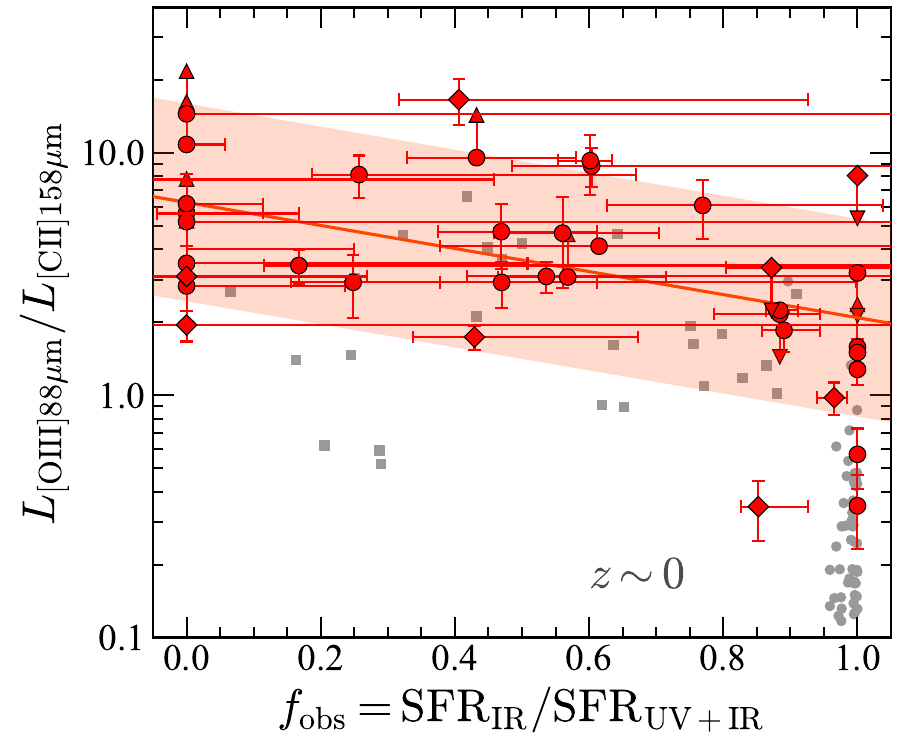}
\end{center}
\end{minipage}
\caption{
$L_\m{[OIII]}/L_\m{[CII]}$ ratios as a function of rest-frame Ly$\alpha$ equivalent width (left) and dust-obscured fraction of the star formation, $f_\m{obs}=\m{SFR_{IR}}/\m{SFR_{UV+IR}}$ (right).
The rest-frame intrinsic Ly$\alpha$ equivalent width, $EW^\m{0,int}_\m{Ly\alpha}$, is calculated from the observed rest-frame Ly$\alpha$ equivalent width following Equations (13)--(17) in \citet{2018ApJ...859...84H}.
The symbols are the same as in Figure \ref{fig_L_SFR}, where the leftward arrows in the left panel denote the $3\sigma$ upper limits of Ly$\alpha$ equivalent widths.
The red lines are our best-fit linear functions (Equations \ref{eq_oiiicii_ew} and \ref{eq_oiiicii_fobs}) with $1\sigma$ scatters (shaded regions).
The gray squares and circles in the right panel are the local galaxies of the Dwarf Galaxy Survey and GOALS, respectively.
Although the scatters are large, the $L_\m{[OIII]}/L_\m{[CII]}$ ratio increases with Ly$\alpha$ equivalent width and decreases with dust-obscured fraction.
}
\label{fig_OIIICII_EW}
\end{figure*}

The left panel of Figure \ref{fig_OIIICII_EW} presents the $L_\m{[OIII]}/L_\m{[CII]}$ ratios as a function of the rest-frame intrinsic Ly$\alpha$ equivalent width, $EW^\m{0,int}_\m{Ly\alpha}$.
Although the scatter is large, the ratio increases with equivalent width at the $3.8\sigma$ level, with a best-fit relation
\begin{align}\label{eq_oiiicii_ew}
\m{log}(L_\m{[OIII]}/L_\m{[CII]})=0.24\times\m{log}(EW^\m{0,int}_\m{Ly\alpha}/[\text{\AA}])+0.45
\end{align}
and a scatter of $0.43$ dex.
This trend is consistent with the anti-correlation with SFR, because galaxies with higher SFRs are more massive and thus older and dustier, and hence have smaller Ly$\alpha$ equivalent widths \citep{2006ApJ...645L...9A}.
Similarly, the right panel of Figure \ref{fig_OIIICII_EW} shows that the ratio decreases with the dust-obscured fraction of star formation, $f_\m{obs}=\m{SFR_{IR}}/\m{SFR_{UV+IR}}$, at the $4.1\sigma$ level, with
\begin{align}\label{eq_oiiicii_fobs}
\m{log}(L_\m{[OIII]}/L_\m{[CII]})=-0.48\times f_\m{obs}+0.80
\end{align}
and a scatter of $0.41$ dex, which is again expected because $f_\m{obs}$ increases with SFR and stellar mass \citep{2020AA...643A...4F,2024ApJ...971..161M}, and is consistent with the low ratios found in massive, dust-rich galaxies at $z\sim7$ \citep{2024MNRAS.527.6867A}.

\subsubsection{Spatial Positions of UV, \Oiii, \Cii, and Dust Emission}\label{ss_pos}

\begin{figure*}
\centering
\begin{minipage}{0.3\hsize}
\begin{center}
\includegraphics[width=0.9\hsize, bb=6 6 230 251,clip]{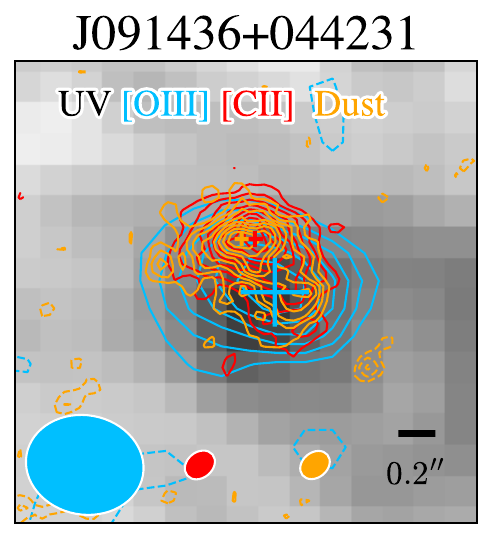}
\end{center}
\end{minipage}
\begin{minipage}{0.3\hsize}
\begin{center}
\includegraphics[width=0.9\hsize, bb=6 6 230 251,clip]{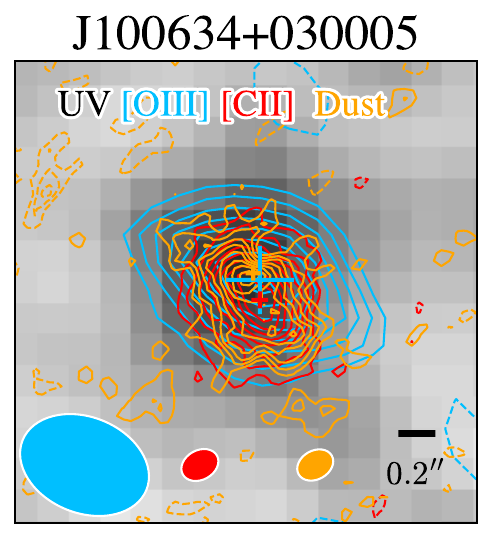}
\end{center}
\end{minipage}
\begin{minipage}{0.3\hsize}
\begin{center}
\includegraphics[width=0.9\hsize, bb=6 6 230 251,clip]{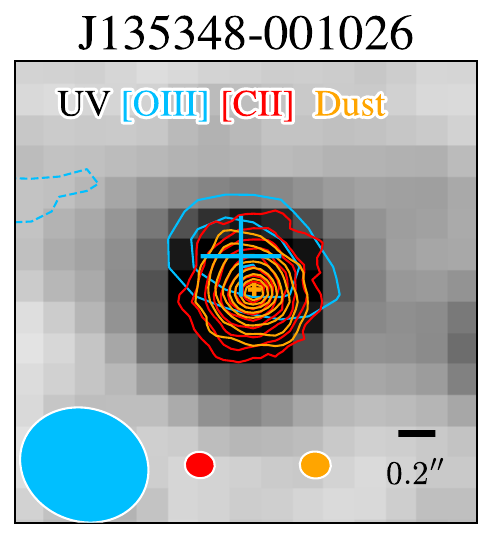}
\end{center}
\end{minipage}
\caption{
Spatial distributions of the UV, \Oiii88$\mu$m, \Cii158$\mu$m, and dust continuum emission of the three galaxies observed at high angular resolutions in \Cii158$\mu$m and dust continuum.
The cyan contours show the \Oiii88$\mu$m emission, which is the same data as in Figure \ref{fig_snap_OIIICII1}, while the red and orange contours show the high-resolution \Cii158$\mu$m and dust continuum emission, respectively, drawn from $\pm2\sigma$ with an interval of $1\sigma$, where the solid and dashed lines are the positive and negative contours.
The images are 2\farcs5$\times$2\farcs5, and the background gray-scale images are the rest-frame UV images (Subaru/HSC $z$-band).
The crosses indicate the respective emission peaks. The filled ellipses at the lower left corner denote the synthesized beam sizes of the corresponding data.
J091436$+$044231 hosts a dust-rich, \Cii158$\mu$m-bright region spatially distinct from its UV- and \Oiii88$\mu$m-bright region.
}
\label{fig_snap_highR}
\end{figure*}

Figure \ref{fig_snap_highR} presents the high-resolution \Cii158\mum and dust continuum images of the three bright targets, whose beam sizes are improved from $\sim0\farcs6$ to $\sim0\farcs2$, allowing us to compare the spatial distributions of the UV, \Oiii88\mum, \Cii158\mum, and dust emission.
In J100634$+$030005 and J135348$-$001026, the UV, \Oiii88\mum, \Cii158\mum, and dust emission are spatially coincident within peak position uncertainties.
In J091436$+$044231, in contrast, the peaks of the \Cii158\mum and dust emission are offset from the centers of the \Oiii88\mum and UV emission.
The offset from the UV center is $0\farcs3-0\farcs4$, which is significantly larger than the positional uncertainties of the \Cii158\mum and dust peaks ($0\farcs03$) and the UV centroid ($0\farcs05$).
The offset from the \Oiii88\mum peak, $0\farcs3\pm0\farcs2$, is less significant.
Such an offset suggests that the galaxy hosts both a young, dust-poor star-forming region bright in the UV and \Oiii88\mum and a dust-rich region bright in the \Cii158\mum and dust continuum, which can be produced either by internal processes or by a merger.
Spatial offsets between the stellar and \Cii158\mum emission are empirically found in star-forming galaxies at $z\sim4-6$ \citep{2025AA...699A..80H}, while offsets between the UV emission and the dust-obscured star-forming regions are also seen in simulated galaxies \citep{2022MNRAS.513.5621P}.

\begin{figure}
\centering
\begin{minipage}{0.99\hsize}
\includegraphics[width=0.99\hsize, bb=3 5 472 388,clip]{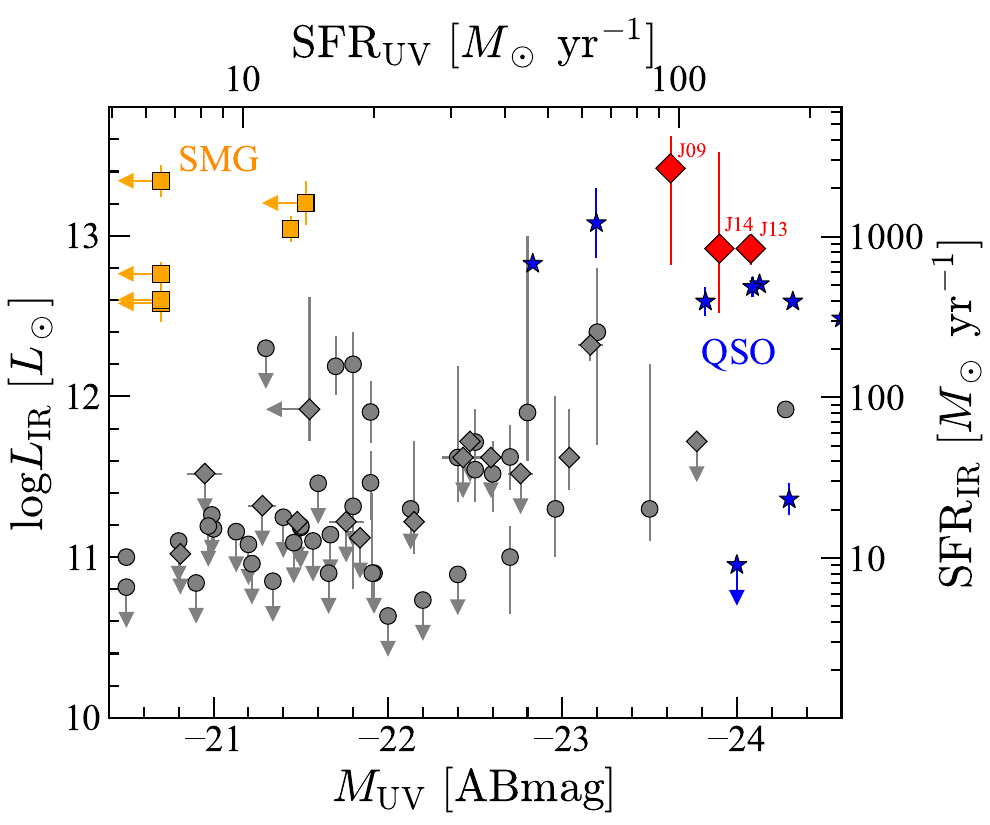}
\end{minipage}
\caption{
Infrared luminosities as a function of UV magnitude.
The red diamonds denote the three SERENADE galaxies with high $L_\m{IR}$, while the gray diamonds and circles denote the other SERENADE galaxies and the galaxies in the literature (Table \ref{tab_literature}), respectively, where downward arrows denote $3\sigma$ upper limits.
The orange squares and blue stars show SMGs and quasars at $z\sim5-7$ compiled from the literature, respectively.
The top and right axes show SFRs converted from $M_\m{UV}$ and $L_\m{IR}$ with Equations \ref{eq_sfruv} and \ref{eq_sfrir}, respectively.
The three brightest targets have infrared luminosities comparable to those of the SMGs and quasars, although no AGN signatures are seen in their rest-frame UV spectra.
}
\label{fig_MUV_LIR}
\end{figure}

\begin{figure}
\centering
\begin{minipage}{0.99\hsize}
\includegraphics[width=0.99\hsize, bb=6 6 493 422,clip]{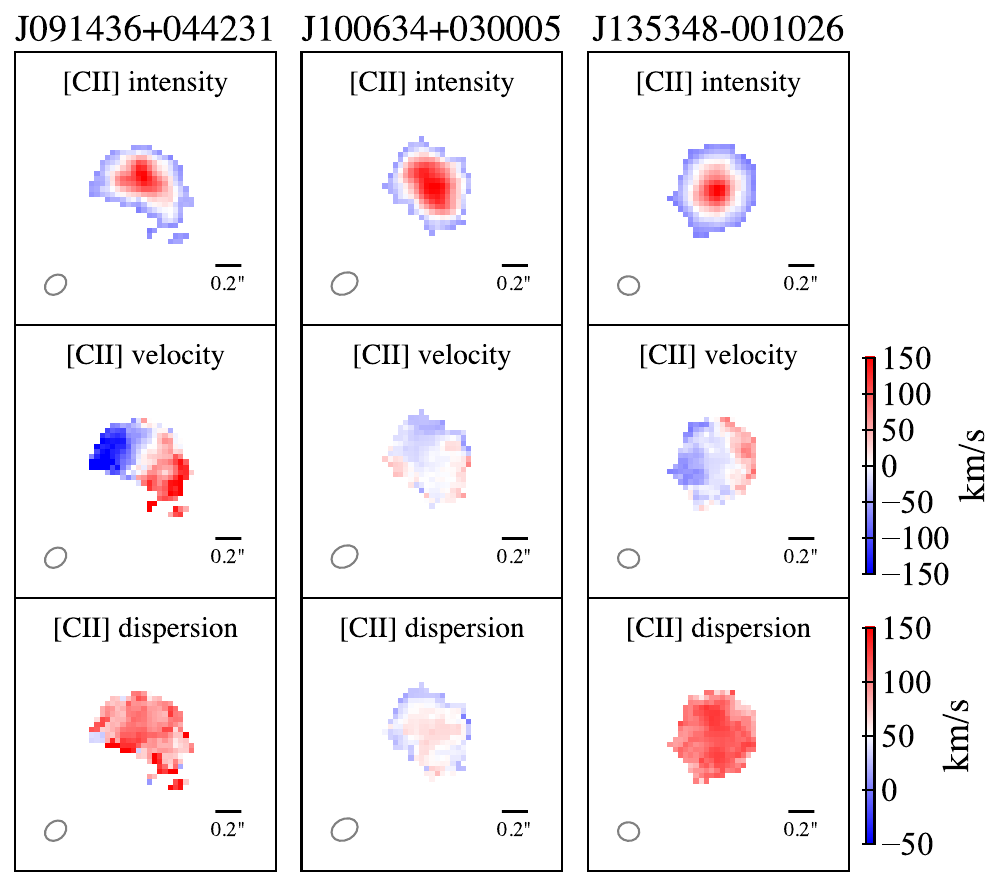}
\end{minipage}
\caption{
Moment maps of the \Cii158\mum emission of the three galaxies observed at high angular resolutions.
From top to bottom, the 2\arcsec$\times$2\arcsec\ panels show the integrated intensity (moment 0), the velocity (moment 1), and the velocity dispersion (moment 2) maps, centered on the \Cii158$\mu$m emission centroid of each galaxy.
The open ellipses at the lower left corner indicate the synthesized beams.
All three galaxies show velocity gradients, which can be explained either by rotation or by a merger.
}
\label{fig_mom012}
\end{figure}

Figure \ref{fig_MUV_LIR} compares the infrared luminosities and the absolute UV magnitudes of our galaxies with those of SMGs and quasars at similar redshifts.
Three of our targets, J091436$+$044231, J135348$-$001026, and J142824$+$015934, have $\m{log}(L_\m{IR}/L_\odot)=12.9-13.4$, corresponding to $\m{SFR_{IR}}=840-2700\ M_\odot\ \m{yr^{-1}}$, comparable to SMGs, while they are also UV-luminous with $M_\m{UV}=-24.1$ to $-23.6$ mag, unlike typical SMGs that are faint in the rest-frame UV.
These three galaxies fall in the same region as the quasars in this diagram, but no broad or high-ionization lines are seen in their rest-frame UV spectra, and thus they are not luminous quasars.
The offset found in J091436$+$044231 (Figure \ref{fig_snap_highR}) suggests that such a combination of the luminous UV and infrared emission is produced by two star-forming regions with different dust attenuation, either in a single galaxy or in a merger.
The \Cii158\mum moment maps of the three galaxies observed at high angular resolutions (Figure \ref{fig_mom012}) show velocity gradients, which are equally consistent with a rotating disk and a merger; deeper high-resolution spectroscopic observations, such as those with ALMA and the JWST/NIRSpec integral field unit, are needed to distinguish between these possibilities.

\subsection{\Oi145$\mu$m Line}\label{ss_oi}

\begin{deluxetable*}{lccccccccccccc}
\tablecaption{SERENADE ALMA \Oi, \Nii, and CO Observations}
\label{tab_ohers}
\tabletypesize{\small}
\setlength{\tabcolsep}{3pt}
\tablehead{\colhead{Name} & \colhead{J091436$+$044231}  & \colhead{J100634$+$030005}  & \colhead{J135348$-$001026} }
\startdata
$F_\m{[OI]145\mu m}\ (\m{Jy\ km\ s^{-1}})$ & $0.47\pm0.07\,(6.3\sigma)$ & $<0.35\,(2\sigma)$ & $1.66\pm0.06\,(26.2\sigma)$\\
$F_\m{[NII]122\mu m}\ (\m{Jy\ km\ s^{-1}})$ & $<0.90\,(2\sigma)$ & \nodata & $0.30\pm0.08\,(4.0\sigma)$\\
$F_\m{[NII]205\mu m}\ (\m{Jy\ km\ s^{-1}})$ & $<0.65\,(2\sigma)$ & $<0.78\,(2\sigma)$ & $<0.43\,(2\sigma)$\\
$F_\m{CO(6-5)}\ (\m{Jy\ km\ s^{-1}})$ & $<1.32\,(2\sigma)$ & $<0.51\,(2\sigma)$ & $1.32\pm0.19\,(7.1\sigma)$\\
$F_\m{CO(3-2)}\ (\m{Jy\ km\ s^{-1}})$ & \nodata & \nodata & $0.53\pm0.06\,(9.1\sigma)$\\
\hline
$L_\m{[OI]145\mu m}\ (L_\odot)$ & $(4.8\pm0.8)\times10^{8}$ & $<3.7\times10^{8}$ & $(1.9\pm0.1)\times10^{9}$\\
$L_\m{[NII]122\mu m}\ (L_\odot)$ & $<1.1\times10^{9}$ & \nodata & $(4.1\pm1.0)\times10^{8}$\\
$L_\m{[NII]205\mu m}\ (L_\odot)$ & $<4.8\times10^{8}$ & $<5.6\times10^{8}$ & $<3.5\times10^{8}$\\
$L_\m{CO(6-5)}\ (L_\odot)$ & $<4.6\times10^{8}$ & $<1.8\times10^{8}$ & $(4.9\pm0.7)\times10^{8}$\\
$L_\m{CO(3-2)}\ (L_\odot)$ & \nodata & \nodata & $(9.8\pm1.1)\times10^{7}$\\
\hline
$M_\m{gas}\ (M_\odot)$ & $<3.0\times10^{11}$ & $<1.8\times10^{11}$ & $(2.7\pm0.3)\times10^{11}$\\
$t_\m{depl}\ (\m{Gyr})$ & $<0.11$ & $<1.8$ & $0.27_{-0.14}^{+0.06}$\\
\hline
$(n_\m{H,PDR},\,G_0)_\m{FIR}^\dagger$ & $\sim(3.2\times10^{2},\,1.0\times10^{4})$ & \nodata & $\sim(4.3\times10^{3},\,2.0\times10^{3})$\\
 & or $\sim(7.5\times10^{5},\,1.0\times10^{1})$ & \nodata & or $\sim(3.1\times10^{5},\,3.6\times10^{1})$\\
$(n_\m{H,PDR},\,G_0)_\m{CO}^\dagger$ & \nodata & \nodata & $\sim(4.6\times10^{4},\,2.0\times10^{2})$\\
\enddata
\tablecomments{Errors are $1\sigma$ and upper limits are $2\sigma$. The CO luminosities are the observed values, and the gas masses are corrected for the effect of the CMB and calculated with $\alpha_\m{CO}=1\ M_\odot\ (\m{K\ km\ s^{-1}\ pc^2})^{-1}$ (Section \ref{ss_co}).\\
$^\dagger$ Pairs of the hydrogen density of the PDR in $\m{cm^{-3}}$ and the far-UV radiation field in Habing estimated from the PDR modeling in Section \ref{ss_pdrt}. The subscripts FIR and CO indicate the fits with the \Oi145\mum and \Cii158\mum lines and the far-infrared continuum, and with the \Oi145\mum, \Cii158\mum, and CO lines, respectively.}
\end{deluxetable*}

\begin{figure*}
\centering
\begin{minipage}{1\hsize}
\begin{center}
\includegraphics[height=0.22\textheight, bb=-32 6 230 251,clip]{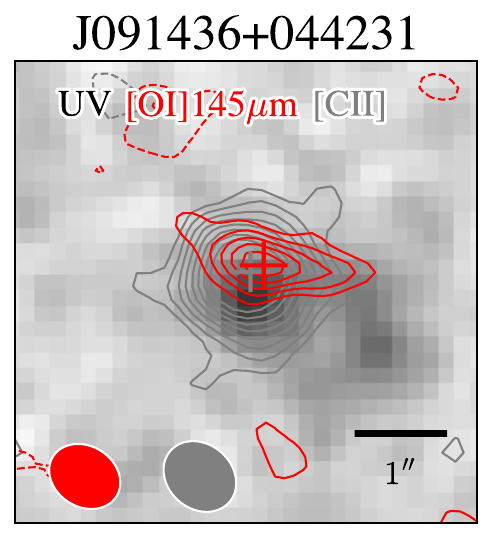}
\includegraphics[height=0.22\textheight, bb=-10 6 230 251,clip]{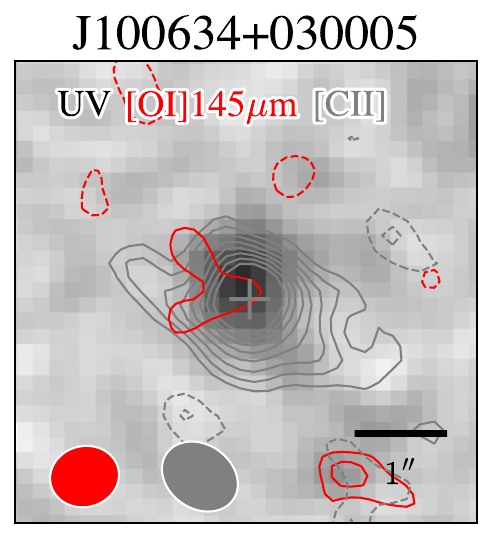}
\includegraphics[height=0.22\textheight, bb=-10 6 230 251,clip]{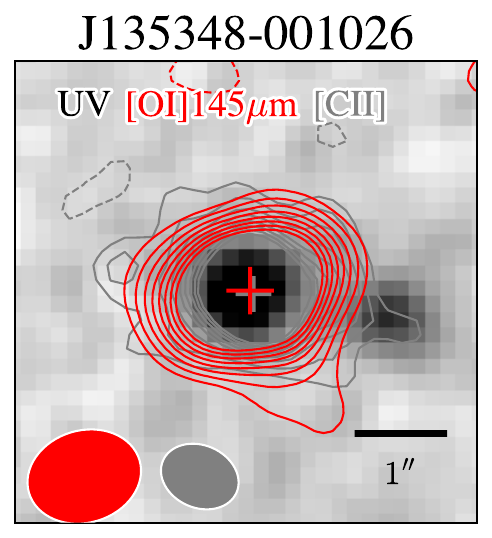}
\end{center}
\vspace{-0.7cm}
\begin{center}
\includegraphics[height=0.2\textheight, bb=10 0 360 281,clip]{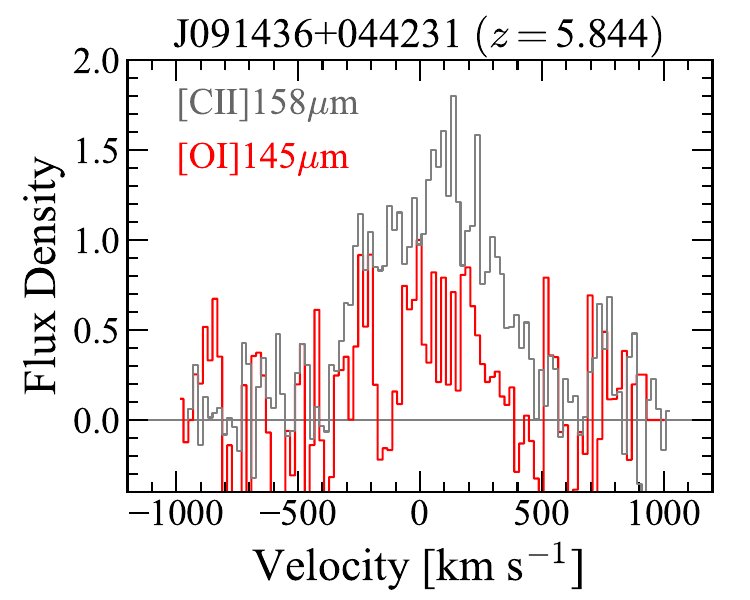}
\includegraphics[height=0.2\textheight, bb=58 0 360 281,clip]{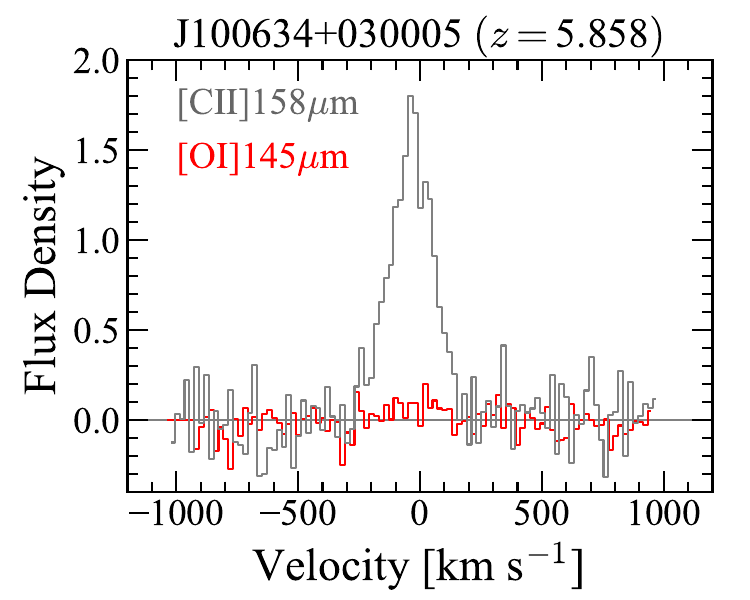}
\includegraphics[height=0.2\textheight, bb=58 0 343 281,clip]{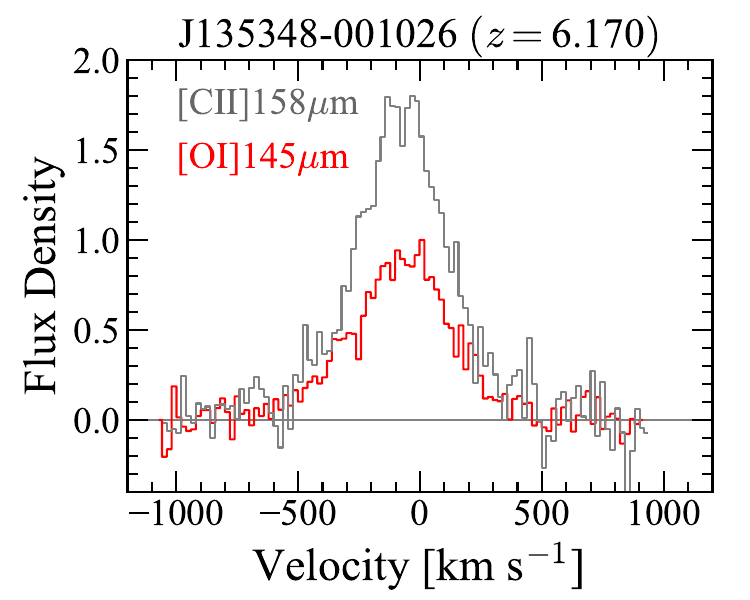}
\end{center}
\end{minipage}
\caption{
ALMA observations of the \Oi145\mum line.
For each galaxy, the upper panel shows the emission maps of \Oi145\mum (red) and \Cii158\mum (gray) after the continuum subtraction, with the contours drawn from $\pm2\sigma$ to $\pm9\sigma$ with an interval of $1\sigma$, where the solid and dashed lines are the positive and negative contours.
The background is the rest-frame UV image (Subaru/HSC $z$-band), the images are 5\arcsec$\times$5\arcsec, and the filled ellipses at the lower left corner indicate the synthesized beams.
The lower panel presents the continuum-subtracted spectra in arbitrary units, where the velocity zero point corresponds to the systemic redshift labeled at the top of the panel.
The \Oi145\mum emission is significantly detected in J091436$+$044231 and J135348$-$001026.
}
\label{fig_snap_OI}
\end{figure*}

Figure \ref{fig_snap_OI} presents \Oi145\mum observations of the three brightest targets, and Table \ref{tab_ohers} summarizes the measurements.
The \Oi145\mum, \Nii, and CO data presented in this and the following sections are reduced and measured in the same manner as for \Cii158\mum and \Oiii88\mum, including the continuum subtraction (Sections \ref{ss_alma} and \ref{ss_det}).
The \Oi145\mum emission is detected in J091436$+$044231 and J135348$-$001026 at $6.3\sigma$ and $26.2\sigma$, respectively, while it is not detected in J100634$+$030005.
In J091436$+$044231, the \Oi145\mum emission peak is offset by $\sim0\farcs4$ from the center of the rest-frame UV emission and coincides with the \Cii158\mum peak, consistent with the picture that the \Oi145\mum and \Cii158\mum lines arise from the same dust-rich PDRs (Section \ref{ss_pos}).
For this galaxy we center the aperture on the \Oi145\mum emission peak, and centering it on the UV position instead lowers the significance to $3.9\sigma$.
The \Oi145\mum line has so far been detected in only a handful of galaxies at $z>5$, most of which are SMGs or quasar host galaxies \citep{2019AA...631A.167D,2023ApJ...949...87L}, with a few star-forming galaxies observed recently \citep{2026ApJ..1004..194F}. We use our measurements to constrain the ISM properties in Section \ref{ss_ratio}.

\subsection{\Nii122$\mu$m,205$\mu$m Lines}\label{ss_nii}

\begin{figure}
\centering
\begin{minipage}{1\hsize}
\begin{center}
\includegraphics[height=0.16\textheight, bb=-32 6 230 251,clip]{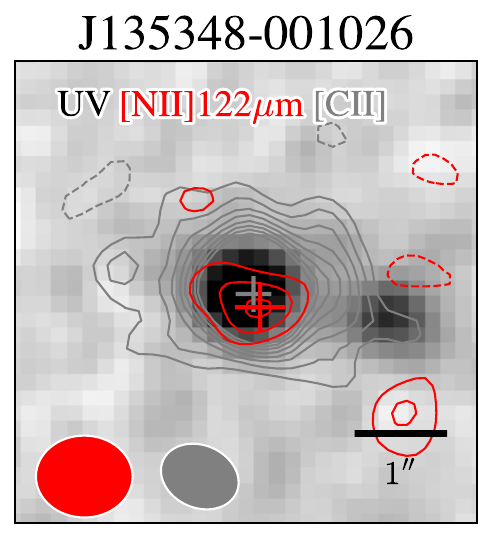}
\includegraphics[height=0.16\textheight, bb=6 6 230 251,clip]{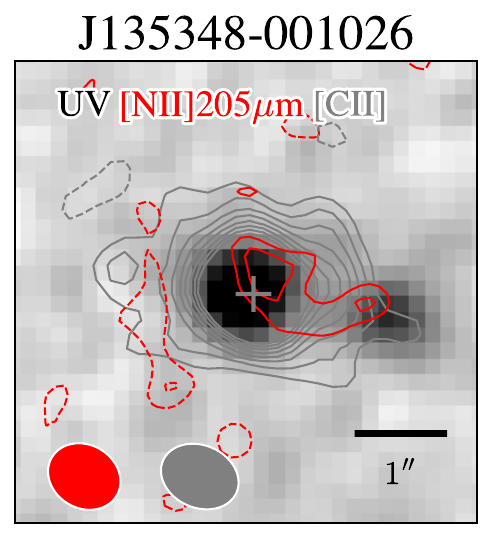}
\end{center}
\vspace{-0.7cm}
\begin{center}
\includegraphics[height=0.145\textheight, bb=10 0 343 281,clip]{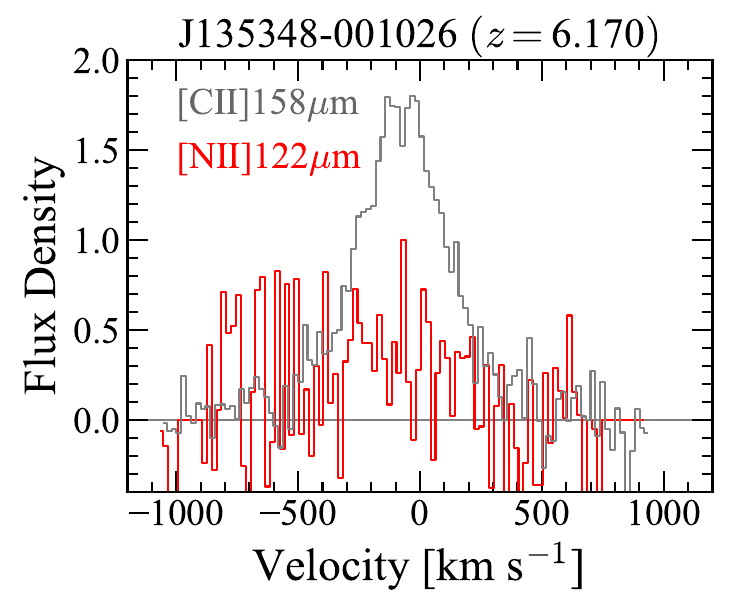}
\includegraphics[height=0.145\textheight, bb=58 0 343 281,clip]{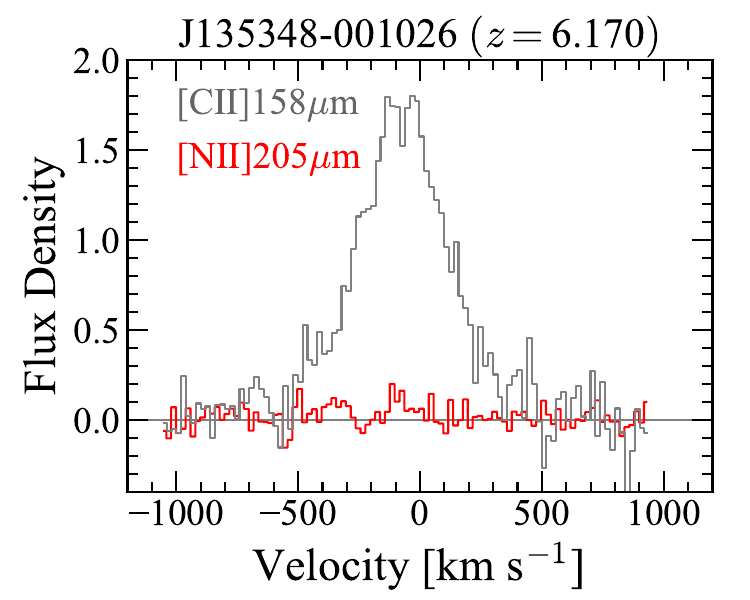}
\end{center}
\end{minipage}
\caption{
Same as Figure \ref{fig_snap_OI} but for the \Nii122\mum (left) and the \Nii205\mum (right) observations of J135348$-$001026.
The red and gray contours in the upper panels show the \Nii\ and \Cii158\mum emission, respectively.
The \Nii122\mum emission is tentatively detected, while the \Nii205\mum emission is not.
}
\label{fig_snap_NII}
\end{figure}

Figure \ref{fig_snap_NII} presents the \Nii122\mum and \Nii205\mum observations of J135348$-$001026.
The \Nii122\mum line is tentatively detected at $4.0\sigma$, while the \Nii205\mum line is not detected (Table \ref{tab_ohers}).
Because the two \Nii\ transitions arise from the same ion and have different critical densities, their ratio is a good diagnostic of the electron density of the ionized gas, which is only weakly sensitive to metallicity and electron temperature \citep{2016ApJ...826..175H}.
The measurements give $L_\m{[NII]122\mu m}/L_\m{[NII]205\mu m}>0.85$ ($3\sigma$), corresponding to $n_\m{e}>8\ \m{cm^{-3}}$ for an electron temperature of $10^4$ K calculated with {\sc PyNeb} \citep{2015AA...573A..42L}.
This limit is too weak to provide a meaningful constraint on the high densities inferred for high-redshift galaxies \citep[e.g.,][]{2023ApJ...956..139I}, and much deeper observations are needed.

\subsection{CO(6--5) and CO(3--2) Lines}\label{ss_co}

\begin{figure*}
\centering
\begin{minipage}{1\hsize}
\begin{center}
\includegraphics[height=0.2\textheight, bb=-32 6 230 251,clip]{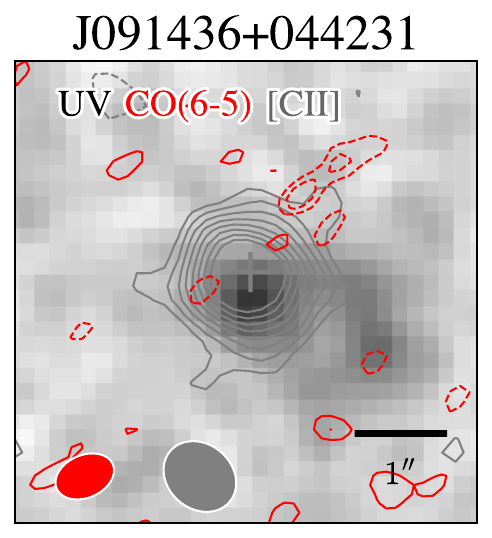}
\includegraphics[height=0.2\textheight, bb=6 6 230 251,clip]{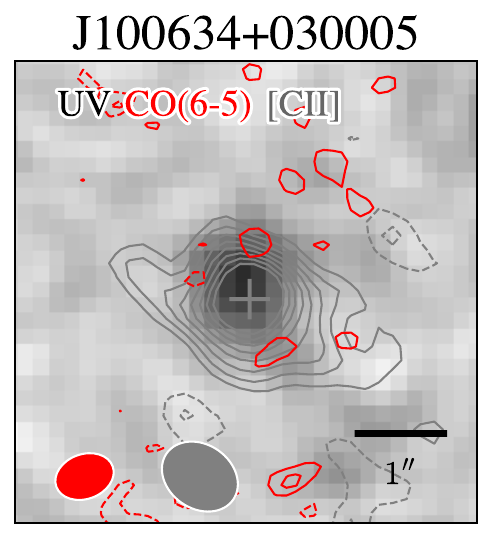}
\includegraphics[height=0.2\textheight, bb=6 6 230 251,clip]{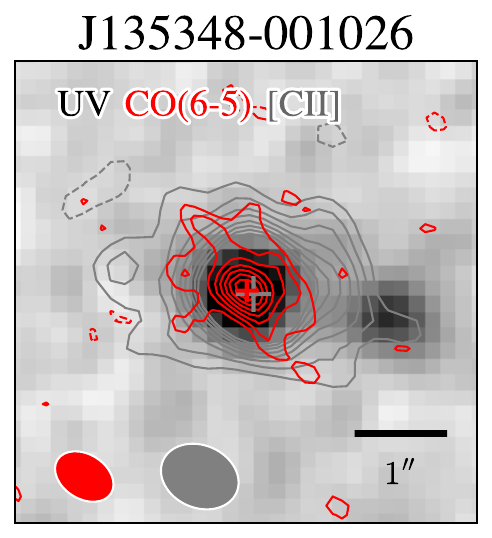}
\includegraphics[height=0.2\textheight, bb=6 6 230 251,clip]{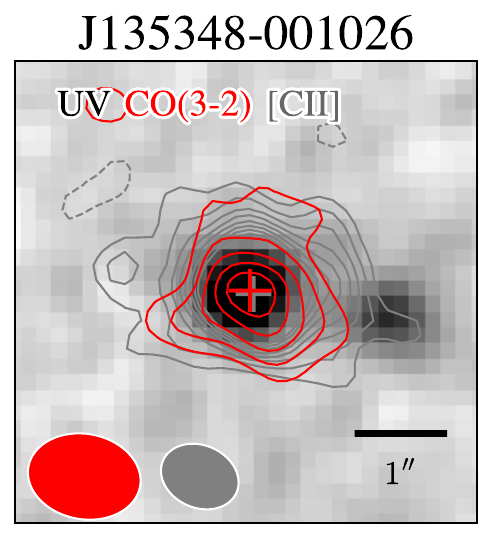}
\end{center}
\vspace{-0.7cm}
\begin{center}
\includegraphics[height=0.18\textheight, bb=10 0 343 281,clip]{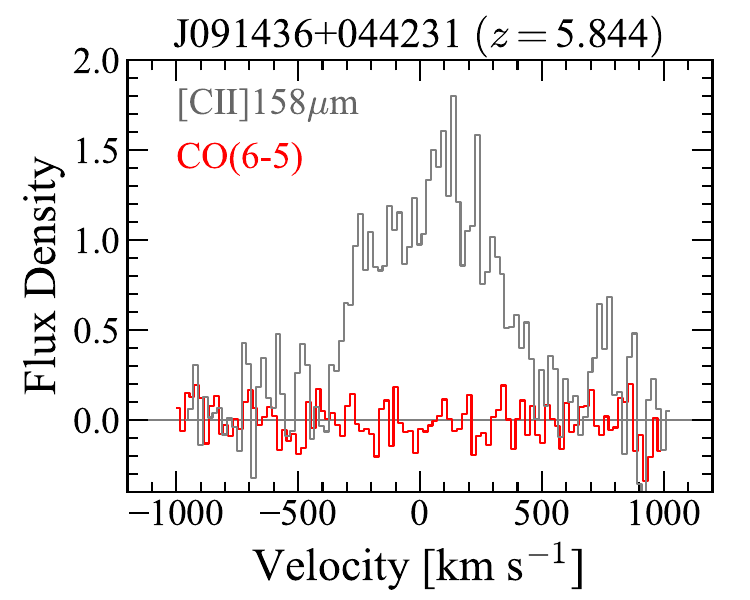}
\includegraphics[height=0.18\textheight, bb=58 0 343 281,clip]{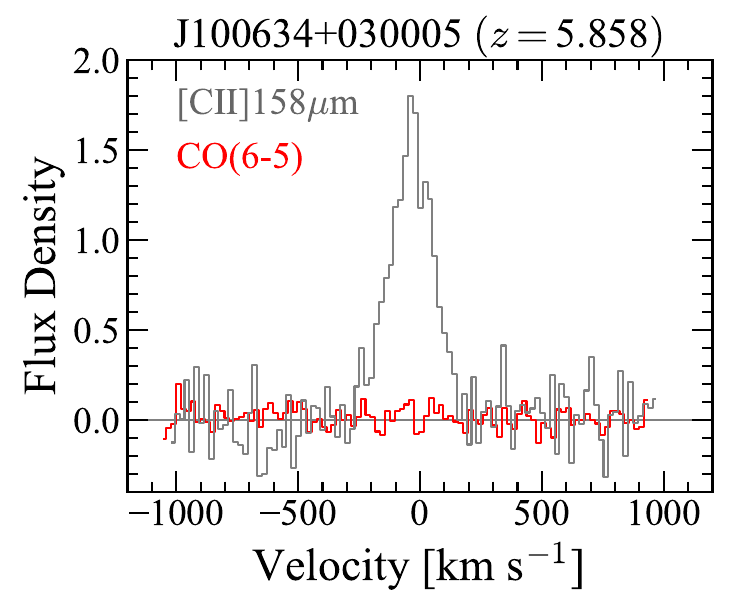}
\includegraphics[height=0.18\textheight, bb=58 0 343 281,clip]{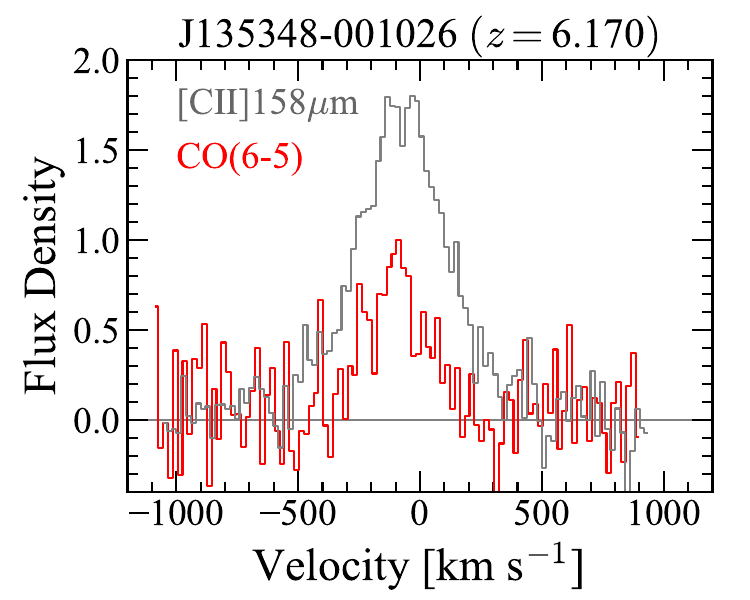}
\includegraphics[height=0.18\textheight, bb=58 0 343 281,clip]{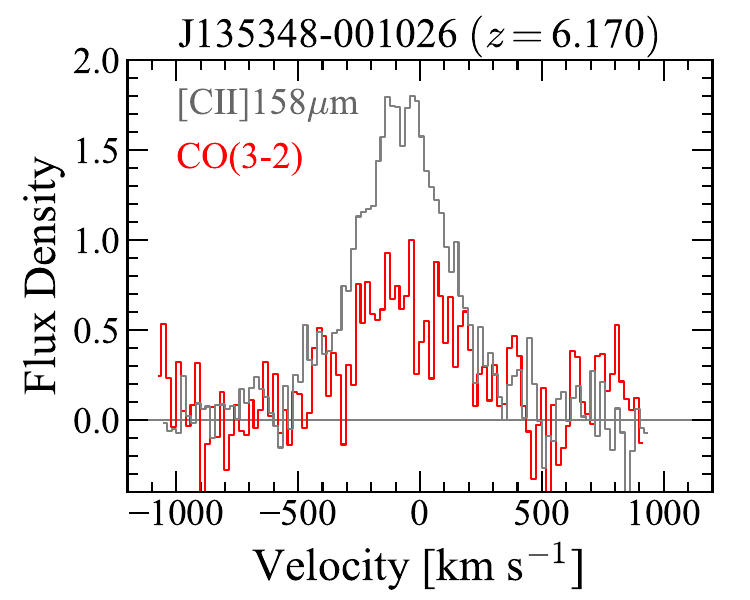}
\end{center}
\end{minipage}
\caption{
Same as Figure \ref{fig_snap_OI} but for the CO(6--5) observations of our three galaxies and the CO(3--2) observation of J135348$-$001026 (rightmost).
The red and gray contours in the upper panels show the CO and \Cii158\mum emission, respectively.
The CO(6--5) and CO(3--2) emission lines are detected in J135348$-$001026.
}
\label{fig_snap_CO}
\end{figure*}

Figure \ref{fig_snap_CO} presents the CO(6--5) observations of the three brightest targets and the CO(3--2) observation of J135348$-$001026.
The CO lines are detected only in J135348$-$001026, at $9.1\sigma$ in CO(3--2) and $7.1\sigma$ in CO(6--5), while we obtain upper limits for J091436$+$044231 and J100634$+$030005 (Table \ref{tab_ohers}).
We also search all the spectral windows of our data for other emission lines such as the high-$J$ CO, H$_2$O, and OH lines.
Among them, the lines covered are CO(18--17) in the \Oi145\mum data of the three galaxies and CO(29--28) in the \Oiii88\mum data of J022023$-$050431 and J085723$+$014254, and none of them is detected at $>2\sigma$.

We estimate the molecular gas masses from the CO luminosities.
We convert the CO(6--5) and CO(3--2) luminosities into CO(1--0) luminosities assuming average brightness temperature ratios of $L'_\m{CO(3-2)}/L'_\m{CO(1-0)}=0.42$ and $L'_\m{CO(6-5)}/L'_\m{CO(1-0)}=0.16$ measured for the star-forming galaxies at $z\sim1.5$ by \citet{2015AA...577A..46D}, where the latter follows from their $L'_\m{CO(5-4)}/L'_\m{CO(1-0)}=0.23$ under the assumption $I_\m{CO(6-5)}\simeq I_\m{CO(5-4)}$, as adopted by \citet{2022ApJ...941...74O} for the $z\sim6$ UV-luminous galaxies that we compare with below.
We correct the CO luminosities for the effect of the CMB following \citet{2013ApJ...766...13D}, dividing them by $1-B_\nu[T_\m{CMB}(z)]/B_\nu[T_\m{exc}]$, where $B_\nu$ is the Planck function and the excitation temperature, $T_\m{exc}$, is assumed to be equal to the dust temperature, as in \citet{2022ApJ...941...74O}.
The fractions of the observed fluxes to the intrinsic ones are $0.75$ and $0.66$ for CO(6--5) and CO(3--2) of J135348$-$001026, respectively, and $0.89$ and $0.59$ for CO(6--5) of J091436$+$044231 and J100634$+$030005, respectively.
We adopt a CO-to-H$_2$ conversion factor of $\alpha_\m{CO}=1\ M_\odot\ (\m{K\ km\ s^{-1}\ pc^2})^{-1}$ including the contribution of helium for our three galaxies, which is similar to the values often assumed for the SMGs \citep[e.g.,][]{2013MNRAS.429.3047B} and comparable to that predicted for a simulated galaxy at $z\sim6$ \citep{2018MNRAS.473..271V}.
For J091436$+$044231 and J100634$+$030005, we estimate upper limits on the gas masses from CO(6--5).
For J135348$-$001026, we use the CO(3--2) line, whose excitation correction is smaller than that of CO(6--5).
The CO(3--2) and CO(6--5) lines give $M_\m{gas}=2.7\times10^{11}$ and $3.8\times10^{11}\ M_\odot$, respectively, which agree within a factor of $1.4$.
These masses correspond to $L'_\m{CO(6-5)}/L'_\m{CO(3-2)}=0.55$ after the CMB correction.
This ratio is close to the values measured for the SMGs \citep[$0.40-0.50$;][]{2013MNRAS.429.3047B,2021MNRAS.501.3926B}, and lower than those of the quasar host galaxies at $z\gtrsim6$, whose CO lines are nearly thermalized up to $J=6$ \citep{2024AA...684A..33K}.
The CO excitation of J135348$-$001026 is thus similar to those of the starburst galaxies and does not require an AGN, although the two mid-$J$ lines alone do not allow us to draw a firm conclusion.
The resulting gas mass constraints are summarized in Table \ref{tab_ohers}.

We examine the adopted conversion factor by comparing the gas mass of J135348$-$001026 with its dynamical mass.
Assuming a rotating disk, we estimate the dynamical mass from the high-resolution \Cii158\mum data following \citet{2013ApJ...773...44W}, $M_\m{dyn}/M_\odot=1.16\times10^{5}\,v_\m{cir}^2D$, where $v_\m{cir}=0.75\,\m{FWHM}/\m{sin}\,i$ is the circular velocity in km s$^{-1}$ with inclination $i$, and $D=4.8$ kpc is the disk diameter defined as $1.5$ times the beam-deconvolved FWHM of the major axis.
With the inclination of $i=29^\circ$ inferred from the \Cii158\mum axis ratio of $0.87$, we obtain $M_\m{dyn}=3.0\times10^{11}\ M_\odot$.
The gas mass obtained with $\alpha_\m{CO}=1\ M_\odot\ (\m{K\ km\ s^{-1}\ pc^2})^{-1}$, is $M_\m{gas}=2.7\times10^{11}\ M_\odot$, comparable to this dynamical mass.
It is also comparable to the gas mass of $2.9\times10^{11}\ M_\odot$ estimated from the \Cii158\mum luminosity with the conversion factor of \citet{2018MNRAS.481.1976Z}.
In contrast, if we adopt $\alpha_\m{CO}=4.5\ M_\odot\ (\m{K\ km\ s^{-1}\ pc^2})^{-1}$, as in \citet{2022ApJ...941...74O} for the UV-luminous galaxies at $z\sim6$, the gas mass is $M_\m{gas}=1.2\times10^{12}\ M_\odot$, four times larger than the dynamical mass.
A similar dynamical constraint, $\alpha_\m{CO}\lesssim3.5\ M_\odot\ (\m{K\ km\ s^{-1}\ pc^2})^{-1}$, is obtained for REBELS-25 at $z=7.31$ \citep{2026MNRAS.549ag924C}.
This conversion factor is thus too large for this galaxy, unless the molecular gas is much more extended than the \Cii158\mum emission detected in the high-resolution data, which cannot be tested with our CO data taken at lower angular resolutions ($0\farcs68\times0\farcs48$ and $1\farcs23\times0\farcs92$ for CO(6--5) and CO(3--2), respectively).

\begin{figure}
\centering
\begin{minipage}{0.9\hsize}
\includegraphics[width=0.99\hsize, bb=10 8 428 343]{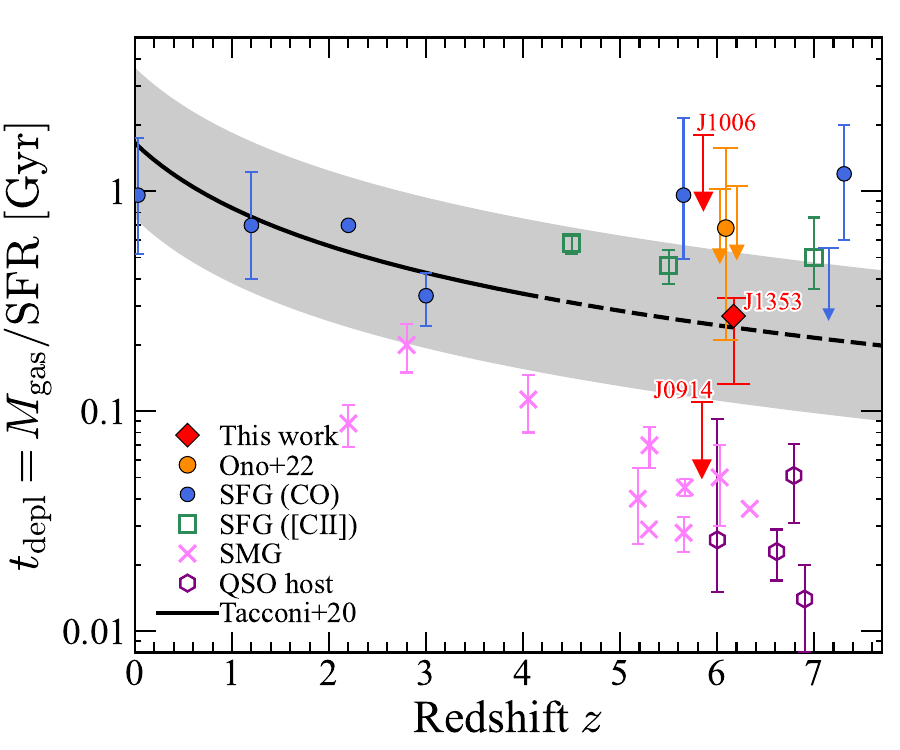}
\end{minipage}
\caption{
Gas depletion timescales, $t_\m{depl}=M_\m{gas}/\m{SFR}$, as a function of redshift.
The red diamond is one of our SERENADE galaxies, J135348$-$001026, and the downward arrows denote the $2\sigma$ upper limits.
The orange circle is a UV-luminous galaxy at $z\sim6$ in \citet{2022ApJ...941...74O}, the blue circles are the star-forming galaxies with the CO measurements \citep{2013ApJ...768...74T,2017ApJS..233...22S,2017AA...603A..93M,2019ApJ...882..168P,2026MNRAS.549ag924C}, and the magenta crosses and purple open hexagons are the SMGs \citep{2010ApJ...720L.131R,2013MNRAS.429.3047B,2013Natur.496..329R,2014AA...569A..98T,2016MNRAS.457.4406A,2018ApJ...861...43P,2020ApJ...895...81R,2021MNRAS.501.3926B,2022ApJ...933..242Z} and quasar host galaxies \citep{2017ApJ...845..154V,2018AA...619A..39F,2024AA...684A..33K} in the literature, respectively.
The black curve and the gray shaded region are the scaling relation of \citet{2020ARAA..58..157T} for the main-sequence galaxies with $\m{log}(M_*/M_\odot)=10.7$ and for those offset from the main sequence by a factor of $0.2-5$, respectively, where the dashed curve at $z>4$ is the extrapolation beyond the redshift range of the CO measurements used in \citet{2020ARAA..58..157T}.
The green open squares are the \Cii158\mum-based timescales of the galaxies in the ALPINE and REBELS surveys \citep{2020AA...643A...5D,2024AA...682A..24A}, and the blue downward arrow is the upper limit for B14-65666 at $z=7.15$ obtained from the dust, \Cii158\mum, and dynamical masses \citep{2023ApJ...952...48H}.
J135348$-$001026 has the gas depletion timescale between those of the SMGs and the UV-luminous galaxies at the similar redshifts.
}
\label{fig_tdep}
\end{figure}

Figure \ref{fig_tdep} presents the gas depletion timescales, $t_\m{depl}=M_\m{gas}/\m{SFR}$, as a function of redshift.
Previous CO observations have shown that SMGs and quasar host galaxies at $z>5$ have gas depletion timescales of $\sim0.01-0.1$ Gyr, shorter than the extrapolation of the scaling relation for main-sequence galaxies at lower redshifts \citep{2020ARAA..58..157T}, while UV-luminous galaxies have longer timescales of $\sim1$ Gyr \citep{2019ApJ...882..168P,2022ApJ...941...74O}, including REBELS-25 at $z=7.31$ \citep[$1.2^{+0.8}_{-0.6}$ Gyr;][]{2026MNRAS.549ag924C}.
J135348$-$001026 has $t_\m{depl}=0.27^{+0.06}_{-0.14}$ Gyr.
Because J135348$-$001026 is luminous both in the rest-frame UV and in the infrared, it is reasonable that its gas depletion timescale lies between those of SMGs and UV-luminous galaxies.
The other two galaxies are not detected in CO and give upper limits of $t_\m{depl}<0.11$ and $<1.8$ Gyr ($2\sigma$).

\section{Discussion}\label{ss_dis}

\subsection{Evolution and Anti-Correlation of the \Oiii/\Cii Ratio}\label{ss_ratio}

\subsubsection{Cloudy Modeling}\label{ss_cloudy}

To interpret the observed line ratios, we compute a grid of photoionization models with {\sc cloudy} version 17.01 \citep{2017RMxAA..53..385F}, following \citet{2020ApJ...896...93H}.
We assume a single set of physical conditions for each galaxy, although the ISM likely consists of multiple zones (Section \ref{ss_intro}), so that the derived parameters should be regarded as luminosity-weighted averages.
The incident spectra are taken from BPASS v2.1 \citep{2017PASA...34...58E} for a $10^6$ yr old burst with binaries and an initial mass function with a slope of $-1.35$ and an upper mass cutoff of $100\ M_\odot$.
The spectra irradiate a plane-parallel cloud of a constant pressure, including the cosmic-ray background and the cosmic microwave background at $z=6$.
The gas-phase abundances are set to solar abundances, and thus the solar C/O abundance ratio, scaled to the adopted metallicity with depletion onto dust grains, and Orion-type grains and polycyclic aromatic hydrocarbons are included with the abundances also scaled to the metallicity.
We include a magnetic field of $10^{-4.5}$ G ($\simeq32\ \mu$G), following \citet{2022ApJ...935..119S}, whose pressure limits the compression of the neutral gas in the PDR under the constant pressure condition.
We stop the calculations at $A_V=100$ mag so that the models cover both the \Hii\ region and the PDR, which allows us to predict the \Oiii88\mum, \Cii158\mum, and \Oi145\mum lines simultaneously.
We vary the ionization parameter over $\m{log}U_\m{ion}=-4$ to $-0.5$ with a step of $0.5$, the metallicity over $Z=0.05$, $0.2$, $0.4$, $1$, $2$, and $3\,Z_\odot$, and the hydrogen density of the ionized gas over $\m{log}(n_\m{H,HII}/[\m{cm^{-3}}])=0.5$, $1$, $2$, and $3$, where $n_\m{H,HII}$ is the hydrogen density at the illuminated face of the cloud and is equal to the electron density of the ionized gas.
The density inside the cloud is determined by the constant pressure condition, and is almost constant in the \Hii\ region (see Figure 2 in \citealt{2011AA...526A.149N}).
The predicted line luminosities are converted into $L/\m{SFR}$ using the H$\alpha$ luminosity and the conversion of \citet{1998ARAA..36..189K} scaled to our initial mass function.

\begin{figure*}
\centering
\includegraphics[height=0.2657\textwidth, bb=45 5.5 353 353,clip]{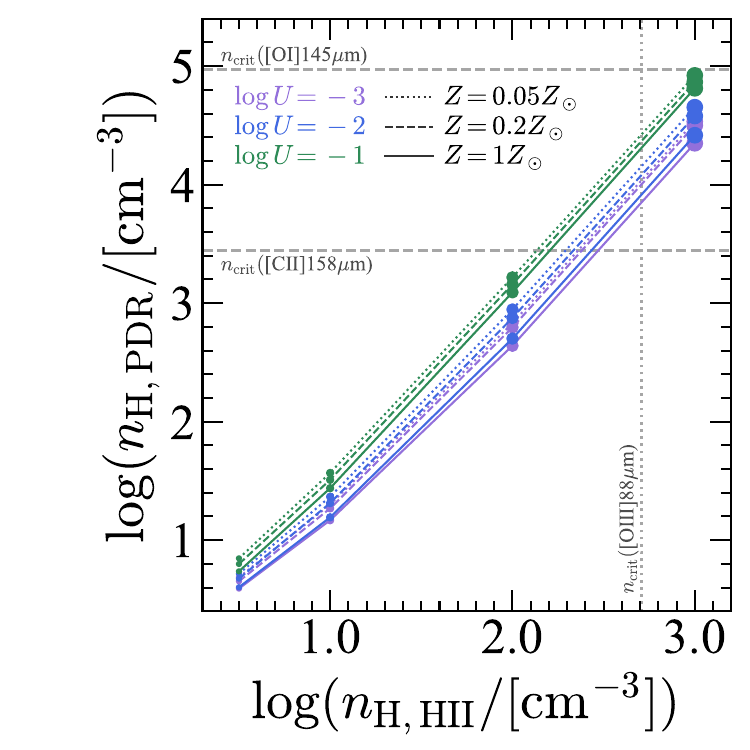}%
\includegraphics[height=0.2657\textwidth, bb=23 5.5 353 353,clip]{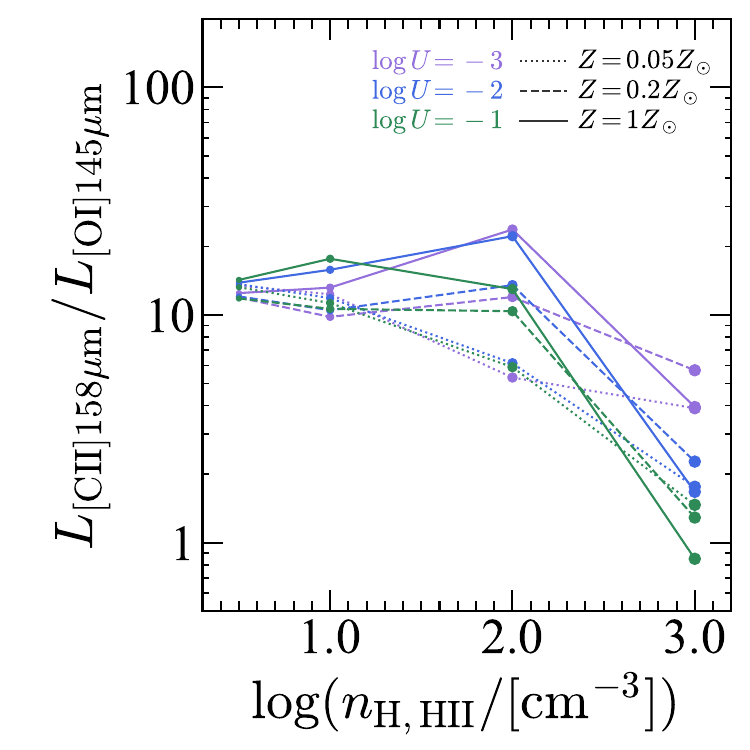}%
\includegraphics[height=0.2657\textwidth, bb=11 5.5 353 353,clip]{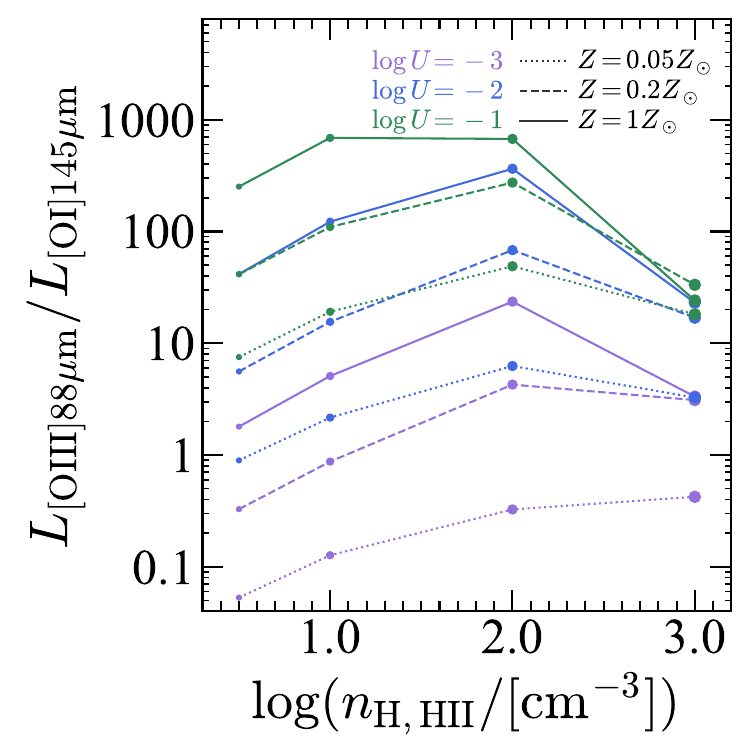}%
\includegraphics[height=0.2657\textwidth, bb=29 5.5 353 353,clip]{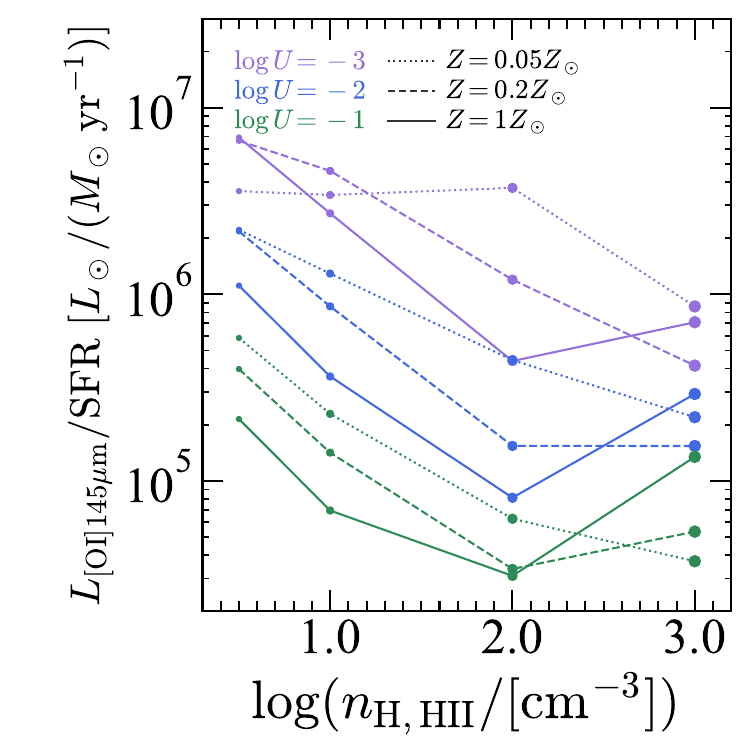}
\caption{
Predictions of the {\sc cloudy} models (Section \ref{ss_cloudy}) as a function of the hydrogen density of the ionized gas, $n_\m{H,HII}$, which is equal to the electron density.
From left to right, we show the hydrogen density of the PDR, $L_\m{[CII]158\mu m}/L_\m{[OI]145\mu m}$, $L_\m{[OIII]88\mu m}/L_\m{[OI]145\mu m}$, and $L_\m{[OI]145\mu m}/\m{SFR}$.
The purple, blue, and green lines are the models with $\m{log}U_\m{ion}=-3$, $-2$, and $-1$, and the dotted, dashed, and solid lines are those with $Z=0.05$, $0.2$, and $1Z_\odot$, respectively, where the circles become larger with increasing $n_\m{H,HII}$.
In the leftmost panel, the horizontal dashed lines and the vertical dotted line indicate the critical densities of \Cii158$\mu$m, \Oi145$\mu$m, and \Oiii88$\mu$m.
The $L_\m{[CII]}/L_\m{[OI]145}$ ratio decreases when the PDR density exceeds the critical density of the \Cii158\mum line.
}
\label{fig_OI_cloudy}
\end{figure*}

Figure \ref{fig_OI_cloudy} presents the model predictions as a function of $n_\m{H,HII}$.
Because the cloud is in pressure equilibrium, the PDR density $n_\m{H,PDR}$ increases with $n_\m{H,HII}$, from $n_\m{H,PDR}\sim10^{0.6-0.9}\ \m{cm^{-3}}$ at $n_\m{H,HII}=10^{0.5}\ \m{cm^{-3}}$ to $\sim10^{4.4-4.9}\ \m{cm^{-3}}$ at $n_\m{H,HII}=10^{3}\ \m{cm^{-3}}$ (leftmost panel).
It exceeds the critical density of the \Cii158\mum line, $2.8\times10^3\ \m{cm^{-3}}$, at $n_\m{H,HII}$ between $10^{2}$ and $10^{3}\ \m{cm^{-3}}$, while it remains below that of the \Oi145\mum line, $9.4\times10^4\ \m{cm^{-3}}$, over the grid (Table \ref{tab_ncrit}).
As a result, the $L_\m{[CII]}/L_\m{[OI]145}$ ratio is almost constant at $\sim10-20$ at $n_\m{H,HII}\lesssim10\ \m{cm^{-3}}$, nearly independent of $U_\m{ion}$ and $Z$, and decreases to $\sim1-6$ at $n_\m{H,HII}=10^{3}\ \m{cm^{-3}}$, where the \Cii158\mum line is collisionally de-excited in the PDR (second panel).
The $L_\m{[OIII]}/L_\m{[OI]145}$ ratio increases with $U_\m{ion}$ by $\sim1-3$ dex per dex, more steeply at lower $U_\m{ion}$, and with $Z$, and increases with the density up to $n_\m{H,HII}=10^{2}\ \m{cm^{-3}}$ before decreasing at the higher density, where the \Oiii88\mum line is collisionally de-excited (third panel).
The $L_\m{[OI]145}/\m{SFR}$ ratio decreases with increasing $U_\m{ion}$ and with increasing $n_\m{H,HII}$ up to $10^{2}\ \m{cm^{-3}}$, and varies by up to $\sim1$ dex with $Z$ (rightmost panel).

\subsubsection{PDR Modeling}\label{ss_pdrt}

Here we constrain the density of the PDR directly for the two galaxies with the \Oi145\mum detections with the PDR Toolbox \citep{2006ApJ...644..283K,2023AJ....165...25P}, using the \texttt{wk2020} models that predict the line and continuum intensities as a function of the hydrogen density, $n_\m{H,PDR}$, and the far-UV radiation field at the photon energies of $6-13.6$ eV, $G_0$, in units of the Habing field ($1.6\times10^{-3}\ \m{erg\ s^{-1}\ cm^{-2}}$).
We use the \Oi145\mum, \Cii158\mum, and far-infrared continuum measurements of J091436$+$044231 and J135348$-$001026, which are listed in Tables \ref{tab_sample2} and \ref{tab_ohers}, and the CO(3--2) and CO(6--5) lines detected in J135348$-$001026.
J100634$+$030005 is not modeled because \Oi145\mum is not detected.

\begin{figure*}
\centering
\begin{minipage}{0.48\hsize}
\begin{center}
\includegraphics[width=0.9\hsize, bb=7 7 343 352,clip]{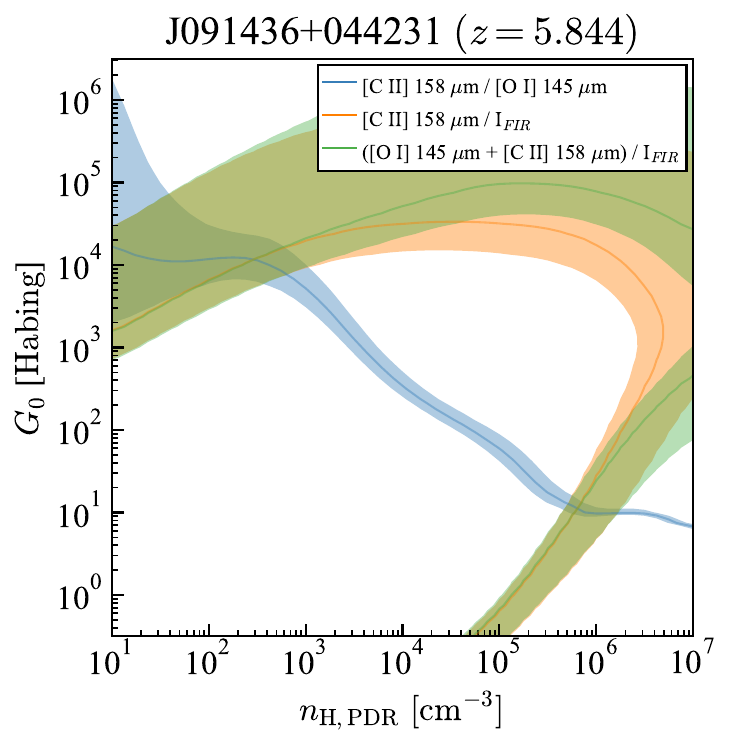}
\end{center}
\end{minipage}
\begin{minipage}{0.48\hsize}
\begin{center}
\includegraphics[width=0.9\hsize, bb=7 7 343 352,clip]{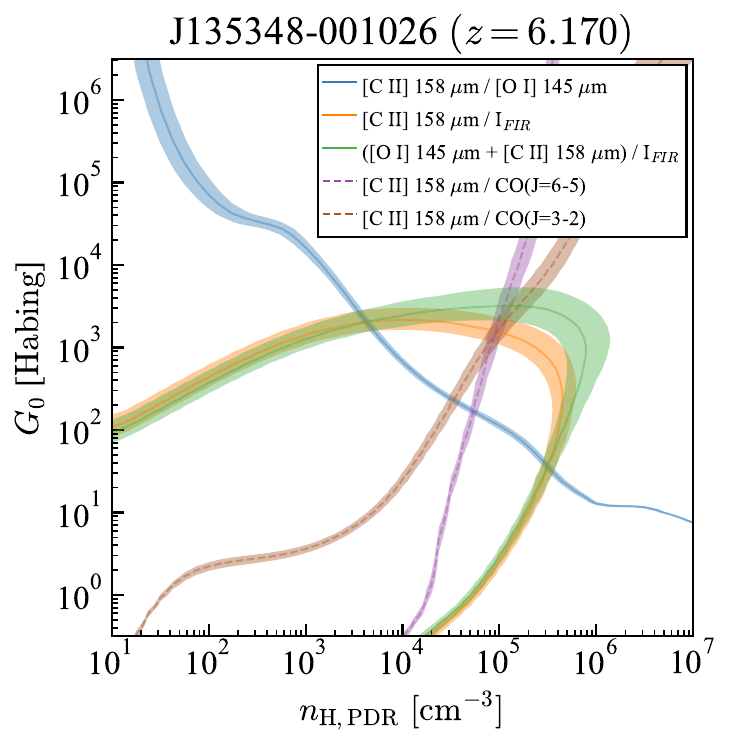}
\end{center}
\end{minipage}
\caption{
Constraints on the hydrogen density, $n_\m{H,PDR}$, and the far-UV radiation field, $G_0$, of the PDR in J091436$+$044231 (left) and J135348$-$001026 (right), obtained with the PDR Toolbox \citep{2006ApJ...644..283K,2023AJ....165...25P}.
Each curve shows the parameters that reproduce the observed line or continuum ratio indicated in the legend, and the shaded region denotes its $1\sigma$ uncertainty.
The dashed curves in the right panel are the ratios including the CO(3--2) and CO(6--5) lines.
With the \Oi145\mum and \Cii158\mum lines and the far-infrared continuum, two solutions are equally allowed, $(n_\m{H,PDR},G_0)\sim(3.2\times10^{2},1.0\times10^{4})$ and $\sim(7.5\times10^{5},1.0\times10^{1})$ for J091436$+$044231, and $\sim(4.3\times10^{3},2.0\times10^{3})$ and $\sim(3.1\times10^{5},3.6\times10^{1})$ for J135348$-$001026.
With the \Oi145\mum, \Cii158\mum, and CO lines, J135348$-$001026 has a single solution of $\sim(4.6\times10^{4},2.0\times10^{2})$.
}
\label{fig_pdr}
\end{figure*}

Figure \ref{fig_pdr} presents the results.
For J091436$+$044231, the three constraints are equally well reproduced by two solutions, a low-density solution with a strong radiation field, $(n_\m{H,PDR},G_0)\sim(3.2\times10^{2}\ \m{cm^{-3}},1.0\times10^{4})$, and a high-density solution with a weak radiation field, $\sim(7.5\times10^{5}\ \m{cm^{-3}},1.0\times10^{1})$.
Such two solutions are also seen in the PDR modeling of star-forming galaxies at $z\sim7$ by \citet{2026ApJ..1004..194F}.

For J135348$-$001026, the \Oi145\mum and \Cii158\mum lines, the far-infrared continuum, and the two CO lines corrected for the effect of the CMB (Section \ref{ss_co}) are not reproduced simultaneously by a single PDR component, with a minimum $\chi^2$ of $109$ for two degrees of freedom.
The two CO transitions are offset from the other constraints in the same direction, so this is not driven by a single discrepant measurement.
We thus consider the two cases in which either the CO lines or the far-infrared continuum is excluded from the fit.
If the CO lines are excluded, the remaining constraints are reproduced by two solutions as in J091436$+$044231, $(n_\m{H,PDR},G_0)\sim(4.3\times10^{3}\ \m{cm^{-3}},2.0\times10^{3})$ and $\sim(3.1\times10^{5}\ \m{cm^{-3}},3.6\times10^{1})$.
The CO lines are excluded if they trace a denser and more shielded phase than the \Cii158\mum- and \Oi145\mum-emitting gas.
Indeed, the low-density solution predicts the CO(3--2) and CO(6--5) luminosities of only $\sim15\%$ and $\sim0.4\%$ of the observed ones, respectively. %
If the far-infrared continuum is excluded instead, the four lines give a single solution between the two solutions above, $(n_\m{H,PDR},G_0)\sim(4.6\times10^{4}\ \m{cm^{-3}},2.0\times10^{2})$.
The far-infrared continuum is excluded if a large fraction of it arises from the dust outside the PDRs, such as the dust in the \Hii\ regions.
In this solution, the PDR produces only $\sim25\%$ of the observed far-infrared luminosity.
We cannot determine which case is appropriate with the current data.
In either case, the PDR density of J135348$-$001026 is high, $n_\m{H,PDR}\gtrsim10^{3.5}\ \m{cm^{-3}}$.

\subsubsection{Origin of the Redshift Evolution of the \Oiii/\Cii Ratio}\label{ss_evol}

We first examine why the ratio is higher at high redshift than at $z\sim0$ at a fixed SFR (Figure \ref{fig_OIIICII_SFR}).
Recent JWST observations have measured the gas-phase metallicities and ionization parameters of high-redshift galaxies \citep[e.g.,][]{2024AA...684A..75C,2026OJAp....971548C}, which allows us to test quantitatively whether their evolution explains the high ratios.
We follow the chain from the SFR to the stellar mass and then to the nebular parameters: $M_*$ is obtained by inverting the star-forming main sequence of \citet{2024ApJ...977..133C} for $5<z\leq6$, the metallicity from the mass--metallicity relations of \citet{2024AA...684A..75C} at high redshift and of \citet{2020MNRAS.491..944C} in the local Universe, and $U_\m{ion}$ from the redshift- and mass-dependent relation of \citet{2026OJAp....971548C}.
The gas density is fixed to $\m{log}(n_\m{H,HII}/\m{cm^{-3}})=2$, the typical value for FIR-line emitting gas \citep{2025ApJ...993..204H}.
Because the {\sc cloudy} grid scales carbon and oxygen together, the C/O abundance ratio enters as a separate term.
We adopt the C/O--O/H relation of \citet{2017MNRAS.466.4403N} assuming no redshift evolution \citep[e.g.,][]{2026arXiv260715515U}, and measure the responses of the lines to the carbon abundance from a set of {\sc cloudy} models in which only the carbon abundance is varied at a fixed oxygen abundance, i.e., C/O is varied at a fixed O/H, obtaining $\m{dlog}L_\m{[CII]}/\m{dlog(C/O)}=0.26-0.35$ and $\m{dlog}L_\m{[OI]145}/\m{dlog(C/O)}=-0.10$ to $-0.04$.
The contribution of C/O to each line is then obtained by multiplying these responses by the change of C/O expected from the C/O--O/H relation.
Because of the weak response of the \Cii158\mum line, the contribution of C/O to the $L_\m{[OIII]}/L_\m{[CII]}$ ratio is limited to $\sim+0.3$ dex even if C/O is as low as $1/8$ of the solar value as assumed in \citet{2022MNRAS.510.5603K}.
The response of the \Cii158\mum line is strongly sublinear because the line is a major coolant of the PDR, so that a reduction of the carbon abundance raises the gas temperature and compensates for most of the decrease of the emissivity, while the \Oiii88\mum line is unaffected.

\begin{deluxetable*}{llccccccccc}
\tablecaption{Quantitative Decomposition of the Redshift Evolution of the Line Ratios}
\label{tab_decomp}
\tabletypesize{\footnotesize}
\setlength{\tabcolsep}{4pt}
\tablehead{\colhead{} & \colhead{} & \multicolumn{4}{c}{Parameters ($z\sim0\rightarrow z\sim6$)} & \multicolumn{3}{c}{Contribution (dex)} & \colhead{Model} & \colhead{Observed}\\
\colhead{Sample} & \colhead{Ratio} & \colhead{$\m{log}M_*$} & \colhead{$12+\m{log(O/H)}$} & \colhead{$\m{log}U_\m{ion}$} & \colhead{$\Delta\m{log(C/O)}$} & \colhead{$U_\m{ion}$} & \colhead{$Z$} & \colhead{C/O} & \colhead{(dex)} & \colhead{(dex)}}
\startdata
High SFR & \Oiii/\Cii & $10.7\rightarrow10.4$ & $8.78\rightarrow8.29$ & $-3.37\rightarrow-2.50$ & $-0.26$ & $+1.38$ & $-0.02$ & $+0.10$ & $+1.46$ & $+1.22_{-0.17}^{+0.33}$\\
Low SFR & \Oiii/\Cii & $7.8\rightarrow8.4$ & $8.16\rightarrow7.95$ & $-2.54\rightarrow-1.94$ & $-0.06$ & $+0.61$ & $-0.23$ & $+0.02$ & $+0.40$ & $+0.49_{-0.43}^{+0.48}$\\
\Oi145\mum$^\dagger$ & \Oiii/\Cii & $10.7\rightarrow10.7$ & $8.78\rightarrow8.34$ & $-3.37\rightarrow-2.95$ & $-0.24$ & $+0.79$ & $+0.01$ & $+0.09$ & $+0.89$ & $+0.89_{-0.27}^{+0.17}$\\
 & \Oiii/\Oi &  &  &  &  & $+0.85$ & $-0.19$ & $-0.03$ & $+0.63$ & $+0.52_{-0.34}^{+0.29}$\\
 & \Cii/\Oi &  &  &  &  & $+0.06$ & $-0.20$ & $-0.12$ & $-0.26$ & $-0.28_{-0.31}^{+0.19}$\\
\enddata
\tablecomments{The high-SFR and low-SFR samples are the galaxies at $\m{log(SFR}/M_\odot\ \m{yr^{-1}})=1.0-2.5$ and $-0.5-1.0$, respectively, and the \Oi145\mum sample is the galaxies with the \Oi145\mum observations at $\m{SFR}\sim10-300\ M_\odot\ \m{yr^{-1}}$.
The stellar masses in units of $M_\odot$, metallicities, and ionization parameters are obtained from the SFR based on the main sequence of \citet{2024ApJ...977..133C}, the mass--metallicity relations of \citet{2024AA...684A..75C} and \citet{2020MNRAS.491..944C}, and the relation of \citet{2026OJAp....971548C}, respectively, and the change of C/O follows the C/O--O/H relation of \citet{2017MNRAS.466.4403N} (Section \ref{ss_evol}).
The model offset is the sum of the three contributions, and the observed offset is the difference of the median ratios between the galaxies at $z>4$ and $z\sim0$ with the $95\%$ confidence interval.\\
$^\dagger$ For this sample, the ionization parameter at $z\sim6$ is determined so that the model reproduces the observed offset of $L_\m{[OIII]}/L_\m{[CII]}$, because this sample is small and not representative of the whole sample (see text).}
\end{deluxetable*}

\begin{figure}
\centering
\begin{minipage}{0.99\hsize}
\includegraphics[width=0.99\hsize, bb=9 5 429 358,clip]{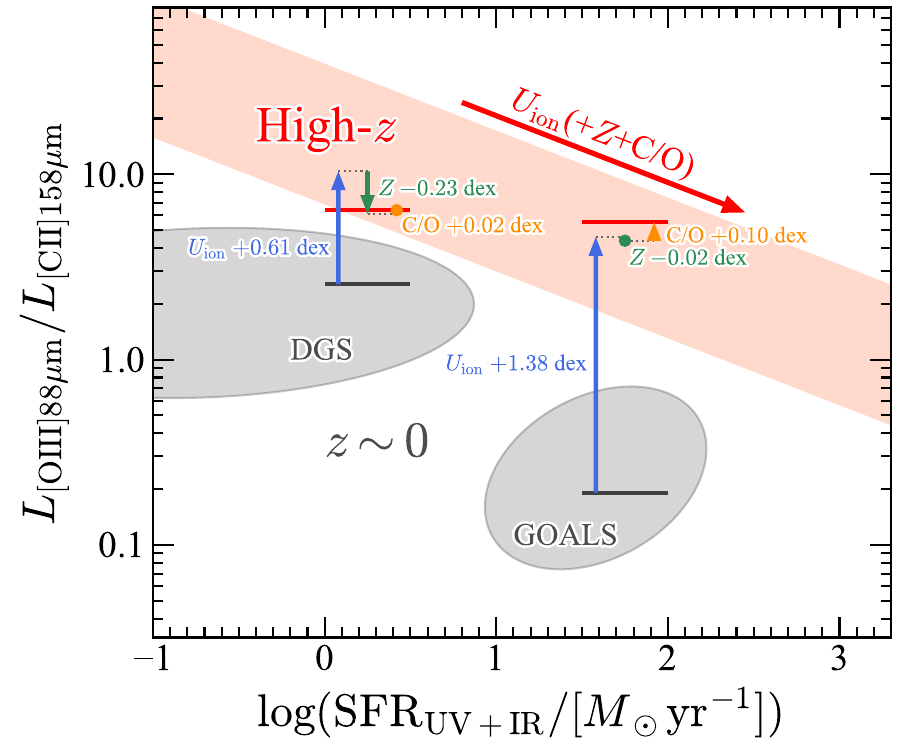}
\end{minipage}
\caption{
Schematic view of the quantitative decomposition of the $L_\m{[OIII]}/L_\m{[CII]}$ ratios.
The red shaded region is the best-fit relation of the high-redshift galaxies with the $1\sigma$ scatter (Equation \ref{eq_oiiicii_sfr}), and the gray ellipses show the distributions of the local galaxies in the Dwarf Galaxy Survey and GOALS, each enclosing $68\%$ of the sample.
In the low-SFR ($\m{log(SFR}/M_\odot\ \m{yr^{-1}})=-0.5-1.0$) and high-SFR ($1.0-2.5$) bins, the arrows start from the median ratios of the local galaxies (black horizontal lines) and show the contributions of $U_\m{ion}$ (blue), $Z$ (green), and C/O (orange) to the evolution to $z\sim6$ (Section \ref{ss_evol}), reaching the model predictions (red horizontal lines), where the contributions smaller than $0.05$ dex are shown with the circles, and the numbers indicate the contributions of the parameters to the ratio in dex (see Section \ref{ss_evol} and Table \ref{tab_decomp}).
The red arrow indicates the anti-correlation between the ratio and the SFR, which is reproduced by the SFR dependences of $U_\m{ion}$, $Z$, and C/O (Section \ref{ss_anti}).
The change of the ionization parameter can explain both the redshift evolution and the anti-correlation.
}
\label{fig_decomp}
\end{figure}

We split the sample into two SFR bins and compare each with the local sample that occupies the same range of SFR, GOALS \citep{2017ApJ...846...32D} for $\m{log(SFR}/M_\odot\ \m{yr^{-1}})=1.0-2.5$ and the Dwarf Galaxy Survey \citep{2013PASP..125..600M,2015AA...578A..53C} for $-0.5-1.0$.
We estimate the uncertainties of the observed offsets with a Monte Carlo simulation, in which both samples are bootstrap-resampled and the individual ratios are perturbed within their uncertainties.
In the high-SFR bin, the median $\m{log}(L_\m{[OIII]}/L_\m{[CII]})$ is $+0.50$ for the high-redshift galaxies and $-0.72$ for GOALS, giving an offset of $+1.22$ dex ($+1.05$ to $+1.55$ dex at the $95\%$ confidence level).
The inferred stellar masses are $\m{log}(M_*/M_\odot)=10.4$ at $z\sim6$ and $10.7$ at $z\sim0$, corresponding to $12+\m{log(O/H)}=8.29$ and $8.78$ and to $\m{log}U_\m{ion}=-2.50$ and $-3.37$.
In the {\sc cloudy} models, these changes produce $+1.38$ dex from the ionization parameter and $-0.02$ dex from the metallicity, and the accompanying decrease of C/O by $0.26$ dex adds $+0.10$ dex, giving $+1.46$ dex in total, which is consistent with the observed offset of $+1.22$ dex (Figure \ref{fig_decomp} and Table \ref{tab_decomp}).

In the low-SFR bin, the observed offset is $+0.49$ dex ($+0.06$ to $+0.97$ dex) when the lower limits are taken at their face values, and the inferred parameters are $\m{log}(M_*/M_\odot)=8.4$ and $7.8$, $12+\m{log(O/H)}=7.95$ and $8.16$, and $\m{log}U_\m{ion}=-1.94$ and $-2.54$ for the high-redshift galaxies and those in the Dwarf Galaxy Survey, respectively.
The corresponding contributions are $+0.61$, $-0.23$, and $+0.02$ dex from the ionization parameter, the metallicity, and C/O, i.e., $+0.40$ dex in total, again consistent with the observed offset of $+0.49$ dex (Figure \ref{fig_decomp} and Table \ref{tab_decomp}).
The ionization parameter and the density adopted for the galaxies in the Dwarf Galaxy Survey are consistent with the median values obtained from the detailed modeling of the individual galaxies, $\m{log}U_\m{ion}=-2.4$ and $n_\m{H}=10^{2.0}\ \m{cm^{-3}}$ \citep{2019AA...626A..23C}.
The evolution of the ratio at a fixed SFR is therefore explained mainly by the higher ionization parameter at high redshift, with minor contributions from the metallicity and C/O.
This is consistent with the results of the SERRA simulations, in which the $L_\m{[OIII]}/L_\m{[CII]}$ ratio most strongly correlates with the ionization parameter \citep[][see also \citealt{2022MNRAS.513.5621P}]{2025AA...704A..39K}.
We note, however, that three of the five high-redshift galaxies in the low-SFR bin have only lower limits on the ratio, so that the true offset may be larger; in that case an additional contribution, such as a higher gas density, a lower PDR covering fraction ($C_\m{PDR}$), or a more bursty star formation history, would be required.

This result reconciles the apparently different conclusions in the literature.
\citet{2026arXiv260826708M} compared the high-redshift galaxies with the high SFRs to the GOALS galaxies, and found that the high ratios are explained by the ionization parameters $3-10$ times higher and the gas densities $2-3$ times higher than those of the local galaxies, which is consistent with our result that $U_\m{ion}$ is the dominant factor in the high-SFR bin.
In contrast, \citet{2025arXiv250916071A} argued that the nebular conditions are insufficient and that a bursty star formation history is required, comparing their galaxies at $z\sim7$ with those in the Dwarf Galaxy Survey, which is matched in metallicity but lies two orders of magnitude lower in the SFR.
Because the ratio anti-correlates with the SFR, such a comparison attributes part of the SFR dependence to the redshift evolution, which explains their different conclusion.
\citet{2025arXiv250712896P} argue that the difference of the ratios between the high-redshift and local galaxies at a given SFR is explained by the redshift evolution of the mass--metallicity relation and the star-forming main sequence, but our results suggest that an additional factor, such as the redshift evolution of $U_\m{ion}$, is required.

\begin{figure*}
\centering
\begin{minipage}{0.31\hsize}
\begin{center}
\includegraphics[width=0.99\hsize, bb= 21 8 392 350,clip]{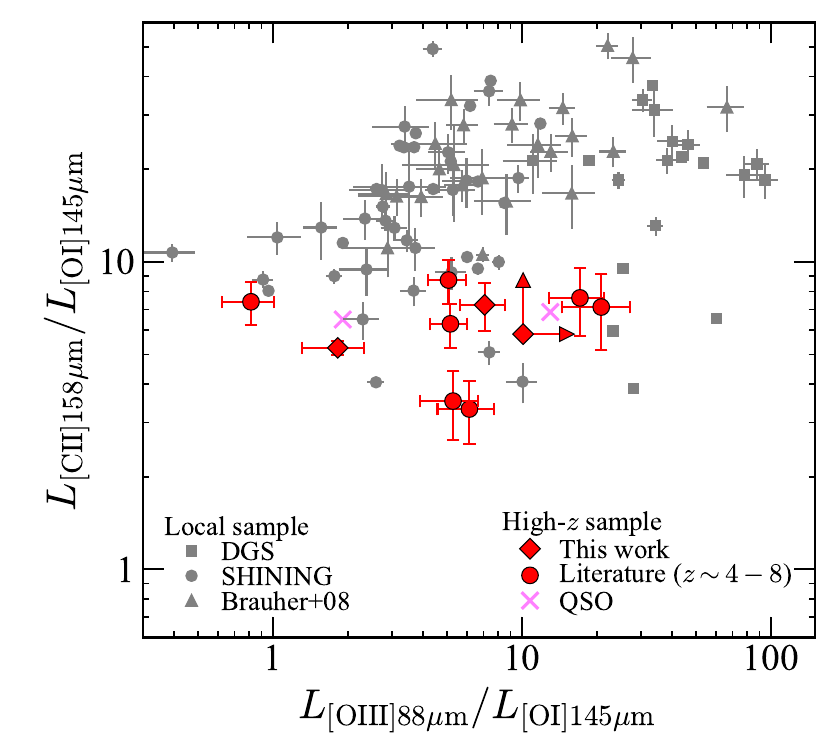}
\end{center}
\end{minipage}
\begin{minipage}{0.33\hsize}
\begin{center}
\includegraphics[width=0.99\hsize, bb= 14 5 429 358,clip]{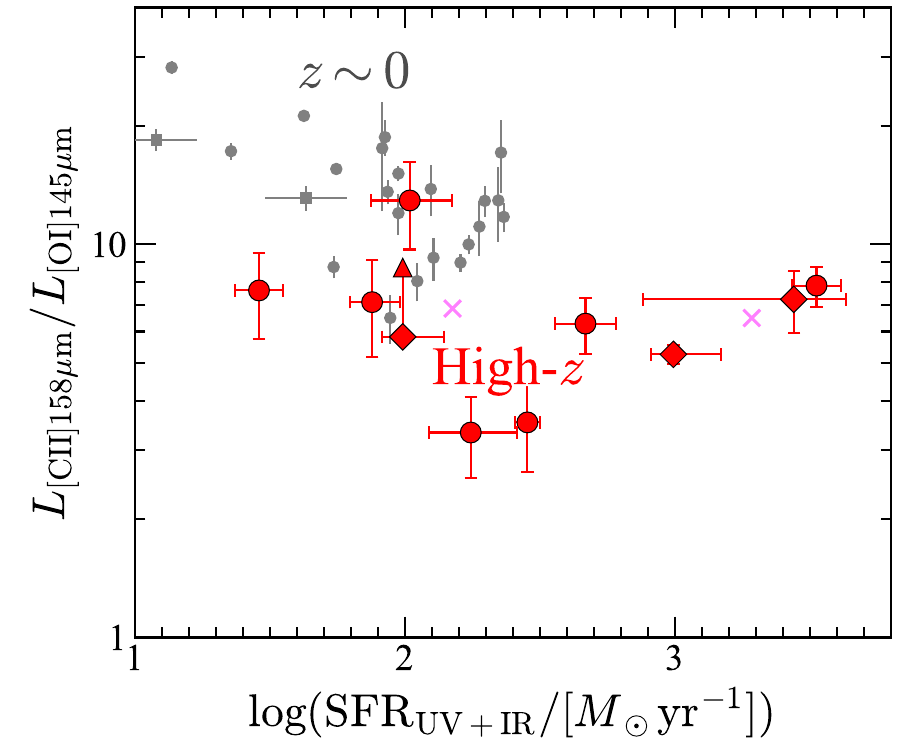}
\end{center}
\end{minipage}
\begin{minipage}{0.33\hsize}
\begin{center}
\includegraphics[width=0.99\hsize, bb= 14 5 429 358,clip]{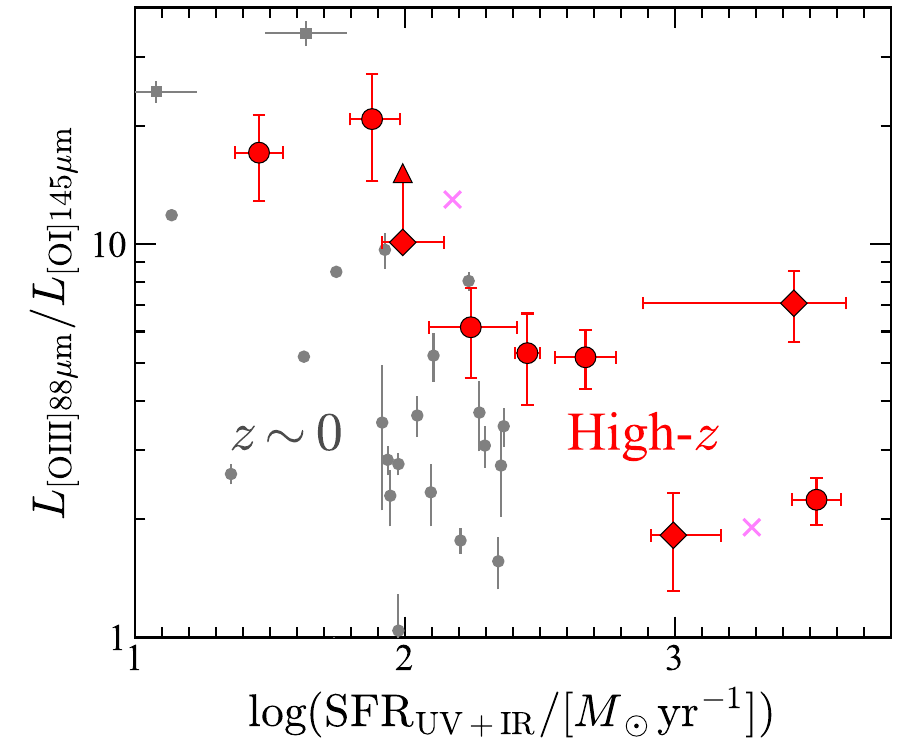}
\end{center}
\end{minipage}
\caption{
$L_\m{[CII]158\mu m}/L_\m{[OI]145\mu m}$ and $L_\m{[OIII]88\mu m}/L_\m{[OI]145\mu m}$ ratios.
The left panel shows $L_\m{[CII]158\mu m}/L_\m{[OI]145\mu m}$ ratios as a function of the $L_\m{[OIII]88\mu m}/L_\m{[OI]145\mu m}$ ratios.
The red diamonds are our SERENADE galaxies, and the red circles are the $z\sim4-8$ galaxies in the literature \citep{2026ApJ..1004..194F,2023MNRAS.521.2526K,2024MNRAS.527.6867A,2025arXiv250916071A,2019AA...631A.167D,2023ApJ...949...87L}.
The magenta crosses are the quasar host galaxies at $z\sim6-8$\citep{2013ApJ...773...44W,2019PASJ...71..109H,2020ApJ...900..131L,2019ApJ...881...63N}, and the arrows denote the $3\sigma$ limits.
The gray squares, circles, and triangles are the local galaxies of the Dwarf Galaxy Survey \citep{2013PASP..125..600M,2015AA...578A..53C}, SHINING \citep{2018ApJ...861...94H}, and \citet{2008ApJS..178..280B}, respectively.
The middle and right panels show $L_\m{[CII]158\mu m}/L_\m{[OI]145\mu m}$ and $L_\m{[OIII]88\mu m}/L_\m{[OI]145\mu m}$ ratios as a function of $\m{SFR_{UV+IR}}$, respectively.
While the $L_\m{[CII]}/L_\m{[OI]145}$ ratios are almost constant over two orders of magnitude in SFR, the $L_\m{[OIII]}/L_\m{[OI]145}$ ratios decrease with increasing SFR, suggesting that the anti-correlation between $L_\m{[OIII]}/L_\m{[CII]}$ and SFR (Figure \ref{fig_OIIICII_SFR}) is not primarily driven by the change in the neutral gas density or the C/O ratio.
}
\label{fig_OI}
\end{figure*}

We then examine whether this $U_\m{ion}$-driven picture is consistent with the \Oi145\mum observations, which are free from the self-absorption that affects the \Oi63\mum line used in \citet{2026arXiv260826708M}.
As shown in the middle and right panels of Figure \ref{fig_OI}, at $\m{SFR}\sim10-300\ M_\odot\ \m{yr^{-1}}$ where the high-redshift and local samples overlap, the high-redshift galaxies have the median $L_\m{[CII]}/L_\m{[OI]145}$ ratio of $6.9$, $0.28$ dex lower than the median of local galaxies, $13.1$ ($-0.59$ to $-0.09$ dex at the $95\%$ confidence level), and the median $L_\m{[OIII]}/L_\m{[OI]145}$ ratio of $11.5$, $0.52$ dex higher than the median of local galaxies, $3.4$ ($+0.18$ to $+0.81$ dex).
Accordingly, the high-redshift galaxies are located at the lower right of the SHINING galaxies with similar SFRs in the $L_\m{[CII]}/L_\m{[OI]145}$--$L_\m{[OIII]}/L_\m{[OI]145}$ plane (left panel).
The high-redshift \Oi145\mum sample is, however, still small and not representative of the whole sample: its median SFR is $\sim100\ M_\odot\ \m{yr^{-1}}$, and its median $L_\m{[OIII]}/L_\m{[CII]}$ ratio of $1.9$ is lower than that of all the high-redshift galaxies in the same SFR range, $3.2$, in Figure \ref{fig_OIIICII_SFR}.
We thus cannot directly apply the scaling relations above to this sample, which predict an increase of $U_\m{ion}$ by $0.78$ dex at $\m{SFR}=100\ M_\odot\ \m{yr^{-1}}$.
Instead, we find that an increase of $U_\m{ion}$ by $0.42$ dex, together with the metallicity and C/O expected at this SFR, reproduces the observed $L_\m{[OIII]}/L_\m{[CII]}$ offset of this sample from the local galaxies, $+0.89$ dex.
With these parameters, the models predict a decrease of $L_\m{[CII]}/L_\m{[OI]145}$ by $0.26$ dex, mainly due to the lower metallicity and C/O, and an increase of $L_\m{[OIII]}/L_\m{[OI]145}$ by $0.63$ dex, both in agreement with the observed $-0.28$ and $+0.52$ dex within the uncertainties.
The contributions of $U_\m{ion}$, metallicity, and C/O are $+0.85$, $-0.19$, and $-0.03$ dex for $L_\m{[OIII]}/L_\m{[OI]145}$, and $+0.06$, $-0.20$, and $-0.12$ dex for $L_\m{[CII]}/L_\m{[OI]145}$, respectively (Table \ref{tab_decomp}), and thus the \Oi145\mum observations are consistent with the $U_\m{ion}$-driven evolution without a change of the gas density, although a lower $C_\m{PDR}$ at high redshift is also allowed because it does not change the $L_\m{[CII]}/L_\m{[OI]145}$ ratio.

\subsubsection{Origin of the Anti-Correlation between the \Oiii/\Cii Ratio and the SFR}\label{ss_anti}

We now turn to the anti-correlation between the $L_\m{[OIII]}/L_\m{[CII]}$ ratio and the SFR, whose slope is $-0.36\pm0.09$ (Equation \ref{eq_oiiicii_sfr}). %
Given that the redshift evolution of the ratio is driven mainly by $U_\m{ion}$ with minor contributions from $Z$ and C/O (Section \ref{ss_evol}), we test whether the same chain reproduces the anti-correlation.
Along the main sequence of \citet{2024ApJ...977..133C}, $\m{dlog}M_*/\m{dlog SFR}=1.33$, which gives $\m{dlog}U_\m{ion}/\m{dlog SFR}=-0.37$ and $\m{d}(12+\m{log(O/H)})/\m{dlog SFR}=+0.23$ based on the relations of \citet{2026OJAp....971548C} and \citet{2024AA...684A..75C}.
Because the line ratio depends non-linearly on $U_\m{ion}$, we evaluate the models at the SFRs of the individual high-redshift galaxies with the density fixed at $\m{log}(n_\m{H,HII}/\m{cm^{-3}})=2$, and fit a linear function in the same manner as for the observations.
The predicted slope is $-0.31$, consisting of $-0.43$ from $U_\m{ion}$, $+0.15$ from the metallicity, and $-0.03$ from C/O, where the contributions are evaluated by adding the parameters sequentially, in agreement with the observed slope (Figure \ref{fig_decomp}).
The anti-correlation can thus be explained by the decrease of $U_\m{ion}$ with increasing SFR, i.e., with increasing stellar mass, which is partly compensated by the increase of the metallicity, while C/O plays only a minor role.
The decrease of $U_\m{ion}$ with increasing SFR surface density is also predicted by the analytic model of \citet{2019MNRAS.489....1F}.
We note that this prediction relies on the extrapolations of the scaling relations at $\m{SFR}\gtrsim70\ M_\odot\ \m{yr^{-1}}$, corresponding to $M_*\gtrsim10^{10.5}\ M_\odot$.

The \Oi145\mum observations provide an independent test.
As shown in the middle and right panels of Figure \ref{fig_OI}, the $L_\m{[CII]}/L_\m{[OI]145}$ ratios of the high-redshift galaxies, including the SMGs and quasar host galaxies, do not significantly change with the SFR over $\m{SFR}\sim30-3000\ M_\odot\ \m{yr^{-1}}$, with a slope of $-0.02\pm0.08$ (Spearman $\rho=-0.11$, $p=0.75$).
In contrast, the $L_\m{[OIII]}/L_\m{[OI]145}$ ratios decrease with increasing SFR with a slope of $-0.45\pm0.12$, comparable to that of $L_\m{[OIII]}/L_\m{[CII]}$, at the $2.7\sigma$ significance level.
If the anti-correlation were caused by the C/O ratio, no trend would be expected in $L_\m{[OIII]}/L_\m{[OI]145}$, because the \Oiii88\mum and \Oi145\mum lines arise from the same element.
The gas density is also unlikely to be the origin.
In the models, $L_\m{[OIII]}/L_\m{[CII]}$ increases with the density at $n_\m{H,HII}\lesssim10^{2}\ \m{cm^{-3}}$.
To reproduce the observed slopes of $L_\m{[OIII]}/L_\m{[CII]}$ and $L_\m{[OIII]}/L_\m{[OI]145}$ with the density alone, we need the density to decrease with increasing SFR, from $n_\m{H,HII}\sim10^{2.5}\ \m{cm^{-3}}$ at $\m{SFR}=30\ M_\odot\ \m{yr^{-1}}$ to $\sim10^{1.1}\ \m{cm^{-3}}$ at $1000\ M_\odot\ \m{yr^{-1}}$.
This scenario contradicts the PDR modeling of J135348$-$001026 with $\m{SFR}\simeq1000\ M_\odot\ \m{yr^{-1}}$ (Figure \ref{fig_pdr}), suggesting $n_\m{H,PDR}\gtrsim10^{3.5}\ \m{cm^{-3}}$ regardless of the constraints used in the fit (Section \ref{ss_pdrt}), corresponding to $n_\m{H,HII}\gtrsim10^{2.5}\ \m{cm^{-3}}$ (Figure \ref{fig_OI_cloudy} left).
The PDR densities measured in the dusty starburst galaxies and quasars at $z>4$ with $\m{SFR}\gtrsim300\ M_\odot\ \m{yr^{-1}}$ are also high, $n_\m{H,PDR}\sim10^{4}-10^{5}\ \m{cm^{-3}}$ \citep[e.g.,][]{2013Natur.496..329R,2017MNRAS.466.2825B,2019AA...631A.167D,2020ApJ...889L..11R}, and there is no evidence that the density decreases toward the high SFR.
An increase of the PDR covering fraction with SFR, $C_\m{PDR}\propto\m{SFR}^{\sim0.4}$, would also reproduce both trends, because it changes the \Cii158\mum and \Oi145\mum luminosities by the same factor \citep{2020ApJ...896...93H}.
We cannot rule out this possibility with the current data, especially at low SFRs, where many galaxies have only lower limits on the ratio and an additional contribution may be required (Section \ref{ss_evol}).

\subsection{Flattening of the $L_\m{line}-\m{SFR}$ Relations and FIR Line Deficits at the Highest SFRs}\label{ss_flat}

\begin{figure*}
\centering
\begin{center}
\includegraphics[width=0.85\hsize]{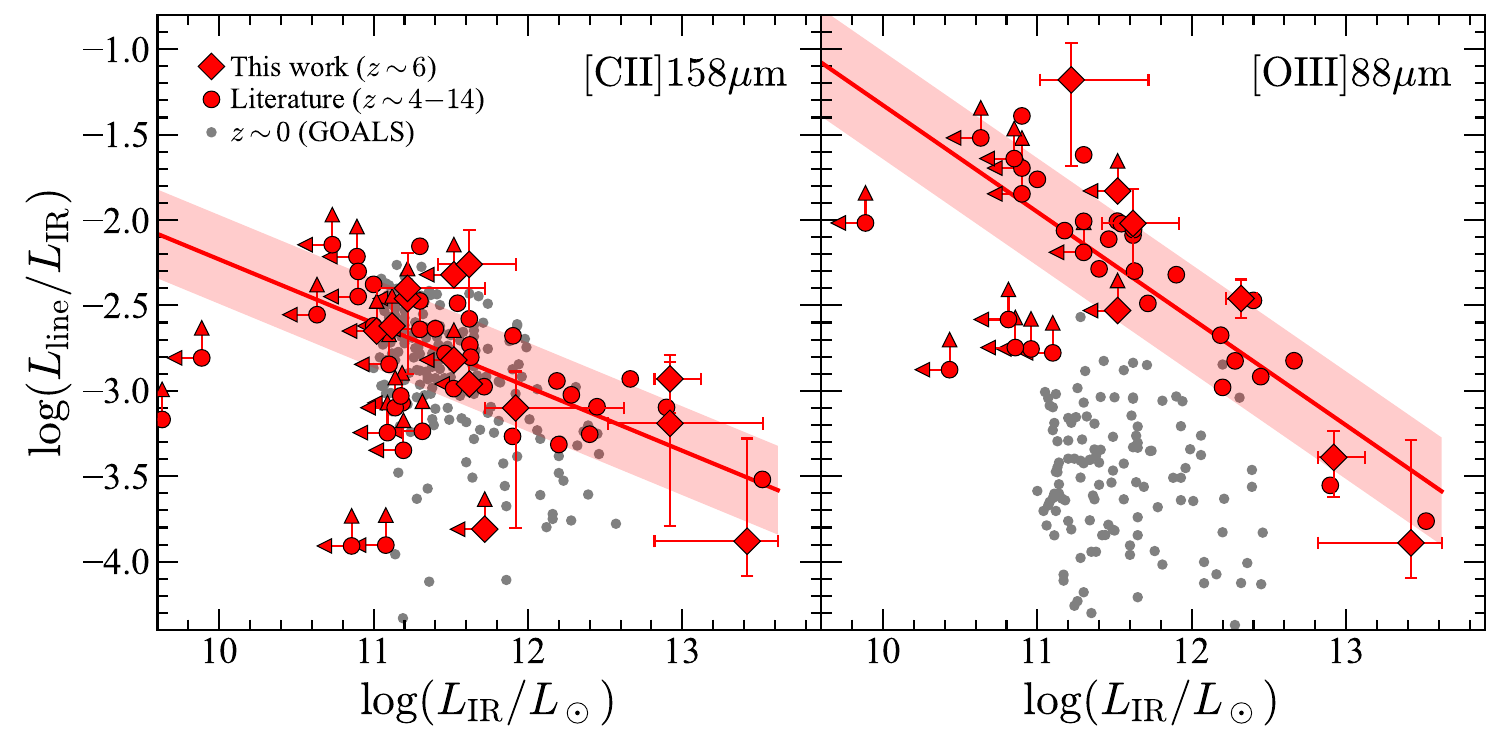}
\end{center}
\caption{
Ratios of \Cii158\mum (left) and \Oiii88\mum (right) to infrared luminosity as a function of infrared luminosity.
The red diamonds and circles indicate SERENADE galaxies and $z\sim4-14$ galaxies in the literature, respectively.
The red lines are the best-fit linear functions (Equations \ref{eq_Cii_lir} and \ref{eq_Oiii_lir}) with $1\sigma$ scatters (shaded regions).
The gray circles show the local luminous infrared galaxies in GOALS \citep{2017ApJ...846...32D,2017ApJS..229...25C}.
}
\label{fig_deficit_LIR}
\end{figure*}

The flattening of the $L_\m{[CII]}-\m{SFR}$ and $L_\m{[OIII]}-\m{SFR}$ relations at $\m{SFR_{UV+IR}}\gtrsim100\ M_\odot\ \m{yr^{-1}}$ (Section \ref{ss_lsfr}) corresponds to the FIR line deficits, i.e., the low line-to-infrared luminosity ratios, found in the local luminous and ultra-luminous infrared galaxies \citep[e.g.,][]{2003ApJ...594..758L,2011ApJ...728L...7G,2013ApJ...774...68D,2018ApJ...861...95H}, and in the dusty star-forming galaxies and quasars at high redshifts in \Cii158\mum \citep[e.g.,][]{2013ApJ...773...44W,2015MNRAS.449.2883G,2018ApJ...854...97D,2018MNRAS.478.1170C,2020ApJ...904..130V} and \Oiii88\mum \citep[][see also \citealt{2025arXiv250712896P}]{2019PASJ...71..109H,2019ApJ...881...63N}.
Indeed, the median $f_\m{obs}$ of the galaxies in Figure \ref{fig_L_SFR} increases from $0$ at $\m{SFR}<30\ M_\odot\ \m{yr^{-1}}$ to $0.45$, $0.81$, and $0.97$ at $\m{SFR}=30-100$, $100-300$, and $>300\ M_\odot\ \m{yr^{-1}}$, respectively, and the star formation is dominated by the obscured component where the relations flatten.

To examine this correspondence, we plot the line-to-infrared luminosity ratios of the high-redshift galaxies as a function of the infrared luminosity in Figure \ref{fig_deficit_LIR}.
Both ratios decrease with increasing infrared luminosity, with the slopes of $-0.37\pm0.05$ and $-0.62\pm0.04$,
\begin{align}\label{eq_Cii_lir}
&\m{log}(L_\m{[CII]}/L_\m{IR})\notag\\
&=-0.37\times\m{log}(L_\m{IR}/[10^{12}\ L_\odot])-2.98
\end{align}
with a scatter of $0.26$ dex, and
\begin{align}\label{eq_Oiii_lir}
&\m{log}(L_\m{[OIII]}/L_\m{IR})\notag\\
&=-0.62\times\m{log}(L_\m{IR}/[10^{12}\ L_\odot])-2.58
\end{align}
with a scatter of $0.32$ dex.
The best-fit relation is broadly consistent with \citet{2025arXiv250712896P}, who define the \Cii158\mum deficit as $L_\m{[CII]}/L_\m{IR}<10^{-3}$ and find it typically at $L_\m{IR}>3\times10^{12}\ L_\odot$ at high redshift.
Compared with the local luminous infrared galaxies at $L_\m{IR}=10^{11.0}-10^{12.6}\ L_\odot$, the $L_\m{[CII]}/L_\m{IR}$ ratios of the high-redshift galaxies are comparable, with a median offset of $+0.2$ dex, while the $L_\m{[OIII]}/L_\m{IR}$ ratios are higher by $1.4$ dex.
The unobscured star formation of the high-redshift galaxies, which contributes to the line luminosities but not to the infrared luminosity, raises both ratios by $0.2$ dex for the median $f_\m{obs}=0.64$, and explains the offset of \Cii158\mum.
The remaining excess of \Oiii88\mum, $\sim1.2$ dex, is comparable to the offset of the high-redshift galaxies from the local starburst galaxies in the $L_\m{[OIII]}-\m{SFR}$ relation (Section \ref{ss_lsfr}), i.e., the redshift evolution driven mainly by the higher ionization parameter (Section \ref{ss_evol}) \citep[see also][]{2025AARv..33....4D}.

\begin{figure*}
\centering
\begin{center}
\includegraphics[width=0.85\hsize]{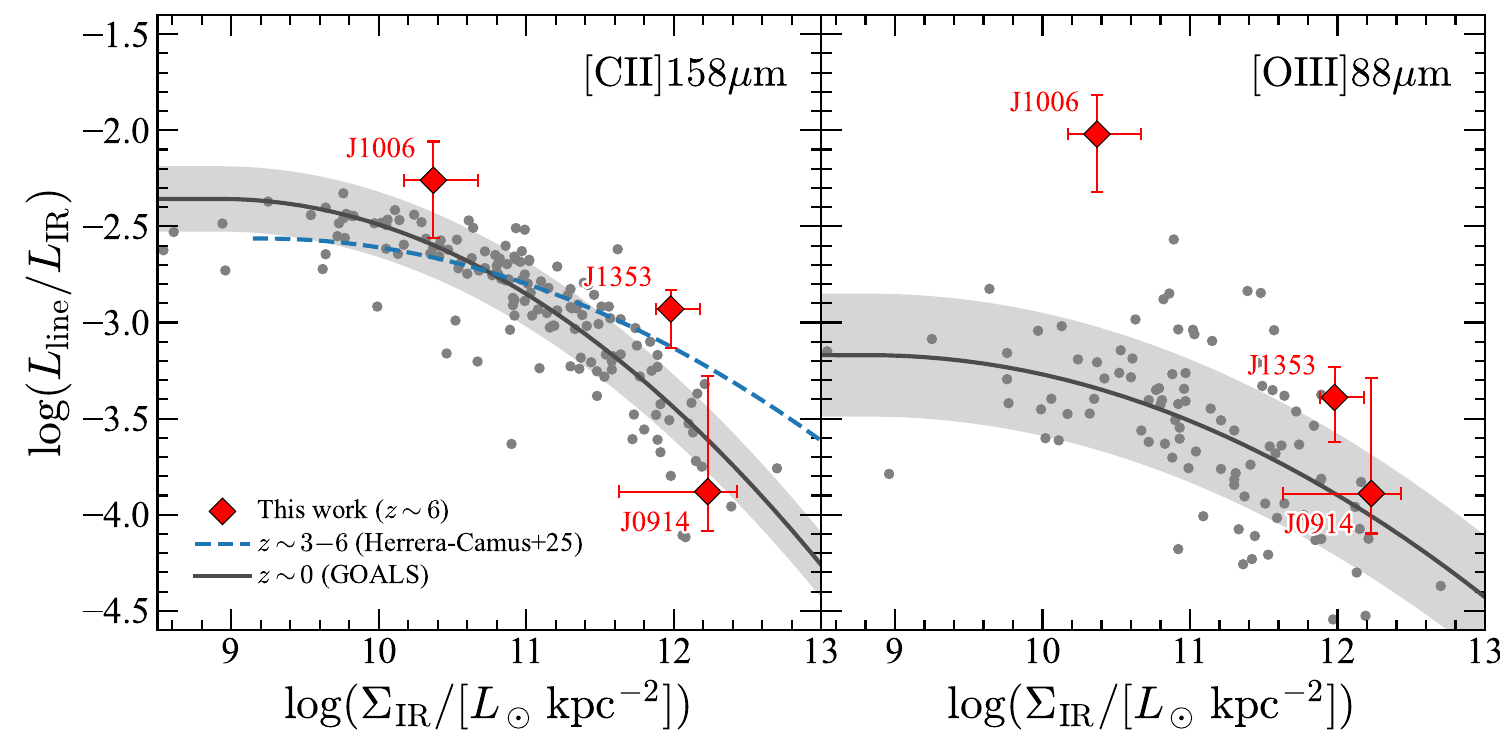}
\end{center}
\caption{
Ratios of \Cii158\mum (left) and \Oiii88\mum (right) to infrared luminosity as a function of infrared luminosity surface density.
The red diamonds are the three galaxies observed at high angular resolutions, J091436$+$044231, J100634$+$030005, and J135348$-$001026.
The gray circles are the local luminous infrared galaxies in GOALS \citep{2017ApJ...846...32D,2017ApJS..229...25C,2016AA...591A.136L}.
The gray curves with the shaded regions are the relations for these galaxies with $1\sigma$ dispersions \citep{2017ApJ...846...32D}.
The blue dashed curve in the left panel is the relation for star-forming galaxies at $z\sim3-6$ \citep{2025AA...699A..80H}, which is converted from FIR luminosity to infrared luminosity assuming $L_\m{IR}/L_\m{FIR}=1.4$.
}
\label{fig_deficit}
\end{figure*}

We further compare the ratios with the infrared luminosity surface density, $\Sigma_\m{IR}$, to which the deficits of the local galaxies are tightly related \citep[][see also \citealt{2025AARv..33....4D} for a review]{2017ApJ...846...32D}.
For the three galaxies observed at the high angular resolutions (Figure \ref{fig_snap_highR}), the two-dimensional Gaussian fitting to the dust continuum emission deconvolved with the synthesized beams gives effective radii of $R_\m{eff}=1.6$, $1.7$, and $1.2$ kpc, and $\Sigma_\m{IR}=(L_\m{IR}/2)/(\pi R_\m{eff}^2)=10^{12.2}$, $10^{10.4}$, and $10^{12.0}\ L_\odot\ \m{kpc^{-2}}$ for J091436$+$044231, J100634$+$030005, and J135348$-$001026, respectively.
The two galaxies with $\m{SFR}\gtrsim1000\ M_\odot\ \m{yr^{-1}}$ have $\Sigma_\m{IR}\sim10^{12}\ L_\odot\ \m{kpc^{-2}}$, and their ratios agree with the local relations at the same $\Sigma_\m{IR}$ within $-0.3$ to $+0.5$ dex (Figure \ref{fig_deficit}), indicating that the flattening is due to the line deficits associated with the compact and dusty star formation, as in the local galaxies.
The $L_\m{[CII]}/L_\m{IR}$ ratio of J135348$-$001026, $0.5$ dex above the local relation, is consistent with the relation for the star-forming galaxies at $z\sim3-6$ \citep{2025AA...699A..80H}.
J100634$+$030005, with the lower $\Sigma_\m{IR}$, shows the $L_\m{[OIII]}/L_\m{IR}$ ratio $1.3$ dex higher than the local relation, in line with the excess of \Oiii88\mum discussed above, while its $L_\m{[CII]}/L_\m{IR}$ ratio is consistent with the local relation within the uncertainty.

Various mechanisms have been proposed for the FIR line deficits, i.e., the decrease of the line-to-infrared luminosity ratios with increasing $L_\m{IR}$ and $\Sigma_\m{IR}$ (Figures \ref{fig_deficit_LIR} and \ref{fig_deficit}), which corresponds to the flattening of the $L_\m{line}-\m{SFR}$ relations.
Below we summarize why each mechanism reduces the ratios, and how it is constrained by our results.

\begin{enumerate}
\renewcommand{\labelenumi}{\alph{enumi})}

\item
\textit{Reduced photoelectric heating efficiency.}
When the far-UV radiation field is strong relative to the gas density, the dust grains are positively charged and eject photoelectrons less efficiently, which reduces the heating of the neutral gas and thus the luminosities of its cooling lines such as \Cii158\mum relative to the infrared luminosity \citep{2001ApJ...561..766M}.
This mechanism may contribute to the \Cii158\mum deficit, but does not explain the deficit of \Oiii88\mum, which arises from the ionized gas.

\item
\textit{Collisional de-excitation and thermal saturation.}
At densities above the critical density and temperatures above the upper-level energy, the line luminosity no longer increases with density and temperature \citep{2016MNRAS.463.2085M,2019ApJ...876..112R}.
A high density alone lowers the line luminosity at a given SFR but does not flatten the relation, and the flattening requires the density to increase with the SFR.
In our {\sc cloudy} models (Section \ref{ss_cloudy}), the line luminosity at a given SFR decreases by $0.5-0.8$ dex per one dex increase of the density above the critical density.
Because the \Oiii88\mum luminosity at $\m{SFR}\sim10^{3}\ M_\odot\ \m{yr^{-1}}$ is $0.8$ dex lower than the linear extrapolation from $\m{SFR}\sim10^{2}\ M_\odot\ \m{yr^{-1}}$ (Equation \ref{eq_Oiii_sfr}), the density needs to increase to $n_\m{e}\gtrsim10^{4}\ \m{cm^{-3}}$ at $\m{SFR}\sim10^{3}\ M_\odot\ \m{yr^{-1}}$, two orders of magnitude higher than those measured in the dusty starburst galaxies and quasars at $z>4$ \citep[$n_\m{e}\sim50-200\ \m{cm^{-3}}$;][]{2019AA...631A.167D,2019ApJ...881...63N,2020ApJ...900..131L,2023AA...673A.157D}.
For \Cii158\mum, this mechanism lowers the $L_\m{[CII]}/L_\m{[OI]145}$ ratio, because the critical density and the upper-level energy of \Oi145\mum ($9.4\times10^{4}\ \m{cm^{-3}}$ and $327$ K) are higher than those of \Cii158\mum ($2.8\times10^{3}\ \m{cm^{-3}}$ and $91$ K).
Reproducing the flattening of the $L_\m{[CII]}-\m{SFR}$ relation with density alone decreases the ratio by $0.2-0.9$ dex per one dex increase of the SFR in the models, whereas the observed ratios do not change with SFR, with a slope of $-0.02\pm0.08$ (Section \ref{ss_anti}).
This mechanism is thus not the main origin for either line, although it may reduce the \Oiii88\mum and \Cii158\mum luminosities of individual galaxies whose densities are comparable to or higher than the critical densities (Section \ref{ss_pdrt}).

\begin{figure*}
\centering
\begin{minipage}{0.45\hsize}
\begin{center}
\includegraphics[width=0.9\hsize, bb=10 16 358 422,clip]{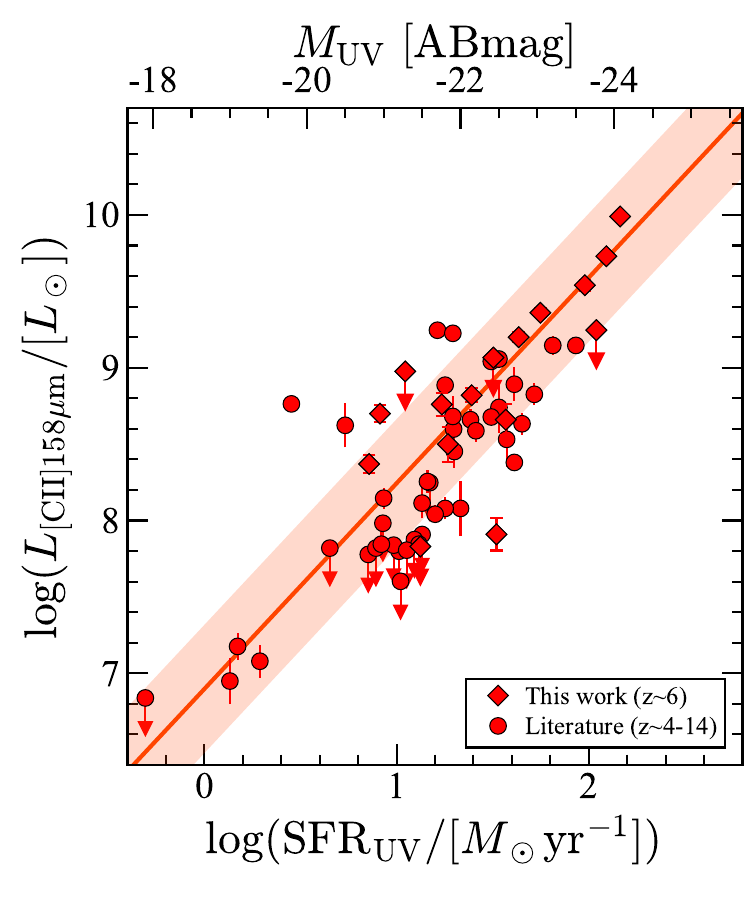}
\end{center}
\end{minipage}
\begin{minipage}{0.45\hsize}
\begin{center}
\includegraphics[width=0.9\hsize, bb=10 16 358 422,clip]{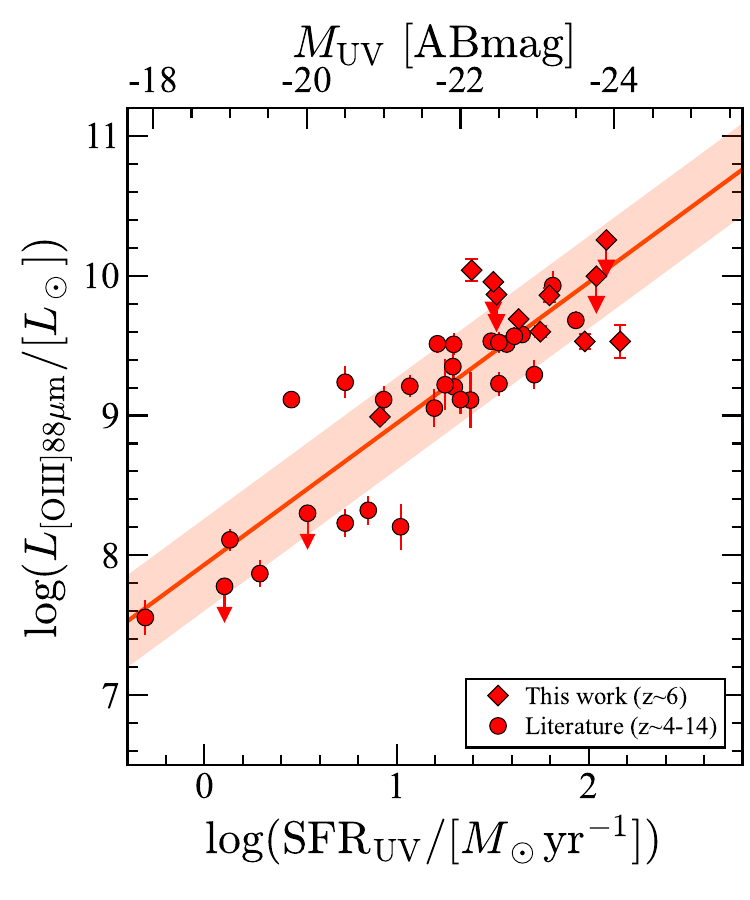}
\end{center}
\end{minipage}
\caption{
Same as Figure \ref{fig_L_SFR} but as a function of the UV-based SFR, $\m{SFR_{UV}}$, not corrected for dust extinction.
The red lines are the best-fit linear functions (Equations \ref{eq_Cii_sfruv} and \ref{eq_Oiii_sfruv}) with the $1\sigma$ scatters (shaded regions).
Both luminosities monotonically increase with $\m{SFR_{UV}}$ without the flattening seen in Figure \ref{fig_L_SFR}, indicating that the flattening of the $L_\m{line}-\m{SFR_{UV+IR}}$ relations is driven by the dust-obscured star formation.
}
\label{fig_L_SFRUV}
\end{figure*}

\item
\textit{Attenuation by the optically thick dust.}
The lines are attenuated if the dust is optically thick in the FIR \citep{2010ApJ...711..757P}.
Because the surface brightness of the optically thick dust reaches that of the blackbody, we compare the observed surface brightness of the continuum within $R_\m{eff}$ with that of the blackbody at the dust temperature for the three galaxies above, and obtain the optical depths of $\tau=0.00-0.16$ at $158\ \mu$m and $0.01-0.44$ at $88\ \mu$m, assuming the same sizes at the two wavelengths.
These optical depths attenuate the lines by $\lesssim0.2$ dex even when the dust acts as a foreground screen, much smaller than the deficits of $\gtrsim1$ dex at $\m{SFR}\sim10^{3}\ M_\odot\ \m{yr^{-1}}$.
This mechanism is thus not the main origin on kpc scales, although the dust can be optically thick on smaller scales.

\item
\textit{Infrared luminosity excess.}
The dust heated by AGNs increases the infrared luminosities without increasing the line luminosities \citep{2012ApJ...755..171S}.
More generally, \citet{2025arXiv250712896P} propose the infrared excess scenario, in which the dust is heated by additional sources such as AGNs, evolved stellar populations, and non-radiative processes.
In this case, the infrared-based SFRs are overestimated, and the relations flatten because $\m{SFR_{UV+IR}}$ is overestimated.
No AGN signature is seen in the rest-frame UV spectra of our galaxies (Section \ref{ss_pos}), and the CO excitation of J135348$-$001026 does not require an AGN (Section \ref{ss_co}), although obscured AGNs cannot be completely excluded.
Moreover, the dust heated by AGNs is hot and contributes mainly to the mid-infrared emission, while our infrared luminosities are constrained by the continuum at the rest-frame $\sim90$ and $\sim160\ \mu$m (Section \ref{ss_alma}), so that the AGN heating is unlikely to increase $L_\m{IR}$ substantially.

\item
\textit{Absorption of UV photons by dust.}
In the dust-bounded \Hii\ regions, dust grains absorb a large fraction of the ionizing and UV photons, whose energy is re-emitted in the infrared instead of exciting the lines \citep{2003ApJ...594..758L,2009ApJ...701.1147A,2011ApJ...728L...7G,2017ApJ...846...32D}.
This mechanism corresponds to the ionized gas deficit scenario of \citet{2025arXiv250712896P}.
Similarly, the \Cii158\mum surface brightness is predicted to saturate at the high SFR surface densities, because the dust absorption of the far-UV photons limits the column density of the C$^+$ layer \citep{2019MNRAS.489....1F}.
In this case, the lines are emitted mainly from unobscured regions, and their luminosities are expected to follow the unobscured star formation.
We thus plot the luminosities as a function of $\m{SFR_{UV}}$ alone in Figure \ref{fig_L_SFRUV}.
Both luminosities monotonically increase with $\m{SFR_{UV}}$ and are well described by single power-law functions,
\begin{align}\label{eq_Cii_sfruv}
&\m{log}(L_\m{[CII]}/L_\odot)\notag\\
&=1.35\times\m{log}(\m{SFR_{UV}}/[M_\odot\ \m{yr^{-1}}])+6.90
\end{align}
with a scatter of $0.42$ dex, and
\begin{align}\label{eq_Oiii_sfruv}
&\m{log}(L_\m{[OIII]}/L_\odot)\notag\\
&=1.01\times\m{log}(\m{SFR_{UV}}/[M_\odot\ \m{yr^{-1}}])+7.93
\end{align}
with a scatter of $0.33$ dex, without the flattening seen in Figure \ref{fig_L_SFR}.
The galaxies showing the flattening in Figure \ref{fig_L_SFR} have $\m{SFR_{UV}}$ comparable to those of the other galaxies, because their high total SFRs are dominated by the obscured star formation, and they do not fall below the relations in Figure \ref{fig_L_SFRUV}.
The flattening thus appears only when the obscured star formation is included, i.e., the obscured star formation adds little to the line luminosities, which supports this mechanism.
The spatial separation between the UV-bright and dust-obscured regions found in J091436$+$044231 (Section \ref{ss_pos}) is in line with this picture.

\end{enumerate}

Our results thus favor the absorption of the ionizing and UV photons by the dust as the main origin of the FIR line deficits and the flattening of the $L_\m{line}-\m{SFR}$ relations, especially for \Oiii88\mum.

\section{Summary}\label{ss_summary}
In this paper, we present the SERENADE program, ALMA observations of the \Oiii88\mum and \Cii158\mum lines in 18 UV-luminous galaxies at $z=5.8-6.3$ (Figure \ref{fig_SFR_z}), and identify \Oiii88\mum and/or \Cii158\mum emission in 14 of them, and tentatively in one of them (Figures \ref{fig_snap_OIIICII1} and \ref{fig_snap_OIIICII2}).
For the three brightest targets, we further conduct follow-up observations of the \Oi145\mum, \Nii205\mum, and CO(6--5) lines, together with \Nii122\mum for two and CO(3--2) for one of them, as well as high-resolution \Cii158\mum and dust continuum observations (Figures \ref{fig_snap_highR}, \ref{fig_snap_OI}, \ref{fig_snap_NII}, and \ref{fig_snap_CO}).
Combining these measurements with those of 56 galaxies at $z=4-14$ in the literature, we investigate the statistical properties of the FIR lines in the high-redshift galaxies.
Our major findings are summarized below:

\begin{enumerate}

\item
Both the \Cii158\mum and \Oiii88\mum luminosities tightly correlate with the total SFR over three orders of magnitude, but fall below the extrapolations of the local relations at $\m{SFR}\gtrsim100\ M_\odot\ \m{yr^{-1}}$ (Figure \ref{fig_L_SFR}), where star formation is dominated by the dust-obscured component.

\item
The $L_\m{[OIII]}/L_\m{[CII]}$ ratios of the high-redshift galaxies are systematically higher than those of the local galaxies at a given SFR, and, thanks to the increased sample size, we find that they also anti-correlate with SFR at the $4.6\sigma$ level (Figure \ref{fig_OIIICII_SFR}).
Consistently, the ratios increase with the rest-frame Ly$\alpha$ equivalent width and decrease with the dust-obscured fraction of the star formation, albeit with the large scatters (Figure \ref{fig_OIIICII_EW}).

\item
We investigate the origin of the high $L_\m{[OIII]}/L_\m{[CII]}$ ratios at high redshift (Section \ref{ss_evol}).
By modeling the evolution through the chain from SFR to $M_*$ and then to $Z$ and $U_\m{ion}$ based on the scaling relations obtained with JWST, we quantitatively reproduce the observed offsets from the local galaxies (Figure \ref{fig_decomp} and Table \ref{tab_decomp}).
The evolution can be explained mainly by an increase of $U_\m{ion}$, with minor contributions from metallicity and the C/O ratio, which is consistent with the lower $L_\m{[CII]}/L_\m{[OI]145}$ and higher $L_\m{[OIII]}/L_\m{[OI]145}$ ratios found in the high-redshift galaxies (Figure \ref{fig_OI}).

\item
We also investigate the origin of the anti-correlation between the $L_\m{[OIII]}/L_\m{[CII]}$ ratio and the SFR (Section \ref{ss_anti}).
The decrease of $U_\m{ion}$ expected from the growth of $M_*$ along the main sequence predicts a slope of $-0.31$, consistent with the observed slope of $-0.36\pm0.09$ (Figure \ref{fig_decomp}).
An increase of the PDR covering fraction with SFR can also explain the anti-correlation.
A minor contribution of C/O is also supported by the anti-correlation between the $L_\m{[OIII]}/L_\m{[OI]145}$ ratio and SFR (Figure \ref{fig_OI}).

\item
We discuss the origin of the flattening of the $L_\m{line}-\m{SFR}$ relations (Section \ref{ss_flat}), which corresponds to FIR line deficits known for infrared-luminous galaxies.
The deficits are seen in the $L_\m{[CII]}/L_\m{IR}-L_\m{IR}$ and $L_\m{[OIII]}/L_\m{IR}-L_\m{IR}$ relations of high-redshift galaxies (Figure \ref{fig_deficit_LIR}), and in those with the infrared luminosity surface density (Figure \ref{fig_deficit}).
At a given infrared luminosity, the $L_\m{[CII]}/L_\m{IR}$ ratios are comparable to those of the local luminous infrared galaxies, while the $L_\m{[OIII]}/L_\m{IR}$ ratios are higher by $\sim1.4$ dex, which is explained by the unobscured star formation and the higher ionization parameter at high redshift that raises the $L_\m{[OIII]}/L_\m{[CII]}$ ratio.
The flattening disappears when the luminosities are plotted against $\m{SFR_{UV}}$ (Figure \ref{fig_L_SFRUV}), because the galaxies showing the flattening have high $\m{SFR_{IR}}$ rather than high $\m{SFR_{UV}}$, supporting the scenario that the dust absorbs the ionizing and UV photons in the dusty star-forming regions, resulting in the line deficits.

\item
We find a population of galaxies that are luminous both in the UV and infrared.
Three of our targets have the infrared luminosities as high as those of the SMGs, while they are as UV-luminous as quasars at similar redshifts with no AGN signature in their rest-frame UV spectra (Figure \ref{fig_MUV_LIR}).
The high-resolution observations reveal that the \Cii158\mum and dust emission peaks are offset from the \Oiii88\mum and UV emission in one of them (Figure \ref{fig_snap_highR}), suggesting that such galaxies host both the dust-poor and dust-rich star-forming regions, while the kinematics are consistent with either rotating disks or mergers.
\end{enumerate}

\begin{acknowledgments}
We are grateful to Ryan Sanders and Joris Witstok for comments on the name of this program, and to Hajime Fukushima, Mana Ito, and Takatoshi Shibuya for useful comments and discussions.
This paper makes use of the following ALMA data: ADS/JAO.ALMA\#2022.1.00055.S and ADS/JAO.ALMA\#2023.1.00413.S.
ALMA is a partnership of ESO (representing its member states), NSF (USA) and NINS (Japan), together with NRC (Canada), NSTC and ASIAA (Taiwan), and KASI (Republic of Korea), in cooperation with the Republic of Chile. The Joint ALMA Observatory is operated by ESO, AUI/NRAO and NAOJ.
This publication is based upon work supported by the World Premier International Research Center Initiative (WPI Initiative), MEXT, Japan, the Japan Society for the Promotion of Science (JSPS) Grant-in-Aid for Scientific Research (21K13953, 23H00131, 24H00245, 26H02069, 26K00750), the JSPS Core-to-Core Program (JPJSCCA20210003), and the JSPS International Leading Research (22K21349).
This work was supported by the joint research program of the Institute for Cosmic Ray Research (ICRR), University of Tokyo.
YH acknowledges support from the Sumitomo Foundation, the Ito Science Promotion Society, and the Yamaguchi Scholarship Foundation.
FEB acknowledges support from ANID-Chile BASAL CATA FB210003 and FONDECYT Regular 1241005.
AF acknowledges support from the ERC Advanced Grant INTERSTELLAR H2020/740120.
Partial support from the Carl Friedrich von Siemens-Forschungspreis der Alexander von Humboldt-Stiftung Research Award is kindly acknowledged (AF).
TH was supported by the Leading Initiative for Excellent Young Researchers, MEXT, Japan (HJH02007), and by JSPS KAKENHI Grant Numbers 22H01258, 23K22529, and 25K00020.
TH was also supported by the ALMA Japan Research Grant of NAOJ ALMA Project, NAOJ-ALMA-2025-28A.
KI acknowledges support under the grant PID2022-136828NB-C44 and PID2025-168247NB-C44 provided by MCIN/AEI/10.13039/501100011033 / FEDER, UE.
KK acknowledges the support by JSPS KAKENHI Grant Numbers JP22H04939, JP23K20035, and JP24H00004.

AI tools were used to generate and proofread part of the manuscript text.
The GAI tool used was Claude Opus 5.5.
Responsibility for the final manuscript text lies entirely with the authors.

\end{acknowledgments}

\facilities{ALMA, Subaru (HSC), HST (ACS)}

\software{
{\sc casa} \citep{2007ASPC..376..127M},
{\sc cloudy} \citep{2017RMxAA..53..385F},
PDR Toolbox \citep{2006ApJ...644..283K,2023AJ....165...25P},
{\sc PyNeb} \citep{2015AA...573A..42L},
Astropy \citep{2013AA...558A..33A,2018AJ....156..123A,2022ApJ...935..167A},
NumPy \citep{2020Natur.585..357H},
SciPy \citep{2020NaMet..17..261V},
Matplotlib \citep{2007CSE.....9...90H},
APLpy \citep{2012ascl.soft08017R},
IRAF \citep{1986SPIE..627..733T,1993ASPC...52..173T}
}

\bibliography{apj-jour,reference}
\bibliographystyle{aasjournalv7}

\end{document}